\newif{\ifarxiv}
\newif{\ifdraft}
\newif{\ifremarks}
\newif{\ifanclinks}

\remarkstrue 
\newcommand{\arxivid}{26nn.nnnnn} 

\documentclass[12pt,a4paper]{article}

\usepackage[utf8]{inputenc}
\usepackage[dvipsnames,svgnames,table]{xcolor}
\usepackage{cite}

\ifdraft\else\fi

\ifdraft
\usepackage{seqsplit}
\usepackage[notcite,notref]{showkeys}
\usepackage{xstring}

\renewcommand*\showkeyslabelformat[1]{%
\noexpandarg%
\StrSubstitute{\(\{\)#1\(\}\)}{ }{\textvisiblespace}[\TEMP]%
\parbox[t]{\marginparwidth}{\raggedright\normalfont\small\ttfamily\expandafter\seqsplit\expandafter{\TEMP}}}
\fi

\ifremarks\newcommand{\remarktb}[1]{{\renewcommand{\bfdefault}{b}\color[RGB]{0,150,0}{\textbf{Till: #1}}}}\fi
\ifremarks\newcommand{\remarkph}[1]{{\renewcommand{\bfdefault}{b}\color[RGB]{0,0,150}{\textbf{Paul: #1}}}}\fi
\ifremarks\newcommand{\remarkgd}[1]{{\renewcommand{\bfdefault}{b}\color[RGB]{150,150,0}{\textbf{Gabriele: #1}}}}\fi
\ifremarks\newcommand{\remarkts}[1]{{\renewcommand{\bfdefault}{b}\color[RGB]{255,0,255}{\textbf{Tabea: #1}}}}\fi
\ifremarks\newcommand{\remarkai}[1]{{\renewcommand{\bfdefault}{b}\color[RGB]{230,100,0}{\textbf{AI: #1}}}}\fi
\ifremarks\fi
\providecommand{\remarktb}[1]{\ignorespaces}
\providecommand{\remarkph}[1]{\ignorespaces}
\providecommand{\remarkts}[1]{\ignorespaces}
\providecommand{\remarkgd}[1]{\ignorespaces}
\providecommand{\remarkai}[1]{\ignorespaces}

\usepackage[T1]{fontenc}
\usepackage{lmodern}
\usepackage{microtype}

\usepackage[left=2.3cm,right=2.3cm,top=2cm,bottom=2.5cm]{geometry}
\usepackage{booktabs}
\usepackage{parskip}
\usepackage{tcolorbox}
\tcbuselibrary{hooks}
\tcbset{colback=black!3!white}
\makeatletter
\tcbset{
  after app={%
    \ifx\tcb@drawcolorbox\tcb@drawcolorbox@breakable
    \else
      \@endparenv
    \fi
  }
}
\makeatother

\usepackage{xspace}
\def\etal.{et\penalty50\ al.}
\newcommand*{\eg}{e.\,g.\@\xspace}
\newcommand*{\ie}{i.\,e.\@\xspace}

\usepackage[bookmarks=true]{hyperref}

\providecommand{\hypersetup}[1]{}
\providecommand{\hyperref}[2][]{#2}
\providecommand{\texorpdfstring}[2]{#1}
\providecommand{\pdfbookmark}[3][]{}
\newcommand{\email}[1]{\href{mailto:#1}{\nolinkurl{#1}}}

\hypersetup{plainpages=false}
\hypersetup{pdfpagemode=UseOutlines}
\hypersetup{bookmarksnumbered=true}
\hypersetup{bookmarksopen=true}
\hypersetup{pdfstartview=FitH}
\hypersetup{colorlinks=true}
\hypersetup{citecolor=[rgb]{0 .3 0}}
\hypersetup{urlcolor=[rgb]{.35 0 0}}
\hypersetup{linkcolor=[rgb]{0 0 .5}}
\hypersetup{citebordercolor={.6 .9 .6}}
\hypersetup{urlbordercolor={.7 .8 1}}
\hypersetup{linkbordercolor={1 .7 .7}}
\hypersetup{pdfborder={0 0 .5}}

\makeatletter
\let\@myabstract\@empty
\let\@keywords\@empty
\let\@subject\@empty
\providecommand{\affiliation}[1]{\gdef\@affiliation{#1}}
\providecommand{\myabstract}[1]{\gdef\@myabstract{#1}}
\providecommand{\keywords}[1]{\gdef\@keywords{#1}}
\providecommand{\subject}[1]{\gdef\@subject{#1}}
\def\thetitle{\@title}
\def\theauthor{\@author}
\def\theaffiliation{\@affiliation}
\def\theabstract{\@myabstract}
\def\thesubject{\@subject}
\def\thedate{\@date}
\def\thekeywords{\@keywords}
\makeatother
\AtBeginDocument{
\hypersetup{pdftitle={\thetitle}}%
\hypersetup{pdfauthor={\theauthor}}%
\hypersetup{pdfsubject={\thesubject}}%
\hypersetup{pdfkeywords={\thekeywords}}%
}

\usepackage{graphbox}

\usepackage[font=small,labelfont=bf,margin=0.05\textwidth]{caption}

\usepackage{amsmath,amssymb,mathtools}
\usepackage[mathbold,autobold,greekcaps,greeklower]{mathfixs}
\newcommand{\nn}{\nonumber}
\allowdisplaybreaks
\numberwithin{equation}{section}
\usepackage{multicol}
\usepackage{cancel}
\usepackage{empheq}
\newlength{\widefboxpadding}
\makeatletter
\providecommand*\twoheadrightarrowfill@{\arrowfill@\relbar\relbar\twoheadrightarrow}
\providecommand*\xtwoheadrightarrow[2][]{\ext@arrow 0359\twoheadrightarrowfill@{#1}{#2}}
\makeatother

\newcommand{\namedref}[2]{\hyperref[#2]{#1~\ref*{#2}}}
\newcommand{\secref}[1]{\namedref{Section}{#1}}
\newcommand{\appref}[1]{\namedref{Appendix}{#1}}
\newcommand{\tabref}[1]{\namedref{Table}{#1}}
\newcommand{\figref}[1]{\namedref{Figure}{#1}}

\makeatletter
\def\mr@ignsp#1 {\ifx\:#1\@empty\else #1\expandafter\mr@ignsp\fi}%
\newcommand{\multiref}[1]{\begingroup%
\xdef\mr@no@sparg{\expandafter\mr@ignsp#1 \: }%
\def\mr@comma{}%
\@for\mr@refs:=\mr@no@sparg\do{\mr@comma\def\mr@comma{,}\ref{\mr@refs}}%
\endgroup}
\makeatother
\renewcommand{\eqref}[1]{(\multiref{#1})}

\newcommand{\ii}{\mathrm{i}}
\newcommand{\eps}{\varepsilon}
\newcommand{\sfrac}[2]{{\textstyle\frac{#1}{#2}}}
\newcommand{\half}{\sfrac{1}{2}}

\newcommand{\suprm}[1]{^{\text{#1}}}
\newcommand{\subrm}[1]{_{\text{#1}}}
\newcommand{\alg}[1]{\mathfrak{#1}}
\newcommand{\grp}[1]{\mathrm{#1}}
\newcommand{\mathematica}{\textsc{Mathematica}\@\xspace}

\newcommand{\filename}[1]{\texttt{#1}}
\makeatletter
\ifanclinks
  \edef\anc@id{\arxivid}\def\anc@placeholder{26nn.nnnnn}%
  \ifx\anc@id\anc@placeholder
    \@latex@warning@no@line{\string\anclinkstrue, but \string\arxivid\space
      is still the placeholder 26nn.nnnnn: the \string\ancfile\space links are dead}%
  \fi
\fi
\newcommand{\ancpath}[2]{\@namedef{ancpath@\detokenize{#1}}{#2}}
\ancpath{README.md}{README.md}
\ancpath{verify-relations.wl}{verify-relations.wl}
\ancpath{invPackage.wl}{Bootstrap/packages/invPackage.wl}
\ancpath{invariants-allloops.m}{Bootstrap/packages/invariants-allloops.m}
\ancpath{correlator6.m}{results/6points/correlator6.m}
\ancpath{correlator6cpp.m}{results/6points/correlator6cpp.m}
\ancpath{correlator6odd.m}{results/6points/correlator6odd.m}
\ancpath{correlator7.m}{results/7points/correlator7.m}
\ancpath{correlator7cpp.m}{results/7points/correlator7cpp.m}
\ancpath{correlator7odd.m}{results/7points/correlator7odd.m}
\ancpath{correlator8cpp.m}{results/8points/correlator8cpp.m}
\ancpath{correlator8odd.m}{results/8points/correlator8odd.m}
\ancpath{correlator6small.m}{results/6points/correlator6small.m}
\ancpath{correlator7small.m}{results/7points/correlator7small.m}
\ancpath{correlator8small.m}{results/8points/correlator8small.m}
\DeclareRobustCommand{\ancfile}[1]{%
  \@ifundefined{ancpath@\detokenize{#1}}{%
    \@latex@warning{\string\ancfile{\detokenize{#1}}: no \string\ancpath\space
      entry (not among the ancillary files), printed without link}%
    \filename{#1}}{%
    \ifanclinks\expandafter\@firstoftwo\else\expandafter\@secondoftwo\fi
    {\edef\anc@url{https://arxiv.org/src/\arxivid/anc/%
       \@nameuse{ancpath@\detokenize{#1}}}%
     \expandafter\href\expandafter{\anc@url}{\filename{#1}}}%
    {\filename{#1}}}}
\makeatother
\newcommand{\rep}[1]{\mathbf{#1}}

\def\cO{{\mathcal O}}
\def\cI{{\mathcal I}}
\def\cL{{\mathcal L}}
\def\cN{{\mathcal N}}

\RequirePackage[extdef]{delimset}
\makeatletter
\providecommand{\brkleft}[1][r]{\begingroup\def\dlm@use{\delim(.}%
\if r#1 \def\dlm@use{\delim(.}\fi%
\if s#1 \def\dlm@use{\delim[.}\fi%
\if c#1 \def\dlm@use{\delim{.}\fi%
\if a#1 \def\dlm@use{\delim<.}\fi%
\expandafter\endgroup\dlm@use}
\providecommand{\brkright}[1][r]{\begingroup\def\dlm@use{\delim.)}%
\if r#1 \def\dlm@use{\delim.)}\fi%
\if s#1 \def\dlm@use{\delim.]}\fi%
\if c#1 \def\dlm@use{\delim.}}\fi%
\if a#1 \def\dlm@use{\delim.>}\fi%
\expandafter\endgroup\dlm@use}
\makeatother

\newcommand{\round}{\delim\lfloor\rceil}

\DeclareMathOperator{\tr}{tr}

\DeclareMathOperator{\diag}{diag}

\DeclareMathOperator{\sgn}{sign}
\DeclareMathOperator{\adj}{adj}

\newcommand{\order}[1]{\mathcal{O}(#1)}

\newcommand{\superN}{\mathcal{N}}
\newcommand{\Nc}{N\subrm{c}}

\newcommand{\Integers}{\mathbb{Z}}

\newcommand{\Reals}{\mathbb{R}}
\newcommand{\Complex}{\mathbb{C}}

\newcommand{\dd}[2][]{\mathinner{\mathrm{d}\ifx#1\empty\else{^{#1}}\fi#2}}

\newcommand{\lagr}{\mathcal{L}}
\newcommand{\idmat}{\mathbf{1}}
\newcommand{\superI}{\mathcal{I}}
\newcommand{\twentyprime}{\mathbf{20'}}
\newcommand{\integrand}{\tilde{G}}
\newcommand{\transpose}{^\mathsf{T}}

\usepackage{tikz}
\usetikzlibrary{shapes.geometric, arrows.meta, positioning, calc, backgrounds}

\tikzstyle{process} = [rectangle, rounded corners, minimum width=2cm, minimum height=1cm, align=center, draw=gray!20, fill=blue!10]
\tikzstyle{main} = [ellipse, minimum width=3cm, minimum height=1.5cm, text centered, draw=gray!20, fill=red!10]
\tikzstyle{note}=[rectangle, rounded corners, minimum width=1.5cm, minimum height=0.8cm, align=center, fill=gray!10, font=\small]
\tikzstyle{arrow} = [semithick, ->, >=Stealth, shorten >=5pt, shorten <=5pt]

\title{Higher-Point Superinvariants\texorpdfstring{\\}{ }and Correlator Bootstrap}

\author{Till Bargheer\texorpdfstring{$^1$}{},
Gabriele Dian\texorpdfstring{$^1$}{},
Paul Heslop\texorpdfstring{$^2$}{},
Tabea Siebrecht\texorpdfstring{$^1$}{}}

\myabstract{%
We systematically construct the superconformal invariants of
next-to-maximal Grassmann degree in analytic superspace for $\cN=4$ SYM. They
are the building blocks of loop integrands of half-BPS correlators of arbitrary
charge, most notably at five points. The basic invariants are tensors of the
Lorentz and the internal $\grp{SU}(4)$ group, for which we give explicit
expressions.
From these, we construct the complete space of scalar invariants.
For stress-tensor multiplets, the $\ell$-loop five-point integrand
is a component of the $(5+\ell)$-point Born-level correlator, and thus has a
hidden $\grp{S}_{5+\ell}$ permutation symmetry. We find that a single
OPE constraint fixes an ansatz with this symmetry uniquely up to
normalization, including the parity-odd part, to three loops. We also
show that, due to the permutation symmetry, the five-point integrand
determines the full supercorrelator at all loop orders. The
null-polygon limits of our results reproduce products of scattering
amplitudes.}

\subject{Mathematical Physics}


\begin{document}

\pdfbookmark[1]{Title Page}{title}

\thispagestyle{empty}
\setcounter{page}{0}

\renewcommand{\thefootnote}{\fnsymbol{footnote}}
\setcounter{footnote}{0}

\hfill
\texttt{DESY-26-179}

\mbox{}
\vfill

\begin{center}

{\Large\textbf{\mathversion{bold}\thetitle}\par}

\vspace{1cm}

\textsc{\theauthor}

\bigskip

\begingroup
\footnotesize\itshape

$^1$Deutsches Elektronen-Synchrotron DESY,
Notkestr.~85, 22607 Hamburg, Germany

\medskip
$^2$Centre for Particle Theory \& Department of Mathematical Sciences,\\
Durham University, Durham DH1 3LE, UK

\endgroup

\bigskip

\begingroup
\small\ttfamily
\email{till.bargheer@desy.de},
\email{gabriele.dian@desy.de},\\
\email{paul.heslop@durham.ac.uk},
\email{tabea.siebrecht@desy.de}
\endgroup
\par

\vspace{1cm}

\textbf{Abstract}
\vspace{5mm}

\begin{minipage}{12cm}
\theabstract
\end{minipage}

\end{center}

\vfill
\vfill
\newpage

\renewcommand{\thefootnote}{\arabic{footnote}}

\pdfbookmark[1]{\contentsname}{contents}
\setcounter{tocdepth}{2}
\microtypesetup{protrusion=false}
\tableofcontents
\microtypesetup{protrusion=true}

\section{Introduction}

Correlation functions of half-BPS operators in $\mathcal N=4$ super
Yang–Mills theory (SYM) are related both to quantum gravity amplitudes
in curved space through
AdS/CFT~\cite{Maldacena:1997re,Gubser:1998bc,Witten:1998qj} and to
field-theory scattering amplitudes in suitable lightlike
limits~\cite{Alday:2010zy,Eden:2010zz,Eden:2011yp,Eden:2011ku,Adamo:2011dq,Chicherin:2014uca}.
They also contain a wealth of data of more general operators,
accessible via the OPE, such as anomalous dimensions and OPE
coefficients.

In perturbation theory, powerful bootstrap techniques have been
applied to four-point correlators of stress-tensor multiplets, whose
integrands are known to remarkably high loop order. The $\ell$-loop
integrand is contained in the $(4{+}\ell)$-point Born-level
supercorrelator, since the chiral Lagrangian is itself a member of the
stress-tensor multiplet. As the Lagrangian comes with the maximum of
four odd chiral superspace variables, the integrand lies in the sector
of maximal degree $4\ell$ in these variables, known as the
``maximally nilpotent'' sector.  Together with
conformal symmetry, hidden crossing symmetry fixes the correlator
completely up to three loops~\cite{Eden:2011we,Eden:2012tu}, and very
simple graphical rules fix the result to twelve loops~\cite{Bourjaily:2016evz,He:2024cej,Bourjaily:2025iad}.
The work of~\cite{Chicherin:2015edu,Chicherin:2018avq,Caron-Huot:2021usw} indicates that these results lift
directly to four-point correlators of all higher-charge single-trace
half-BPS multiplets.

Higher-point correlators of half-BPS operators have been much less
well studied. They contain
within them data not accessible from the four-point cases --- \eg non-BPS four-point
correlators as well as more general three-point
functions~\cite{Bercini:2020msp,Bercini:2021jti,Bercini:2024pya}.
They thus provide a testing
ground for new integrability-based
techniques~\cite{Fleury:2016ykk,Eden:2016xvg,Fleury:2017eph,deLeeuw:2019tdd,DeLeeuw:2019dak,Fleury:2020ykw,Bercini:2022gvs,Crisanti:2024vnd,Eden:2026bzi}
as well as linking to
holographic results beyond
four points~\cite{Goncalves:2019znr,Goncalves:2023oyx,Goncalves:2025jcg,VilasBoas:2025vvw,Fernandes:2025eqe}.
General correlators at~$\tilde n$ points and~$\ell$ loops have a much more complicated superconformal
structure than at four points. They are contained within
$(\tilde n{+}\ell)$-point Born-level correlators, in the sector of Grassmann
degree $4\ell$. But now this sector is non-maximally nilpotent and
contains many independent superconformal invariants. This should be
contrasted with the four-point case, where the maximally nilpotent
sector consists of a unique superconformal invariant leading to the
hidden crossing symmetry, giving great simplification. Despite this
complication, higher-point correlators can still be bootstrapped using
analogous techniques. Indeed the five-point one-loop correlator
(six-point Born-level, Grassmann-degree-four correlator) was bootstrapped
using precisely such superconformal techniques over ten years
ago~\cite{Chicherin:2015bza}. More recently a number of parity-even
parts of higher-point, higher-loop correlators have been computed,
without directly using superconformal symmetry, but rather indirectly,
by combining supertwistor-space rules~\cite{Chicherin:2014uca}
with an appropriate ansatz~\cite{Bargheer:2022sfd}.

In this paper we wish to reboot the superconformal bootstrap program
for higher-point perturbative integrands initiated in~\cite{Chicherin:2015bza}. A key motivator is to set
things up in a way that is straightforwardly generalizable to apply to
higher charges, which is important in order to search for a
higher-point version of the hidden ten-dimensional symmetry revealed
at four points~\cite{Caron-Huot:2021usw}. We thus systematically
derive the full list of next-to-maximally-nilpotent (NMN) tensor
superconformal invariants, giving explicit expressions for their
projection to the five-point integrand. These must be contracted by
appropriate tensor functions of spacetime $x_i$ of the right weight
(and equally for the internal space $y_i$ at higher charges), which we
also systematically derive. In this way we obtain a complete ansatz
for the correlator as a linear combination of terms, all
transforming correctly as the correlator under the full superconformal
group.

We apply this framework to the five-point stress-tensor multiplet integrand at one, two and three loops. Within the complete ansatz,
imposing only $\grp{S}_{5+\ell}$ permutation symmetry and a simple OPE
condition already leaves a unique solution up to overall normalization
at each loop order. The bootstrap determines the parity-even and
parity-odd contributions simultaneously, yielding complete expressions
for the parity-odd integrands at two and three loops at generic
kinematics.

While we have mostly had in mind five-point correlator integrands, it
turns out that we also get for free the complete higher-point NMN supercorrelators.
There is however a subtlety here which is absent at four points.
Since the four-point correlator integrand is a projection of a higher-point
{\em {maximally}} nilpotent supercorrelator, with its unique
superconformal invariant, the supercorrelator is uniquely determined
by its projection to the four-point integrand.
At five points, in contrast, there is a bigger space of
next-to-maximally nilpotent superconformal invariants, and the
projection to the five-point integrand component does not have a
unique uplift in this space. However,
although our bootstrap procedure only imposes its constraints on the projected
integrand, it turns out that after imposing the additional $\grp{S}_{5+\ell}$
symmetry, this projection becomes invertible, that is the five-point
integrand component uniquely fixes the full
supercorrelator in the cases we consider (to three loops). Indeed,
this will continue to be the case at any loop order. Specifically, we show
that the five-point projection is injective on the space
of symmetrized ansatz terms at all loop orders
(\secref{sec:projectionInjective}).
We thereby obtain not only the
five-point integrands, but also the complete six-, seven- and
eight-point NMN Born-level supercorrelators, uniquely up to normalization.

We subject our results to a number of checks. The parity-even parts
agree with the known integrands of~\cite{Bargheer:2025uai} at one
loop and of~\cite{Bargheer:2022sfd} at two and three loops, which also
fixes the overall normalization. Moreover, in the limit where $k$ points form a null polygon, the
correlator reduces to a component of the squared $k$-point superamplitude. We verified
this for all $5\leq k\leq 5+\ell$ up to three loops. Once the
normalization is fixed, these limits have no free
parameter left (\secref{sec:amplitude_limits}).

The three-loop solution also reveals a new structural feature.
We classify scalar superinvariants into ``short'' invariants,
$\superI_{imj,knl}$ and $\superI_{1234}$, in which the tensorial
superinvariants are contracted with relatively simple tensors, and
``long'' invariants, in which the contractions involve more
complicated tensors. At two
loops, the correlator can be written using only short invariants.
At three loops this is no
longer possible: the correlator does not lie in the span of the terms
with short invariants. However, a single long invariant,
$\superI_{142,14563}$, together with the short ones, suffices
(\secref{sec:threeLoops}). The ansatz contains many linear relations
among its terms, so the representation of the
solution is far from unique. Using this freedom, we find a
representation of the three-loop correlator whose coefficients are
integers of absolute value at most four over a minimal common denominator
$96$ (\appref{app:smallCoefficients}).

All our results are provided as ancillary \mathematica files with the arXiv
submission: \ancfile{correlator6.m}, \ancfile{correlator7.m},
\ancfile{correlator8cpp.m} and, for the explicit parity-odd parts,
\ancfile{correlator6odd.m}, \ancfile{correlator7odd.m} and
\ancfile{correlator8odd.m}, together with the code used to obtain them
(\appref{sec:CodeGuide}).

The paper is organized as follows. \secref{sec:integrands} describes
the integrand structure and constraints. \secref{sec:invariants}
constructs the relevant superconformal invariants and their five-point
projections.
\secref{sec:five-point-bootstrap} develops the bootstrap
and presents the results through three loops, together with their
amplitude limits. \secref{sec:projectionInjective} shows
that the five-point integrand uniquely determines the full supercorrelator
within our ansatz. We conclude in \secref{sec:conclusions}. The
appendices collect conventions, tensor identities, invariant lists,
a description of our simplification algorithm,
a guide to the accompanying code, and details of the proof that the integrand
uniquely determines the full supercorrelator.

\textbf{Note:} Parallel independent work by C.~Meneghelli and
S.~Müller studies the derivation and solution of higher-point
superconformal Ward identities in $\superN=4$ super Yang--Mills theory~\cite{CarloSophie:toAppear}.

\section{Integrands}
\label{sec:integrands}

We consider correlation functions of half-BPS operators in
$\mathcal{N}=4$ SYM, constructed from the six real scalar fields
$\phi^I(x)$, $I = 1, \dots, 6$, which transform in the vector
representation of the R-symmetry group $\grp{SO}(6)_\mathrm{R}$. To organize these
operators into symmetric traceless irreducible representations, we
contract the R-symmetry indices with a null auxiliary vector $y^I$
satisfying $y^I y^I = 0$, defining the generating field $\phi(x, y) =
y^I \phi^I(x)$. Half-BPS single-trace operators of weight $k$ are then
given by
\begin{equation}
\label{eq:half-BPS-operators}
\mathcal{O}^{(k)}(x, y) = \tr[\phi(x, y)^k] + O(1/\Nc)
\,,
\end{equation}
which automatically projects onto the symmetric traceless part in $\grp{SO}(6)_\mathrm{R}$.
With this we define $\tilde n$-point correlation functions for arbitrary R-charges $\{k_i\}$ and at any loop order
\begin{equation}\label{ooo}
\langle \mathcal{O}_1^{(k_1)} \dots \mathcal{O}_{\tilde n}^{(k_{\tilde n})} \rangle
\,, \qquad
\mathcal{O}_i^{(k_i)}=\mathcal{O}^{(k_i)}(x_i,y_i)
\,.
\end{equation}

We will compute this correlation function perturbatively and use the Lagrangian insertion procedure for loop corrections.
The $\ell$-loop contribution to an $\tilde n$-point correlator is given by~\cite{Intriligator:1998ig,Caron-Huot:2010ryg,Eden:2011yp,He:2024cej}
\begin{equation}
\label{grand}
  \langle \mathcal{O}_1^{(k_1)} \dots \mathcal{O}_{\tilde n}^{(k_{\tilde n})} \rangle^{(\ell)}  = \frac{1}{\ell!} \int d^4x_{\tilde n+1} \cdots d^4x_{\tilde n+\ell} \, \left\langle \mathcal{O}^{(k_1)}_1 \cdots \mathcal{O}^{(k_{\tilde n})}_{\tilde n} \mathcal{L}_{\tilde n+1} \cdots \mathcal{L}_{\tilde n+\ell} \right\rangle.
\end{equation}
Throughout this paper, $\tilde n$ denotes the number of
external operators, and $n=\tilde n+\ell$ is the total number of
points, including the $\ell$ Lagrangian insertion points.
Crucially,  the integrand, $\langle...\rangle$,
is itself a (Born-level) $n$-point correlator.
It is a rational function of spacetime and internal coordinates and transforms nicely under the full superconformal group. It is the natural object to study, when one wants to apply bootstrap-type methods and is our central object of interest.
Here and in the following, $\mathcal{L}$ is understood to be the chiral Lagrangian
\begin{align}\label{eq:chiral_lagranian}
	\mathcal{L}(x) = \tr\bigl[F_{\alpha\beta} F^{\alpha\beta} + \dots \bigr]\,.
\end{align}

To make the full power of superconformal symmetry accessible, it is advantageous to formulate the problem in analytic superspace, where the symmetry acts linearly and is manifest from the outset~\cite{Galperin:1984av,Howe:1995md,Howe:2001je,Heslop:2001zm,Heslop:2003xu,Heslop:2022xgp}.
Beyond practical simplification, superspace offers a conceptual
enhancement: instead of working with component-level integrands, one
promotes the integrand to a full supercorrelator in analytic
superspace. This supercorrelator encodes all correlators of operators
related by superconformal symmetry as specific projections, including
the correlator on the right-hand side of~\eqref{grand} that generates loop
corrections.

\paragraph{Supercorrelators.}

Correlation functions of half-BPS operators in $\mathcal{N}=4$ SYM are
preferably formulated in analytic superspace, a subspace of full
superspace adapted to BPS multiplets. Its coordinates consist of
spacetime variables $x_{\alpha \dot\alpha}$, internal variables $y_{a
\dot a}$
and a subset of Grassmann-odd fermionic variables $\rho_{\alpha a}$
(with spinor index $\alpha=1,2$ and internal $\alg{sl}(2)$ index $a=1,2$).
There is also the complex conjugate coordinate $\bar \rho$, which we
set to zero. This breaks the $\bar Q$ supersymmetry, but this does not
play any role for the correlators we consider. Indeed the full Born-level
supercorrelator with $\rho, \bar \rho$ dependence can be reconstructed
from the $\bar \rho=0$ projection~\cite{Chicherin:2016fbj}.
There are four $\rho$ variables at each point and since they are Grassmann-odd variables, any monomial of degree five or higher in the $\rho$'s at one point vanishes, $\rho^5 = 0$.
Due to this nilpotency a half-BPS superfield
${\mathcal{O}}^{(k)}(x,y,\rho)$ of weight $k$ extends the operator
$\mathcal{O}^{(k)}(x,y)$ in~\eqref{eq:half-BPS-operators} to a finite
expansion in powers of $\rho$, with the highest component appearing at
degree four:
\begin{align}
{\mathcal{O}}^{(k)}(x,y,\rho) =
\mathcal{O}^{(k)}(x,y) +
\cdots + \rho^{4} \mathcal{L}^{(k)}(x,y)\,.
\label{eq:superfield}
\end{align}
This superfield (if we include $\bar \rho$ corrections) encodes all physical fields of the corresponding short multiplet of the superconformal algebra $\mathfrak{psu}(2,2|4)$.
We are especially interested in the case of weight $k=2$, because in
that case the $\rho^4$ component contains the on-shell chiral
Lagrangian $\mathcal{L}:=\cL^{(2)}$ (we will drop the charge
superscript when referring to the charge 2 case so
$\mathcal{O}:=\mathcal{O}^{(2)}$)
\begin{align}\label{eq:stress_tensor_multiplet}
{\mathcal{O}}(x, y, \rho) &= {\mathcal{O}}(x, y)+\dots+\rho^4\mathcal{L}(x)\,.
\end{align}
This motivates using insertions of ${\mathcal{O}}(x,y,\rho)$ in loop computations: the $\ell$-loop contribution to an $\tilde n$-point correlator~\eqref{grand} can be extracted by inserting $\ell$ such superfields and projecting onto a \(\rho^{4\ell}\) component,
\begin{align}
\label{eq:superintegrand}
\integrand_{\tilde n;k_1,\dots,k_{\tilde n}}^{(\ell)}&\equiv
\frac{(-4\pi^2)^\ell}{C_{\tilde n;\{k_i\}}}\,
\underbrace{\langle \mathcal{O}^{(k_1)}_1\cdots \mathcal{O}^{(k_{\tilde n})}_{\tilde n} \, \mathcal{L}_{\tilde n+1} \cdots  \mathcal{L}_{n}\rangle}_{\text{$\ell$-loop integrand of $\tilde n$-point correlator}}
\nn\\ &
= \frac{(-4\pi^2)^\ell}{C_{\tilde n;\{k_i\}}}\,
\eval3{\frac{\partial^4}{\partial \rho_{\tilde n+1}^4} \cdots \frac{\partial^4}{\partial \rho_{n}^4} \,
\underbrace{\langle {\mathcal{O}}^{(k_1)}_1 \cdots
{\mathcal{O}}^{(k_{\tilde n})}_{\tilde n} \, {\mathcal{O}}_{\tilde n+1} \cdots
{\mathcal{O}}_{n} \rangle}_{\text{$n$-point
supercorrelator}}}_{\rho_1,\ldots,\rho_{\tilde n} = 0}
\,,
\end{align}
where $C_{\tilde n;\set{k_i}}$ is a normalization factor (see below).
This is a very powerful relation: we can compute a correlator of
ordinary component operators --- namely, scalar half-BPS operators and
Lagrangian insertions in the first line --- by extracting a
component from a different, $n$-point supercorrelator of
analytic half-BPS superfields in the second line.
Thus the $\ell$-loop integrand of the $\tilde n$-point correlator of
operators $\cO$ is contained in  the $n$-point supercorrelator.

More specifically, $n$-point supercorrelators of half-BPS operators split into $n-3$  independent sectors, each of which is separately invariant under superconformal symmetry,  distinguished by their Grassmann degree
\begin{align}
	\langle \cO_1^{(k_1)} \dots \cO_{n}^{(k_{n})} \rangle = \sum_{m=0}^{n-4}\eval*{\langle \cO_1^{(k_1)} \dots \cO_{n}^{(k_{n})} \rangle}_{\rho^{4m}}\,.
    \label{eq:MNPdecomposition}
\end{align}
This is analogous to the split of $\cN=4$ superamplitudes into parts distinguished by their MHV degree.
We then see from~\eqref{grand} and~\eqref{eq:superintegrand} that  the $\ell$-loop integrand of the $\tilde n$-point correlator is contained in  the sector of the $n$-point supercorrelator (where the final $\ell$ operators are all charge 2)  of Grassmann degree $\rho^{4\ell}$.
We will denote this sector  of the supercorrelator
\begin{align}\label{Gnkl}
 	G_{n;\{k_i\}}:=\frac{(-4\pi^2)^\ell}{C_{\tilde n;\{k_i\}}}\,\left.\langle {\mathcal{O}}^{(k_1)}_1 \cdots {\mathcal{O}}^{(k_{\tilde n})}_{\tilde n} \, {\mathcal{O}}_{\tilde n+1} \cdots {\mathcal{O}}_{n} \rangle \right|_{\rho^{4\ell}}\,.
\end{align}
Here, $\ell=n-\tilde n$, and $k_1,\dots,k_{\tilde n}$ are the charges of the external operators. Since $G_{n;\{k_i\}}$ is a Born-level correlator, it carries no loop label.
We emphasize that $G_{n;\{k_i\}}$ denotes the full
superfunction of Grassmann variables and bosonic coordinates of all $n$ points. The $\tilde n$-point integrand itself is then the coefficient of $\rho_{\tilde n+1}^4 \dots \rho_{n}^4$  of this superfunction~\eqref{eq:superintegrand}.

The constant prefactor in~\eqref{eq:superintegrand} fixes the
normalization of the integrand~$\integrand$. To make it explicit, we
expand in the coupling
\begin{equation}
a=\frac{g_{\text{YM}}^2\Nc}{4\pi^2}
\,,
\end{equation}
and $\avg{\cdots}^{(\ell)}$ in~\eqref{grand} denotes the coefficient
of~$a^\ell$. The loop expansion of the correlator then reads
\begin{equation}
\avg{\cO_1^{(k_1)}\cdots\cO_{\tilde n}^{(k_{\tilde n})}}
=\avg{\cO_1^{(k_1)}\cdots\cO_{\tilde n}^{(k_{\tilde n})}}^{(0)}
+C_{\tilde n;\{k_i\}}\sum_{\ell=1}^{\infty}\frac{a^\ell}{\ell!}
\int\frac{d^4x_{\tilde n+1}}{-4\pi^2}\cdots\frac{d^4x_{\tilde n+\ell}}{-4\pi^2}\;
\integrand_{\tilde n;k_1,\dots,k_{\tilde n}}^{(\ell)}
\,,
\label{eq:integrandNormalization}
\end{equation}
where the integrals are Euclidean, and each loop carries two
factors of~$4\pi^2$ (one in~$a$ and one in the measure), which combine
into the usual loop factor and measure
$a\,d^4x/(-4\pi^2)=-\brk{g_{\text{YM}}^2\Nc/16\pi^2}\,d^4x/\pi^2$.%
\footnote{\label{fn:measureSign}With the minus sign in the
measure, the amplitude integrands in~\eqref{eq:pentagonLimit} take
their standard form. For example, the parity-even part of the one-loop
five-point amplitude integrand is a sum of boxes with positive
coefficients~\cite{Ambrosio:2013pba}. Once the integrands are
normalized in this way, the sign of the measure is no longer a
convention but is fixed by physics. The one-loop four-point correlator
contains the positive Euclidean integral
$\int d^4x_5/(x_{15}^2x_{25}^2x_{35}^2x_{45}^2)$, and only with the
minus sign does its OPE yield the positive one-loop anomalous dimension
$\gamma_{\mathcal{K}}=3a$ of the Konishi operator~\cite{Eden:2011we}.}
The constant $C_{\tilde n;\{k_i\}}$ is a
choice of normalization. For $\twentyprime$ operators, we take
$C_{\tilde n}\equiv C_{\tilde n;\{2,\dots,2\}}$ to be the coefficient of each cyclic
structure $g_{\sigma_1\sigma_2}g_{\sigma_2\sigma_3}\cdots
g_{\sigma_{\tilde n}\sigma_1}$ ($\sigma\in\grp{S}_{\tilde n}$) in the tree-level correlator
$\avg{\cO_1\cdots\cO_{\tilde n}}^{(0)}$, where
\begin{equation}
g_{ij}=\frac{y_{ij}^2}{x_{ij}^2}
\label{gij}
\end{equation}
are the superpropagators.%
\footnote{In this normalization, the null-pentagon
limit of~$\integrand_5^{(\ell)}$ is the square of the five-point MHV
amplitude with unit coefficient (see \secref{sec:amplitude_limits}
below). At one, two, and three loops, $\integrand_5^{(\ell)}$ also agrees with the
integrands of~\cite{Bargheer:2025uai,Bargheer:2022sfd}.}

The form of the supercorrelator,  $G_{n;\{k_i\}}$,  is
highly constrained, being both superconformally invariant and having a
high Grassmann degree.
Such functions are known as nilpotent superconformal invariants and their classification has been the subject of a number of works~\cite{Eden:1999gh, Howe:1999hz, Heslop:2003xu, Chicherin:2015bza, Heslop:2022xgp}. Nilpotent superconformal invariants are polynomials in the Grassmann variables $\rho_{i,\alpha a}$ that are annihilated by all fermionic generators of the superconformal algebra; they span a finite-dimensional vector space at fixed $n$.
This allows us to decompose the supercorrelator into a finite basis of
such invariants
\begin{align}\label{eq:integrand_decomposition_invariants}
  {G}_{n; \{k_i\}}^{(\ell)}= \sum_a R_a(x_i, y_i) \superI_a(x_i, y_i, \rho_i)\,,
\end{align}
where the $\superI(x_i, y_i, \rho_i)$ form a complete basis of
scalar nilpotent superconformal invariants and contain all the
$\rho$-dependence. In \secref{sec:invariants} we will show how to
explicitly construct these invariants. The  $R (x_i,y_i)$  are then
undetermined  scalar coefficient functions, independent of~$\rho$, but
constrained by conformal symmetry. This makes it possible to reduce
the problem of determining the full supercorrelator to classifying the
nilpotent invariants and constraining the rational prefactors using
physical principles such as permutation symmetry and OPE bounds.

In the case of correlators of $ \cO:=\cO^{(2)}$  which we will focus on in this paper, there is even more symmetry. This is because the integrands of  its loop corrections arise  from higher-point correlators of $ \cO$ only
\begin{align}\label{eq:(n+l)-point_superintegrand}
	G_{n}:=G_{n;\{22\dots2\}}=
	\frac{(-4\pi^2)^\ell}{C_{\tilde n}}\,\eval!{\langle \cO_1\dots \cO_{n} \rangle}_{\rho^{4\ell}}
    \,,\qquad
    \integrand_{\tilde n}^{(\ell)}=
    \frac{\partial^4}{\partial\rho_{\tilde n+1}^4}\cdots
    \frac{\partial^4}{\partial\rho_{n}^4}
    G_{n}
    \,.
\end{align}
Here, $\ell=n-\tilde n$. We do not display the
number~$\tilde n$ of external points in~$G_n$, since it will always be
clear from the context. From \secref{sec:invariants} on, we specialize
to $\tilde n=5$.
The $n$-point supercorrelator $G_n$ has full $\grp{S}_{n}$
crossing symmetry, \ie is invariant under simultaneous permutations
of $x_i,y_i$ \emph {and} $\rho_i$ for $i=1,\dots,n$:
\begin{align}
	G_{n}(x_{i}, y_{i}, \rho_{i})=G_{n}(x_{\sigma(i)}, y_{\sigma(i)}, \rho_{\sigma(i)}) \quad \text{for all} \quad \sigma \in \grp{S}_{n}
    \,,
    \label{eq:permSymm}
\end{align}
which is a
highly constraining symmetry to impose
on~\eqref{eq:integrand_decomposition_invariants}.

The above approach should be contrasted with non-supersymmetric
treatments, where one decomposes the integrand into monomials in
$y_{ij}^2$ with unknown coefficient functions, and applies OPE
constraints to each monomial individually
(cf.~\cite{Bargheer:2022sfd}). However, this leaves many undetermined
functions and ignores constraints from supersymmetry as well as the
hidden $\grp{S}_{n}$ symmetry.

\paragraph{Bootstrap from Supersymmetric OPE Conditions.}

The use of scalar superinvariants $\cI_a$ ensures that superconformal
symmetry is manifest at every stage of the construction. As a result,
the coefficient functions $R_a(x_i, y_i)$ in~\eqref{eq:integrand_decomposition_invariants} are automatically restricted
to depend only on conformally invariant building blocks built from the
basic spacetime distances $x_{ij}^2 = (x_i - x_j)^2$, their R-symmetry
equivalents $y_{ij}^2 =-2 y_i \cdot y_j$, and parity-odd invariants constructed from
six-point determinants of $x$ or $y$, which we will discuss later.
It is convenient, especially for higher-charge correlators, to write the results in terms of the superpropagators~\eqref{gij}.
The correlator is a polynomial in the $y$ variables, and thus in the
$g_{ij}$. It turns out that when all occurrences of $y^2_{ij}$ in the
coefficients are replaced by $y^2_{ij} \rightarrow g_{ij} x^2_{ij}$,
then the resulting expression can have at most simple poles in
$x_{ij}^2$.
Thus the rational coefficients take the general form%
\footnote{The $P_a$ may additionally depend on parity-odd scalar
combinations of $x_i$ or $y_i$, which we do not display here.}
\begin{align}
	R_a(x_i, y_i) = \frac{P_a(x_{i},g_{ij})}{\prod_{i< j=1}^{n} x_{ij}^2}\,.
	\label{eq:PoverQ}
\end{align}
Here $P_a(x_{i},g_{ij})$ is a homogeneous polynomial in both $x_{i}$ and $g_{ij}$.

This form of the coefficients~\eqref{eq:PoverQ} can be deduced  by examining the OPE structure of the correlator, in combination with the structure of the invariants $\cI_a$.
In particular, examining the OPE of $\cO^{(k_1)}\cO^{(k_2)}$, we see that it is non-singular as we send  $x_{12}^2,y_{12}^2 \rightarrow 0$, keeping $g_{12}=y_{12}^2/x_{12}^2$ fixed, whereas
$\cO^{(k_1)}\cL$ and $\cL\cL$ can have simple poles $1/x_{12}^2$.
See~\cite{Heslop:2001gp} and~\cite{Chicherin:2015edu} (in particular Section~3.3.3)  for more details.
So we see that the integrand itself has the form
\begin{align}\label{intlim}
\frac{\partial^4}{\partial\rho_{\tilde n+1}^4}
\dots
\frac{\partial^4}{\partial\rho_{n}^4}
G_{n;\{k_i\}}
= \integrand_{\tilde n;k_1,\dots,k_{\tilde n}}^{(\ell)} =
\frac{\text{polynomial}(x_{i},g_{ij})}{\prod_{i=1}^{n}\prod_{(i<)j=\tilde n+1}^{n}x_{ij}^2}
\,.
\end{align}
Now the full supercorrelator itself includes this and all other terms
containing  $4\ell$ $\rho$ variables. Thus it will contain at least some terms with simple poles in any $x_{ij}^2$ and  thus takes the form
\begin{align}\label{intlim2}
	\eval*{G_{n;\{k_i\}}}_{y_{ij}^2 \rightarrow g_{ij}x_{ij}^2}
    = \frac{\text{polynomial}(x_{i},y_i,g_{ij},\rho_i)}{\prod_{i<j=1}^{n}x_{ij}^2}\ .
\end{align}

Assuming that the individual full superinvariants $\cI_a$ (including
all $\rho$ dependence) themselves have no overall factors $x_{ij}^2$ in this limit,
it follows that the coefficients need only have simple poles in any
$x_{ij}^2$ and so take the form~\eqref{eq:PoverQ}.%
\footnote{We cannot completely rule out the possibility that some linear
combination of invariants will produce extra zeros, which would then
require more denominator factors in the ansatz. But this seems very
unlikely, and so we take~\eqref{eq:PoverQ} as our working assumption.}

But then we see that while the supercorrelator has simple poles in
all $x_{ij}^2$~\eqref{intlim2}, its projection on $\rho_{\tilde n+1}^4\dots
\rho_{n}^4$ yielding the integrand~\eqref{intlim}
is non-singular as $x_{ij}^2 \rightarrow 0$ for $i,j\leq \tilde n$. This means
there must be additional zeros in the numerator for this projection.
In other words we obtain the constraint on the numerators of the coefficient functions:
\begin{align}
& \textbf{OPE condition:}
\nn \\ & \mspace{20mu}
\lim_{x_{ij}^2,y_{ij}^2 \rightarrow 0 \,, \; g_{ij} \; \text{fixed}} \;
\frac{\partial^4}{\partial\rho_{\tilde n+1}^4}
\dots
\frac{\partial^4}{\partial\rho_{n}^4}
\sum_a P_a(x_{i},g_{ij})\, \cI_a(x_{i},y_i,\rho_i)
=0 \,, \qquad  1\leq i<j\leq \tilde n
\,.
\label{eq:OPEconstraint}
\end{align}
We will see that this turns out to be a very powerful constraint,
enough to completely fix the five-point correlator
at one, two, and three loops, up to a single overall constant.

To summarize, \eqref{eq:integrand_decomposition_invariants}
with~\eqref{eq:PoverQ} give the correlator as
\begin{align}\label{gencorexp}
	{G}_{n; \{k_i\}}^{(\ell)}= \sum_a \frac{P_a(x_{i},g_{ij}) \superI_a(x_i, y_i, \rho_i)}{\prod_{i< j=1}^{n} x_{ij}^2}\,,
\end{align}
where $P_a(x_i,g_{ij})$ are polynomial functions, and the numerator must
satisfy the OPE condition~\eqref{eq:OPEconstraint}.
For $\twentyprime$ correlators, the $y$ (or $g$) dependence of the coefficient functions is absent and we have
\begin{equation}
G_n=
\frac{\sum_a P_a(x_i)\superI_a(x_i,y_i,\rho_i)}{\prod_{i<j=1}^{n}x_{ij}^2}
\,.
\label{eq:20primeSupercorrelatorAnsatz}
\end{equation}
Moreover, the degree of the numerator is bounded by the charges and conformal
weights of the respective (higher-charge or $\twentyprime$) operators.

\section{Superinvariants for Five Points}
\label{sec:invariants}

\subsection{Tensorial Invariants}
\label{sec:tensorial-invariants}

\paragraph{NMN Invariants.}

We want to construct the superconformal invariants that can contribute
to the $n$-point supercorrelator~\eqref{Gnkl} that contains the
$\ell$-loop integrand~\eqref{eq:superintegrand} of the $\tilde n$-point
correlator~\eqref{grand}.
These invariants must be homogeneous
polynomials of degree $4\ell$ in the Grassmann-odd variables
$\rho_{i,\alpha c}$ that parametrize the superfields~\eqref{eq:superfield}.
In the decomposition~\eqref{eq:MNPdecomposition}, the term with
largest degree in $\rho$ variables is called \emph{maximally nilpotent}, and it
contributes to the loop integrands of four-point correlators.
It is most directly constructed by writing the full product of all
$4(4+\ell)$ Grassmann-odd variables $\rho_{i,\alpha c}$, acting with a general
supersymmetry transformation, under which%
\footnote{Our conventions follow those of~\cite{Heslop:2022xgp}, with
the exception that for the internal $\grp{SU}(4)$ group we invert all the
conventions. So in particular we replace $(y^\perp)_{i,B\dot c}
\rightarrow y_{i,c}^{B}$. This has the advantage that the $x$s and $y$s
appear symmetrically in many formulae as we shall see. Also note that
we are using the same letters $A,B$ for both the conformal group and
the $\grp{SU}(4)$ group. It should be clear from the context which is which.}
\begin{equation}
\rho_{i,\alpha c}
\mapsto
\hat\rho_{i,\alpha c}
=
\rho_{i,\alpha c}+x_{i,\alpha}^A\Xi_{AB}y_{i,c}^{B}
\,,
\label{eq:rhohat}
\end{equation}
and integrating over the $16$ Grassmann-odd supersymmetry variation
parameters $\Xi_{AB}$. The integration over $\Xi$ trivially
ensures invariance under conformal supersymmetry.%
\footnote{See~\cite{CarloSophie:toAppear} for an alternative approach to solving (conformal) supersymmetry Ward identities.}
The maximally nilpotent invariant thus reads~\cite{Eden:2011we}
\begin{equation}
\superI_{\ell}
=
\int\dd[16]{\Xi}
\hat\rho_1^4
\hat\rho_2^4
\dots
\hat\rho_{4+\ell}^4
\,.
\label{eq:MNsuperinvariantDef}
\end{equation}
In this work, we want to consider integrands of five-point correlators, which are
contained in the \emph{next-to-maximally nilpotent} term
of~\eqref{eq:MNPdecomposition}, of degree $4\ell=4(n-5)$ in
$\rho$ variables. From here on, we set $\tilde n=5$ and $n=5+\ell$.
We thus want to find the set of next-to-maximally nilpotent superconformal invariants that can
contribute to these five-point integrands. They can be constructed in
the same way as~\eqref{eq:MNsuperinvariantDef}, only that now we
remove four of the factors $\hat{\rho}_{i,\alpha c}$ before
integrating. We do this by acting with four derivatives on the full
product with all $4(5+\ell)$ factors~\cite{Chicherin:2015bza}:
\begin{equation}
\superI_{\ell,i_1i_2i_3i_4}^{\alpha_1\alpha_2\alpha_3\alpha_4,c_1c_2c_3c_4}
=
\int\dd[16]{\Xi}
\frac{\partial}{\partial\hat\rho_{i_1\alpha_1c_1}}
\frac{\partial}{\partial\hat\rho_{i_2\alpha_2c_2}}
\frac{\partial}{\partial\hat\rho_{i_3\alpha_3c_3}}
\frac{\partial}{\partial\hat\rho_{i_4\alpha_4c_4}}
\hat\rho_1^4
\hat\rho_2^4
\dots
\hat\rho_{5+\ell}^4
\,.
\label{eq:superinvariantDef}
\end{equation}
Here, the indices $\alpha_k$ and $c_k$ belong to the $\alg{sl}(2)$ gauge freedoms of
the twistor realization~\eqref{eq:twistorpoints}.
By construction, the next-to-maximally nilpotent invariants~\eqref{eq:superinvariantDef} are polynomials in
$\rho_{i,\alpha c}$ of degree \mbox{$4(5+\ell)-4-16=4\ell$}, as
appropriate for the $(5+\ell)$-point supercorrelator~\eqref{Gnkl}.

When the $(5+\ell)$-point
supercorrelator~\eqref{Gnkl} is decomposed in terms of invariants of
the form~\eqref{eq:superinvariantDef}, the component that contributes
to the correlator of five half-BPS chiral primary operators and $\ell$
interaction Lagrangian operators can be extracted as follows:
\begin{align}
I_{i_1i_2i_3i_4}^{\alpha_1\alpha_2\alpha_3\alpha_4,c_1c_2c_3c_4}
&=
\frac{\partial^4}{\partial\rho_6^4}
\dots
\frac{\partial^4}{\partial\rho_{5+\ell}^4}
\superI_{\ell,i_1i_2i_3i_4}^{\alpha_1\alpha_2\alpha_3\alpha_4,c_1c_2c_3c_4}
\nn\\
&=
\int\dd[16]{\Xi}
\frac{\partial}{\partial\hat\rho_{i_1\alpha_1c_1}}
\frac{\partial}{\partial\hat\rho_{i_2\alpha_2c_2}}
\frac{\partial}{\partial\hat\rho_{i_3\alpha_3c_3}}
\frac{\partial}{\partial\hat\rho_{i_4\alpha_4c_4}}
\hat\rho_1^4
\hat\rho_2^4
\hat\rho_3^4
\hat\rho_4^4
\hat\rho_5^4
\,.
\label{eq:integrandProjection}
\end{align}
The bosonic component $I_{ijkl}$ is the coefficient of
$\rho_6^4\dots\rho_{5+\ell}^4$ in the polynomial
$\superI_{\ell,ijkl}$, and therefore $I_{ijkl}$ is a polynomial in the
twistor coordinates $x_{1,\alpha}^A,\dots,x_{5,\alpha}^A$ and
$y_{1,a}^B,\dots,y_{5,a}^B$ of the points $1,\dots,5$.

By construction, the polynomial $I_{ijkl}$ must be $\alg{sl}(4)\times\alg{sl}(4)$
invariant, \ie all $\alg{sl}(4)$ indices are contracted.%
\footnote{We assume that all coordinates are complexified. Hence
$\grp{SU}(2,2)\rightarrow\grp{SL}(4;C)$ (conformal symmetry) and
$\grp{SU}(4)\rightarrow\grp{SL}(4;C)$ (internal symmetry). The conformal and
internal symmetry groups are thus identical, except that one is
compact and the other is non-compact.}
Also,
\begin{equation}\label{I=0}
I_{ijkl}=0
\qquad \text{unless} \qquad
i,j,k,l\leq5
\,.
\end{equation}

From \eqref{eq:superinvariantDef}, we can observe that
the invariant is completely antisymmetric under permutations of the
four points $i_1,\dots,i_4$ (where the tensor indices
$\alpha_1,\dots,\alpha_4,c_1,\dots,c_4$ must be permuted accordingly):
\begin{align}
\superI_{
  i_{\sigma_1}i_{\sigma_2}i_{\sigma_3}i_{\sigma_4}
}^{
  \alpha_{\sigma_1}\alpha_{\sigma_2}\alpha_{\sigma_3}\alpha_{\sigma_4},
  c_{\sigma_1}c_{\sigma_2}c_{\sigma_3}c_{\sigma_4}
}
=\mathinner{\sgn(\sigma)}
\superI_{i_1i_2i_3i_4}^{\alpha_1\alpha_2\alpha_3\alpha_4,c_1c_2c_3c_4}
\,,\qquad
\sigma\in\grp{S}_4
\,.
\label{eq:InvAntisymm}
\end{align}
%

\paragraph{Tensor Decomposition.}

For the purpose of evaluating expressions (symbolically or
numerically), we want to find explicit representations of the
invariants~\eqref{eq:superinvariantDef} (or rather their
projections~\eqref{eq:integrandProjection}) in terms of the spacetime
and internal variables $x_i$ and $y_i$. The invariants carry \mbox{$4+4$}
fundamental indices of the $\alg{sl}(2)_x$ and $\alg{sl}(2)_y$ gauge
freedoms inherent to the twistor variables~\eqref{eq:twistorpoints}.
Since each point $i$ transforms under its own $\alg{sl}(2)_x$ and
$\alg{sl}(2)_y$, different indices may transform in the same
$\alg{sl}(2)$ or in different $\alg{sl}(2)$'s. To be fully explicit,
the invariant $\superI_{ijkl}$ transforms under the tensor product
\begin{equation}
\brk*{
\alg{sl}(2)_{x_i}
\otimes
\alg{sl}(2)_{x_j}
\otimes
\alg{sl}(2)_{x_k}
\otimes
\alg{sl}(2)_{x_l}
}
\otimes
\brk*{
\alg{sl}(2)_{y_i}
\otimes
\alg{sl}(2)_{y_j}
\otimes
\alg{sl}(2)_{y_k}
\otimes
\alg{sl}(2)_{y_l}
}
\,,
\end{equation}
where some of the factors in the left parentheses may be identical (in
case some of $i,j,k,l$ are identical), and equally in the right parentheses.
Since the left and right parentheses never share a common factor, we
can treat them separately. By construction of the
invariants~\eqref{eq:superinvariantDef}, these tensors are polynomials
in the basic twistors $x_{i,\alpha}^A$ and $y_{i,c}^A$, where all
indices $A$ must be contracted due to the
$\alg{sl}(4)\times\alg{sl}(4)$ invariance of $\superI$.
The simplest tensors of this type are%
\footnote{We use the same indices $A,B,C,\dots$ for the two
$\alg{sl}(4)$ factors,
and we raise the indices $\alpha$, $a$ with $\eps$ tensors:
$x_{i}^{\alpha A}:=\eps^{\alpha\beta}x_{i\beta}^{A}$, $y_{i}^{a
A}:=\eps^{ab}y_{ib}^{A}$.}
\begin{equation}
x_{ijkl}^{\alpha\beta\gamma\delta}
\equiv
x_i^{\alpha A} x_j^{\beta B} x_k^{\gamma C} x_l^{\delta D}
\eps_{ABCD}
\,,\qquad
y_{ijkl}^{abcd}
\equiv
y_i^{a A} y_j^{b B} y_k^{c C} y_l^{d D}
\eps_{ABCD}
\,.
\label{eq:4xtensor}
\end{equation}
These are completely antisymmetric (in particular they vanish if more
than two of the indices $i,j,k,l$ are identical), hence it is clear that
not all rank-four tensors can be expressed in terms of these.
In fact, to represent the invariants $I_{ijkl}$, we find it much more useful to decompose the $x$
and $y$ four-tensors into products of the following two-tensors:%
\footnote{See \appref{app:notation} for our conventions, and
\appref{app:symmetries} for further properties of the tensors that we use.}
\begin{align}
&
\eps^{\alpha_j\alpha_k}
\label{eq:epstensx}
\,,\\
x_{i_j,m,i_k}^{\alpha_j\alpha_k}
\equiv\mbox{}&
-x_{i_j}^{\alpha_jA}
x_{m}^{BC}
x_{i_k}^{\alpha_kD}
\eps_{ABCD}
\label{eq:singlextens}
\,,\\
x_{i_j,mno,i_k}^{\alpha_j\alpha_k}
\equiv\mbox{}&
-x_{i_j}^{\alpha_jA}
x_{[m}^{BC}
x_{n}^{DE}
x_{o]}^{FG}
x_{i_k}^{\alpha_kH}
\eps_{ABCD}
\eps_{EFGH}
\label{eq:triplextens}
\,,
\end{align}
and similarly
\begin{align}
&
\eps^{a_ja_k}
\label{eq:epstensy}
\,,\\
y_{i_j,m,i_k}^{a_ja_k}
\equiv\mbox{}&
-y_{i_j}^{a_jA}
y_{m}^{BC}
y_{i_k}^{a_kD}
\eps_{ABCD}
\label{eq:singleytens}
\,,\\
y_{i_j,mno,i_k}^{a_ja_k}
\equiv\mbox{}&
-y_{i_j}^{a_jA}
y_{[m}^{BC}
y_{n}^{DE}
y_{o]}^{FG}
y_{i_k}^{a_kH}
\eps_{ABCD}
\eps_{EFGH}
\label{eq:tripleytens}
\,,
\end{align}
where $\brk[s]{\dots}$ denotes antisymmetrization of the enclosed labels.
The epsilon tensors
$\eps^{\alpha_j\alpha_k}$ and $\eps^{a_ja_k}$ are only admissible if
their indices belong to the same $\alg{sl}(2)$'s, that is if the
corresponding point labels $i_j=i_k$ are identical.
The tensor~\eqref{eq:singlextens} is
antisymmetric under $j \leftrightarrow k$,
while~\eqref{eq:triplextens} is symmetric:
\begin{equation}
x_{i_j,m,i_k}^{\alpha_j\alpha_k}
=
-x_{i_k,m,i_j}^{\alpha_k\alpha_j}
\,,\qquad
x_{i_j,mno,i_k}^{\alpha_j\alpha_k}
=
x_{i_k,mno,i_j}^{\alpha_k\alpha_j}
\,.
\label{eq:x13symm}
\end{equation}
In particular, when $i_j=i_k$, the tensor
$x_{i_j,m,i_k}^{\alpha_j\alpha_k}$ becomes proportional to the epsilon
tensor:
\begin{align}
x_{i,m,i}^{\alpha\beta}=-2x^2_{im}\eps^{\alpha\beta}\,.
\label{eq:ximiepsrelation}
\end{align}
To maintain polynomiality, we still include the epsilon tensor in our
decomposition,
and only consider $x_{i_j,m,i_k}^{\alpha_j\alpha_k}$ when $i_j\neq i_k$
(and equally for the $y$-tensors).

In order to represent the invariants
$I_{ijkl}$~\eqref{eq:integrandProjection}, we could separately
decompose the index pairs $(\alpha_1,\alpha_2)$,
$(\alpha_3,\alpha_4)$, $(a_1,a_2)$, and $(a_3,a_4)$ into one symmetric
and one antisymmetric tensor each. But we cannot expect that the
coefficients of this decomposition are polynomial. However, we find
that a polynomial decomposition can be achieved if we include a second
decomposition ``channel'', where we decompose the index pairs
$(\alpha_1,\alpha_4)$, $(\alpha_2,\alpha_3)$, $(a_1,a_4)$, and
$(a_2,a_3)$ into the same symmetric and antisymmetric
tensors~\eqref{eq:epstensx}--\eqref{eq:tripleytens}.

\paragraph{Representation of Invariants.}

The expression for the components $I_{ijkl}$ can be
computed directly (up to a sign) from their definition~\eqref{eq:integrandProjection}
as the determinant of the $16\times 16$ matrix with entries
\begin{equation}\label{eq:Zdef}
	(Z_{i,\alpha c})^{AB}=x_{i,\alpha}^Ay_{i,c}^{B}.
\end{equation}
The rows of this matrix run over the 16 values of
$(i,\alpha,c)$ belonging to the 16 remaining $\hat\rho$'s
in~\eqref{eq:integrandProjection}, whereas the columns run over the
different values of $A,B$ (both running from~1 to~4).
In fact, to get the overall sign correct, it can be useful to instead view
$I_{i_1i_2i_3i_4}^{\alpha_1\alpha_2\alpha_3\alpha_4,c_1c_2c_3c_4}$ as
a determinant of the 20$\times$20 matrix whose rows are
indexed by all 20 possible values of $(i \alpha c)$. The first four
columns are then all zeros, except for a single~1 in column~$r$, in the row indexed
by $(i_r \alpha_rc_r)$ for $r=1,\dots,4$. Then the remaining 16 columns are
labeled by $(AB)$ and have entries $(Z_{i,\alpha c})^{AB}$,
\ie they form $Z$, extended to all 20 values of $(i\alpha c)$. Thus
the first 4 columns of this 20$\times$20 matrix simply single out the
appropriate 16$\times$16 minor of the remaining 20$\times$16 matrix,
multiplied by the correct overall sign.

In the rest
of this section, we wish to rewrite the resulting expression in terms
of $x$ and $y$ tensors. To do this, we choose an appropriate conformal
frame for $x_i$, $y_i$, which makes the above 20$\times$20 matrix
sparse enough to obtain the determinant symbolically.
We then write down an appropriate covariant ansatz for the tensor, as
we describe below, and match coefficients in the same frame.

Due to the antisymmetry~\eqref{eq:InvAntisymm},
we only need to consider the following five cases:
\begin{equation}
I_{1111}
\,,\qquad
I_{1112}
\,,\qquad
I_{1122}
\,,\qquad
I_{1123}
\,,\qquad
I_{1234}
\,.
\label{eq:fiveIcases}
\end{equation}
All other invariants are related to these by permutations and/or
relabeling of the point indices, which we choose to be $1,2,3,4$ here.
We find that the projections~\eqref{eq:integrandProjection} can be
decomposed as follows:
\begin{equation}
I_{\underline{i}}^{\alpha_1\dots\alpha_4,c_1\dots c_4}
=
X_{\underline{i}}^{\mathbold{A},\alpha_1\dots\alpha_4}
M_{\underline{i},\mathbold{AB}}
Y_{\underline{i}}^{\mathbold{B},c_1\dots c_4}
\,,
\label{eq:IfromMatrix}
\end{equation}
where $M_{\underline{i}}$ is an $n_{\underline{i}}\times{n_{\underline{i}}}$
numerical matrix,
$\mathbold{A},\mathbold{B}=1,\dots,n_{\underline{i}}$ with
$n_{\underline{i}}=12,24,32,36,42$ for
$\underline{i}=1111,1112,1122,1123,1234$,
$X_{\underline{i}}^{\mathbold{A},\alpha_1\dots\alpha_4}$ is a vector
whose entries are products of
tensors~\eqref{eq:epstensx}--\eqref{eq:triplextens} with scalar
coefficients, and
$Y_{\underline{i}}=\eval{X_{\underline{i}}}_{x \rightarrow y}$. For
example, for the simplest invariant $I_{1111}$, we find
\begin{equation}
X_{1111}^{\alpha_1\dots\alpha_4}=
\begin{pmatrix}
\eps^{\alpha_1\alpha_2} \eps^{\alpha_3\alpha_4} x_{25}^4 x_{34}^4\\
\eps^{\alpha_1\alpha_2} \eps^{\alpha_3\alpha_4} x_{24}^2 x_{25}^2 x_{34}^2 x_{35}^2\\
\eps^{\alpha_1\alpha_2} \eps^{\alpha_3\alpha_4} x_{24}^4 x_{35}^4\\
\eps^{\alpha_1\alpha_2} \eps^{\alpha_3\alpha_4} x_{23}^2 x_{25}^2 x_{34}^2 x_{45}^2\\
\eps^{\alpha_1\alpha_2} \eps^{\alpha_3\alpha_4} x_{23}^2 x_{24}^2 x_{35}^2 x_{45}^2\\
\eps^{\alpha_1\alpha_2} \eps^{\alpha_3\alpha_4} x_{23}^4 x_{45}^4\\
\eps^{\alpha_1\alpha_4} \eps^{\alpha_2\alpha_3} x_{25}^4 x_{34}^4\\
\eps^{\alpha_1\alpha_4} \eps^{\alpha_2\alpha_3} x_{24}^2 x_{25}^2 x_{34}^2 x_{35}^2\\
\eps^{\alpha_1\alpha_4} \eps^{\alpha_2\alpha_3} x_{24}^4 x_{35}^4\\
\eps^{\alpha_1\alpha_4} \eps^{\alpha_2\alpha_3} x_{23}^2 x_{25}^2 x_{34}^2 x_{45}^2\\
\eps^{\alpha_1\alpha_4} \eps^{\alpha_2\alpha_3} x_{23}^2 x_{24}^2 x_{35}^2 x_{45}^2\\
\eps^{\alpha_1\alpha_4} \eps^{\alpha_2\alpha_3} x_{23}^4 x_{45}^4
\end{pmatrix}
,\quad
M_{1111}=\brk*{
\begin{array}{@{\,}c@{\:}c@{\:}c@{\:}c@{\:}c@{\:}c@{\:}c@{\:}c@{\:}c@{\:}c@{\:}c@{\:}c@{}}
0 &  0 &  0 &  0 &  0 &  0 &  0 &  0 &  0 &  0 & -1 &  0 \\
0 &  0 &  0 &  0 &  0 &  0 &  0 &  0 &  0 &  1 &  1 & -1 \\
0 &  0 &  0 &  0 &  0 &  0 &  0 &  0 &  0 & -1 &  0 &  0 \\
0 &  0 &  0 &  0 &  0 &  0 &  0 &  1 & -1 &  0 &  1 &  0 \\
0 &  0 &  0 &  0 &  0 &  0 & -1 &  1 &  0 &  1 &  0 &  0 \\
0 &  0 &  0 &  0 &  0 &  0 &  0 & -1 &  0 &  0 &  0 &  0 \\
0 &  0 &  0 &  0 &  1 &  0 &  0 &  0 &  0 &  0 &  0 &  0 \\
0 &  0 &  0 & -1 & -1 &  1 &  0 &  0 &  0 &  0 &  0 &  0 \\
0 &  0 &  0 &  1 &  0 &  0 &  0 &  0 &  0 &  0 &  0 &  0 \\
0 & -1 &  1 &  0 & -1 &  0 &  0 &  0 &  0 &  0 &  0 &  0 \\
1 & -1 &  0 & -1 &  0 &  0 &  0 &  0 &  0 &  0 &  0 &  0 \\
0 &  1 &  0 &  0 &  0 &  0 &  0 &  0 &  0 &  0 &  0 &  0
\end{array}
}.
\label{eq:M1111}
\end{equation}
The next-simplest invariant is $I_{1122}$, which has the form%
\footnote{The representation of $V_{1122}$ contains tensors of the
form $x_{i,m,i}$ and therefore is an exception to the rule stated
below~\eqref{eq:ximiepsrelation}. We chose this representation in
order to present $V_{1122}$ and $V_{1212}$ uniformly.}
\begin{gather}\label{320}
X_{1122}^{\alpha_1\dots\alpha_4}=
\begin{pmatrix}
V_{1122}^{\alpha_1\alpha_2,\alpha_3\alpha_4} \\[0.5ex]
V_{1212}^{\alpha_1\alpha_4,\alpha_2\alpha_3}
\end{pmatrix}
\,,\qquad
M_{1122}=
\frac{1}{128}
\begin{pmatrix}
0 & C \\ -C\transpose & 0
\end{pmatrix}
\,,\qquad
\text{with}
\\[1.5ex]\nn
V_{ijkl}^{\alpha_1\alpha_2,\alpha_3\alpha_4}=
\left(
\begin{array}{@{}r@{\,}l@{\,}l@{}}
                  & x_{i,345,j}^{\alpha_1 \alpha_2} & x_{k,345,l}^{\alpha_3 \alpha_4} \\
x_{45}^4          & x_{i,3,  j}^{\alpha_1 \alpha_2} & x_{k,3,  l}^{\alpha_3 \alpha_4} \\
x_{35}^2 x_{45}^2 & x_{i,3,  j}^{\alpha_1 \alpha_2} & x_{k,4,  l}^{\alpha_3 \alpha_4} \\
x_{34}^2 x_{45}^2 & x_{i,3,  j}^{\alpha_1 \alpha_2} & x_{k,5,  l}^{\alpha_3 \alpha_4} \\
x_{45}^2          & x_{i,3,  j}^{\alpha_1 \alpha_2} & x_{k,345,l}^{\alpha_3 \alpha_4} \\
x_{35}^2 x_{45}^2 & x_{i,4,  j}^{\alpha_1 \alpha_2} & x_{k,3,  l}^{\alpha_3 \alpha_4} \\
x_{35}^4          & x_{i,4,  j}^{\alpha_1 \alpha_2} & x_{k,4,  l}^{\alpha_3 \alpha_4} \\
x_{34}^2 x_{35}^2 & x_{i,4,  j}^{\alpha_1 \alpha_2} & x_{k,5,  l}^{\alpha_3 \alpha_4} \\
x_{35}^2          & x_{i,4,  j}^{\alpha_1 \alpha_2} & x_{k,345,l}^{\alpha_3 \alpha_4} \\
x_{34}^2 x_{45}^2 & x_{i,5,  j}^{\alpha_1 \alpha_2} & x_{k,3,  l}^{\alpha_3 \alpha_4} \\
x_{34}^2 x_{35}^2 & x_{i,5,  j}^{\alpha_1 \alpha_2} & x_{k,4,  l}^{\alpha_3 \alpha_4} \\
x_{34}^4          & x_{i,5,  j}^{\alpha_1 \alpha_2} & x_{k,5,  l}^{\alpha_3 \alpha_4} \\
x_{34}^2          & x_{i,5,  j}^{\alpha_1 \alpha_2} & x_{k,345,l}^{\alpha_3 \alpha_4} \\
x_{45}^2          & x_{i,345,j}^{\alpha_1 \alpha_2} & x_{k,3,  l}^{\alpha_3 \alpha_4} \\
x_{35}^2          & x_{i,345,j}^{\alpha_1 \alpha_2} & x_{k,4,  l}^{\alpha_3 \alpha_4} \\
x_{34}^2          & x_{i,345,j}^{\alpha_1 \alpha_2} & x_{k,5,  l}^{\alpha_3 \alpha_4} \\
\end{array}
\right)
\,,\qquad
C=
\left(
\begin{array}{@{}r@{\:\:}r@{\:\:}r@{\:\:}r@{\:\:}r@{\:\:}r@{\:\:}r@{\:\:}r@{\:\:}r@{\:\:}r@{\:\:}r@{\:\:}r@{\:\:}r@{\:\:}r@{\:\:}r@{\:\:}r@{}}
       1 & \bar{1} &       1 &       1 &       0 &       1 & \bar{1} &       1 &       0 &       1 &       1 & \bar{1} &       0 &       0 &       0 &       0 \\
       1 & \bar{1} &       1 &       1 &       0 &       1 & \bar{1} & \bar{3} &       0 &       1 & \bar{3} & \bar{1} &       0 &       0 &       0 &       0 \\
 \bar{1} &       1 & \bar{1} &       1 &       0 & \bar{1} &       1 &       1 &       0 &       1 &       1 & \bar{3} & \bar{2} &       0 &       0 & \bar{2} \\
 \bar{1} &       1 &       1 & \bar{1} &       0 &       1 & \bar{3} &       1 &       2 & \bar{1} &       1 &       1 &       0 &       0 &       2 &       0 \\
       0 &       0 &       0 &       0 &       1 &       0 &       0 & \bar{2} & \bar{1} &       0 &       2 &       0 & \bar{1} & \bar{1} &       1 &       1 \\
 \bar{1} &       1 & \bar{1} &       1 &       0 & \bar{1} &       1 &       1 &       0 &       1 &       1 & \bar{3} &       2 &       0 &       0 &       2 \\
       1 & \bar{1} &       1 & \bar{3} &       0 &       1 & \bar{1} &       1 &       0 & \bar{3} &       1 & \bar{1} &       0 &       0 &       0 &       0 \\
 \bar{1} & \bar{3} &       1 &       1 & \bar{2} &       1 &       1 & \bar{1} &       0 &       1 & \bar{1} &       1 &       0 & \bar{2} &       0 &       0 \\
       0 &       0 &       0 &       2 & \bar{1} &       0 &       0 &       0 &       1 & \bar{2} &       0 &       0 & \bar{1} &       1 & \bar{1} &       1 \\
 \bar{1} &       1 &       1 & \bar{1} &       0 &       1 & \bar{3} &       1 & \bar{2} & \bar{1} &       1 &       1 &       0 &       0 & \bar{2} &       0 \\
 \bar{1} & \bar{3} &       1 &       1 &       2 &       1 &       1 & \bar{1} &       0 &       1 & \bar{1} &       1 &       0 &       2 &       0 &       0 \\
       1 & \bar{1} & \bar{3} &       1 &       0 & \bar{3} & \bar{1} &       1 &       0 &       1 &       1 & \bar{1} &       0 &       0 &       0 &       0 \\
       0 &       0 & \bar{2} &       0 & \bar{1} &       2 &       0 &       0 & \bar{1} &       0 &       0 &       0 &       1 &       1 &       1 & \bar{1} \\
       0 &       0 &       0 &       0 &       1 &       0 &       0 &       2 & \bar{1} &       0 & \bar{2} &       0 & \bar{1} & \bar{1} &       1 &       1 \\
       0 &       0 &       0 & \bar{2} & \bar{1} &       0 &       0 &       0 &       1 &       2 &       0 &       0 & \bar{1} &       1 & \bar{1} &       1 \\
       0 &       0 &       2 &       0 & \bar{1} & \bar{2} &       0 &       0 & \bar{1} &       0 &       0 &       0 &       1 &       1 &       1 & \bar{1}
\end{array}
\right)
\,,
\end{gather}
where we used the compact notation $\bar{n}\equiv-n$.
The representations of the other invariants are too lengthy to
display. We include them in the \mathematica file
\ancfile{invPackage.wl}.%
\footnote{In that file, the lists \texttt{rrtensm1111}, \ldots, \texttt{rrtensm1234}
hold the pairs $\{M_{\underline{i}},X_{\underline{i}}\}$ for the five
cases~\eqref{eq:fiveIcases}. For any point labels
$i,j,k,l\in\set{1,\dots,5}$, the function \texttt{rrtensmany} returns the
corresponding triple
$\{M_{\underline{i}},X_{\underline{i}},Y_{\underline{i}}\}$, which it
obtains by relabeling one of the five cases.}

We can make several observations about these invariant representations:
\begin{itemize}

 \item The matrix $M_{ijkl}$ is always antisymmetric, which means that
$I_{ijkl}$ is antisymmetric under swapping $x$ and $y$ together with their accompanying indices
\begin{equation}
I_{ijkl}^{\alpha\beta\gamma\delta,abcd}(x,y) = -I_{ijkl}^{abcd,\alpha\beta\gamma\delta}(y,x)\,.
\end{equation}
This antisymmetry can be directly seen from the determinant structure underlying the superinvariants \eqref{eq:Zdef}.
On the $20\times20$ matrix described below~\eqref{eq:Zdef}, this exchange amounts to simultaneously exchanging $A\leftrightarrow B$ and $\alpha\leftrightarrow c$. On the column side, the map $(A,B)\mapsto(B,A)$ pairs the off-diagonal entries $(12)\leftrightarrow(21)$, $(13)\leftrightarrow(31)$, etc. into six disjoint transpositions among the 16 possible $(A,B)$, while the diagonal pairs $(11),(22),(33),(44)$ remain fixed. Hence the induced permutation of the column labels is even. On the row side, for each of the five points $i$ the swap $(\alpha,c)\mapsto(c,\alpha)$ interchanges only $(i,1,2)\leftrightarrow(i,2,1)$ and leaves $(i,1,1)$ and $(i,2,2)$ fixed, giving one transposition per $i$ and thus a product of five disjoint transpositions in total, \ie an odd permutation of the 20 row labels.
Thus overall we arrive at an odd permutation of the
$20\times20$ matrix and so the determinant acquires a minus sign.

\item It is interesting that matrices $M_{1111}$ and $M_{1122}$ only have off-diagonal blocks. The same is
true for $M_{1112}$, but not for $M_{1123}$ and $M_{1234}$. This is related to the fact that we found a canonical basis for the former cases that splits naturally into two halves (see~\eqref{320} for example), whereas for the latter ones we could not find a similar canonical basis.

\item
The case $I_{1111}$ reproduces the well-known four-point superinvariant which
appears as a factor in the correlator of four stress-tensor multiplets (at points
$2,3,4,5$), multiplied by a completely antisymmetric $\alg{sl}(2)$ tensor:
\begin{equation}
  I_{1111}^{\alpha_1\dots\alpha_4,c_1\dots c_4}=
\brk{
 \eps^{\alpha_1\alpha_4}\eps^{\alpha_2\alpha_3}\eps^{c_1c_2}\eps^{c_3c_4}
-\eps^{\alpha_1\alpha_2}\eps^{\alpha_3\alpha_4}\eps^{c_1c_4}\eps^{c_2c_3}
}\,
x_{23}^2 x_{24}^2 x_{25}^2 x_{34}^2 x_{35}^2 x_{45}^2
R_{2345}
\,,
\end{equation}
where $R_{2345}$ is the unique four-point superconformal invariant~\cite{Eden:2000bk},
\begin{align}
R_{2345}=\mathord{}
    &g_{25}^2
	g_{34}^2 x_{25}^2 x_{34}^2-g_{24} g_{25} g_{34} g_{35} x_{25}^2
	x_{34}^2-g_{23} g_{25} g_{34} g_{45} x_{25}^2 x_{34}^2
	+g_{23} g_{24}
	g_{35} g_{45} x_{25}^2 x_{34}^2
	\notag\\
	\mathord{}+\mathord{}&g_{24}^2 g_{35}^2 x_{24}^2
	x_{35}^2
	-g_{24} g_{25} g_{34} g_{35} x_{24}^2 x_{35}^2+g_{23} g_{25}
	g_{34} g_{45} x_{24}^2 x_{35}^2-g_{23} g_{24} g_{35} g_{45} x_{24}^2
	x_{35}^2\notag\\
	\mathord{}+\mathord{}&g_{23}^2 g_{45}^2 x_{23}^2 x_{45}^2+g_{24} g_{25} g_{34}
	g_{35} x_{23}^2 x_{45}^2-g_{23} g_{25} g_{34} g_{45} x_{23}^2
	x_{45}^2-g_{23} g_{24} g_{35} g_{45} x_{23}^2 x_{45}^2
\,,
\label{eq:I1111explicit}
\end{align}
and the combination of~$\eps$ symbols is completely antisymmetric under
simultaneous permutations of~$\alpha$ and~$c$ indices.
In particular,
\begin{equation}
R_{2345}
=
\frac{1}{12}\,\frac{
\eps_{\alpha_1\alpha_4}\eps_{\alpha_2\alpha_3}
I_{1111}^{\alpha_1\dots\alpha_4,c_1\dots c_4}
\eps_{c_1c_2}\eps_{c_3c_4}
}{
x_{23}^2 x_{24}^2 x_{25}^2 x_{34}^2 x_{35}^2 x_{45}^2
}
\,.
\label{eq:RFactor}
\end{equation}
\item We can already anticipate that neither $\superI_{1111}$ nor
$\superI_{1112}$ can appear in
the supercorrelator $G_n$, since their projections
$I_{1111}$ and $I_{1112}$ have weights $(02222)$ and $(\half
\sfrac{3}{2}222)$ in the variables $(y_1,\dots,y_5)$, and these
weights cannot be completed to $(22222)$ without introducing
non-polynomial $y$-terms.
\end{itemize}
%

\paragraph{Reconstruction of \texorpdfstring{$\superI$}{calI} from \texorpdfstring{$I$}{I}.
\label{sec:ReconstructionOfsuperIfromI}}

Above, we constructed explicit representations of the components
$I_{ijkl}$, which are projections of the superinvariants
$\superI_{ijkl}$ onto their coefficients of $\rho_6^4\dots\rho_{5+\ell}^4$~\eqref{eq:integrandProjection},
but not of the full superconformal invariants themselves. One could in principle obtain covariant expressions for any other component of $\superI_{ijkl}$ using similar (but more intricate) methods, but here we show that it is actually possible to reconstruct the full superconformal invariant
$\superI_{ijkl}$ directly from its projection $I_{ijkl}$ and we describe how to do this.

The integration over $\dd[16]\Xi$ in the
definition~\eqref{eq:superinvariantDef} projects $16$ factors
$\hat{\rho}$ to their $x.y$ components, and projects all other $4\ell$
factors~$\hat{\rho}$ to the undeformed~$\rho$. The
reduction~\eqref{eq:integrandProjection} then picks the component
where these $4\ell$ factors $\rho$ are on the points $6,\dots,5+\ell$.
This is equivalent to setting $\rho_1,\dots,\rho_5$ to zero,
\begin{equation}
I_{ijkl}\rho_6^4\dots\rho_{5+\ell}^4=\eval*{\superI_{ijkl}}_{\rho_1,\dots,\rho_5\to0}
\,,
\end{equation}
where we assume that $i,j,k,l\leq5$ (otherwise $I_{ijkl}=0$). Now note that there is  a specific supersymmetry transformation which can turn off variables $\rho_1,\dots,\rho_5$ in the tensor $\superI_{ijkl}$. Namely, we transform $\rho_{i,\alpha
c}\to\hat{\rho}_{i,\alpha c}=\rho_{i,\alpha c}+x_{i,\alpha}^A\Xi_{AB}y_{i,c}^{B}$~\eqref{eq:rhohat} with the parameters
$\Xi_{AB}$ chosen such that the sixteen components $\rho_{i,\alpha c}$,
$i=1,\dots,5$ that remain after taking the four fermionic derivatives
in~\eqref{eq:superinvariantDef} are shifted to zero. To this end, we
collect these sixteen components $\rho_{i,\alpha c}$ in a
sixteen-dimensional vector $\rho$, and write their
transformation~\eqref{eq:rhohat} as a matrix equation
\begin{equation}
\hat\rho = \rho+Z\,\Xi
\,,
\end{equation}
where $\Xi$ is a sixteen-dimensional vector with
components $\Xi_{AB}$, and $Z$ is the $16\times16$ matrix discussed in~\eqref{eq:Zdef}, whose rows and columns are
indexed by the multi-indices $\brk{i,\alpha c}$ and $\brk{A,B}$, and
whose elements are
$
	(Z_{i,\alpha c})^{AB}=x_{i,\alpha}^Ay_{i,c}^B.
$
Now, by setting
\begin{equation}
\Xi=-Z^{-1}\rho
\,,
\label{eq:XiForProjection}
\end{equation}
we achieve
\begin{equation}
\hat{\rho}=\rho-Z\,Z^{-1}\rho=0
\,,
\end{equation}
so the transformed $\rho$s vanish as desired. In other words:
\begin{equation}
\superI_{ijkl}(\rho)=\superI_{ijkl}(\hat \rho)=\eval*{\superI_{ijkl}(\hat \rho)}_{\hat \rho_1,\dots,\hat \rho_5\to0}=I_{ijkl}\hat \rho_6^4\dots \hat \rho_{5+\ell}^4, \qquad \hat \rho_m =\rho_m+x_m\Xi y_m
\,,
\label{eq:IfromSusyTrans}
\end{equation}
where the supersymmetry transformation acts on all
Grassmann variables $\rho_m$, $m=1,\dots,5+\ell$, and the transformation parameters $\Xi$
are defined by~\eqref{eq:XiForProjection}. The first equality is simply the statement that $\superI$ is a superconformal invariant and the second follows because $\hat \rho_m=0, m=1,\dots,5$ for all $\hat \rho$ that $\superI_{ijkl}$ depends on. But now it is immediate
that we can reconstruct $\superI_{ijkl}$ from $I_{ijkl}$:
\begin{align}
\superI_{ijkl}&=
I_{ijkl}
\prod_{m=6}^{5+\ell}\prod_{\alpha,c}\brk*{\rho_{m,\alpha c}+x_{m,\alpha}^A\,\Xi_{AB}\,y_{m,c}^B}
\,.
\label{eq:fromItoSuperI}
\end{align}
The relations~\eqref{eq:IfromSusyTrans} and~\eqref{eq:fromItoSuperI}
hold for each component separately, \ie for fixed labels $i,j,k,l$ and
fixed $\alg{sl}(2)$ indices $\alpha_1,\dots,\alpha_4$ and
$c_1,\dots,c_4$.
They do not hold for all components at once, since the parameters~$\Xi$ in~\eqref{eq:XiForProjection}
depend on the sixteen components~$\rho_{i,\alpha c}$ that remain after
the four derivatives, and therefore in general change with the labels
and the indices.%
\footnote{An exception is the invariant $\superI_{1111}$,
whose four derivatives all act on~$\rho_1$. Since $\rho_1$ has only
four components, a component of~$\superI_{1111}$ is non-vanishing only
if each of them is differentiated once. For every non-vanishing
component, the sixteen undifferentiated components are therefore those
of the points $2,\dots,5$, so that the parameters~$\Xi$ are the same for all
components of~$\superI_{1111}$.}

In the above argument, we assumed that $i,j,k,l\leq5$, \ie all four
derivatives in~\eqref{eq:superinvariantDef} act on the first five
points. For other superinvariants $\superI_{ijkl}$, where any of
$i,j,k,l$ is greater than five, the projection $I_{ijkl}$ is trivially
zero, and the superinvariant $\superI_{ijkl}$ can obviously not be
restored from it. This is however not an issue in our correlator
bootstrap. The correlator is completely permutation symmetric,
therefore we can always relate all $I_{ijkl}$ back to cases with
$i,j,k,l\leq5$ by applying permutations, and then the above analysis
applies.

In conclusion, any projected invariant $I_{ijkl}$ has a unique uplift
to a corresponding superinvariant $\superI_{ijkl}$, entry by entry in
its tensorial structure.
The argument above does not directly translate to the fully
contracted, permutation-symmetric combinations of invariants that
enter our ansatz for the correlator (since each component of each invariant needs a different reconstruction process). That the ansatz and correlator still have
unique uplifts is shown by a separate argument in
\secref{sec:projectionInjective} below.

\paragraph{Twist Constraints.}

Finally we note that the tensor invariants automatically satisfy both
the ``Drukker--Plefka'' twist~\cite{Drukker:2009sf} and the
``chiral algebra'' twist~\cite{Beem:2013sza}. Thus all half-BPS
correlators of any charge and loop order built from these invariants
will automatically satisfy these twist constraints.
We can see that these constraints are satisfied by simply applying
them on each of the tensor invariants derived above and verifying. But
we can also see why they are satisfied directly from their definition
and in particular their description as determinants of 16$\times$16
(or $20\times20$)
matrices, as described below~\eqref{eq:Zdef}.

The chiral algebra twist~\cite{Beem:2013sza} in this context involves first placing all
$x$ and all $y$ coordinates on a common two-plane, and then setting one of the two
$x$ coordinates to coincide with one of the two $y$ coordinates. We
can implement this by setting
\begin{equation} \label{2dplane}
	x^A_{i,\alpha}=\begin{pmatrix}
		1&0&x_i&0\\0&1&0&\bar x_i
	\end{pmatrix} \qquad y^B_{i,c}=\begin{pmatrix}
		1&0&y_i&0\\0&1&0&\bar y_i
\end{pmatrix}\;,\end{equation}
so  each point now has only two $x$ and two $y$ coordinates  $x_i,\bar x_i, y_i, \bar y_i$. We then perform the twist by setting $\bar y_i=\bar x_i$.  To  see that
all tensor invariants (and hence also scalar invariants) vanish under
this limit, consider the 16$\times$16 matrix with components $
(Z_{i,\alpha c})^{AB}=x_{i,\alpha}^Ay_{i,c}^B$ in~\eqref{eq:Zdef}
whose determinant gives the invariant. On the 2d
plane~\eqref{2dplane}, the column of this 16$\times$16 matrix labeled
by $A=4,B=2$ has components $(Z_{i,\alpha c})^{42}=\bar x_i
\delta_\alpha^2\delta_c^2$, whereas the column labeled by $A=2,B=4$
has components $(Z_{i,\alpha c})^{24}=\bar y_i
\delta_\alpha^2\delta_c^2$. Thus when we set $\bar y_i=\bar x_i$ these
two columns become equal and so the determinant and hence the
invariant vanishes.

The Drukker--Plefka twist~\cite{Drukker:2009sf} is simpler to
describe, simply being the limit $x_i\to y_i$ for $i=1,\dots,n$,
but it is harder to show that the tensor invariants vanish under this
limit.
To see this, we consider a change of basis for the matrix $(Z_{i,\alpha
c})^{AB}$. We split the columns labeled by the multi-index $\{AB\}$
into 10 symmetric and 6 antisymmetric combinations $\{AB\}
\rightarrow \{(AB),[AB]\}$. Similarly, we split the rows, labeled by the
multi-index $\{i\alpha c\}$, into symmetric and
antisymmetric combinations $\{i\alpha c\} \rightarrow \{i(\alpha
c),i[\alpha c]\}$.
Now note that after the Drukker--Plefka twist $x_{i,\alpha}^A \rightarrow y_{i,\alpha}^A$ all the components
\begin{equation}
	Z_{\{i,(\alpha c)\}}^{\{[AB]\}}= x_{i,\alpha}^A y_{i,c}^B-x_{i,\alpha}^B y_{i,c}^A+x_{i,c}^Ay_{i,\alpha}^B-x_{i,c}^B y_{i,\alpha}^A\rightarrow 0\,.
\end{equation}
There are at most five antisymmetric combinations $i[\alpha c]$, hence
$Z$ has at least an $11\times6$ zero submatrix in this basis. The
determinant of such a matrix is zero (an $n\times n$
matrix containing a $k\times m$ zero submatrix with $k+m>n$ is
necessarily degenerate).

\subsection{Scalar Invariants}
\label{sec:scalarinv}

\paragraph{Scalar Invariants.}

The supercorrelators~\eqref{Gnkl} are scalar gauge-invariant
functions, whereas the superinvariants~\eqref{eq:superinvariantDef}
are tensors in the internal $\alg{sl}(2)$ gauge groups. To expand the
supercorrelators in a basis of superinvariants, we need to construct
the complete space of scalar invariants $\superI$ that can be
constructed out of the tensor invariants
$\superI_{i_1i_2i_3i_4}^{\alpha_1\alpha_2\alpha_3\alpha_4,c_1c_2c_3c_4}$~\eqref{eq:superinvariantDef}.
Since the supercorrelators~\eqref{Gnkl} are evaluated at Born level,
they are
polynomial functions of $x$ and $y$ (after factoring out an overall
denominator). To find a basis of invariants that we can expand such
correlators in, we therefore must contract all $\alg{sl}(2)$ indices
of the invariants~\eqref{eq:superinvariantDef}:
\begin{equation}\label{eq:scalar_invariant}
\superI_{i_1\dots i_4}(\mathbold{x},\mathbold{y})
\equiv
\mathbold{x}_{\alpha_1\dots\alpha_4}
\superI_{i_1\dots i_4}^{\alpha_1\dots\alpha_4c_1\dots c_4}
\mathbold{y}_{c_1\dots c_4}
\,,
\end{equation}
where $\mathbold{x}_{\alpha_1\dots\alpha_4}$ and $\mathbold{y}_{c_1\dots
c_4}$ are polynomial tensors that are built out of the twistor
variables~$x_{i,\alpha}^A$ and $y_{i,a}^A$.
Below, we construct these tensors with upper indices,
$\mathbold{x}^{\alpha_1\dots\alpha_4}$, and lower their indices with
$\eps_{\alpha\beta}$ as for the twistors, $x_{i,\alpha}^A=x_i^{\beta A}\eps_{\beta\alpha}$.
The polynomial numerator of the correlator~\eqref{eq:20primeSupercorrelatorAnsatz} then must be a
linear combination of such scalar invariants, with coefficients that
are scalar polynomial functions of $x$ and $y$. To exhaust the space
of scalar invariants that can contribute to the correlator, we must
find complete bases of four-tensors
$\mathbold{x}^{\alpha_1\alpha_2\alpha_3\alpha_4}$ and
$\mathbold{y}^{c_1c_2c_3c_4}$. Since the two spaces are equivalent, we
will focus on the basis of four-tensors~$\mathbold{x}$ (the basis for $\mathbold{y}$ tensors is the same after $x\to y$).

\paragraph{Tensors.}

The tensors~\eqref{eq:epstensx}--\eqref{eq:triplextens} that we used to represent the
tensorial invariants~\eqref{eq:integrandProjection} provide a basis of
$\alg{sl}(2)\times\alg{sl}(2)$ two-tensors. A basis of four-tensors
$\mathbold{x}^{\alpha_1\dots\alpha_4}$ is therefore given by all
possible two-products of such tensors.
These exhaust the space of four-tensors
by construction, and the resulting scalar invariants are polynomial,
also by construction. However, there are four-tensors that can
only be decomposed in these products with
\emph{rational} coefficients. Such invariants will be missed when we
include only \emph{polynomial} combinations of scalar invariants
constructed with products of~\eqref{eq:epstensx}--\eqref{eq:triplextens}.

To make sure we truly find the space of all scalar polynomial
invariants, let us construct all possible polynomial four-tensors from
scratch.
Due to $\alg{sl}(4)$ invariance,
any polynomial four-tensor must be a
product of $4(m+1)$ factors $x_i^{\alpha A}$, $m\geq0$,
whose $\alg{sl}(4)$ indices are contracted with $m+1$ factors of the
invariant tensor
$\eps_{ABCD}$. The simplest $m=0$ example is the
tensor~\eqref{eq:4xtensor}, $x_i^{\alpha A} x_j^{\beta B} x_k^{\gamma
C} x_l^{\delta D} \eps_{ABCD}$,
made of four factors $x_i^{\alpha A}$. In the more general case of
$m\geq1$, $4m$ of the local $\alg{sl}(2)$ indices must be contracted with
$2m$ factors of $\eps_{\alpha\beta}$, that is
$4m$ of the $x$ factors must come in pairs $x_i^{AB}=x_i^{\alpha
A}\eps_{\alpha\beta}x_i^{\beta B}$, \ie both $x_i$ are at the same
point $i$. That is,
\begin{equation}
\mathbold{x}^{\alpha_1..\alpha_4}
=
x_{i_1}^{\alpha_1 A_1}
x_{i_2}^{\alpha_2 A_2}
x_{i_3}^{\alpha_3 A_3}
x_{i_4}^{\alpha_4 A_4}
\mathbold{\eps}_{A_1A_2A_3A_4B_1C_1\dots B_{2m}C_{2m}}
x_{j_1}^{B_1C_1}
\cdots
x_{j_{2m}}^{B_{2m}C_{2m}}
\,,
\label{eq:xTensor}
\end{equation}
where $\mathbold{\eps}$ is some product of $(m+1)$ $\alg{sl}(4)$ $\eps$ tensors.

Now we claim that for $m\geq1$, it is always possible to ensure that every
$\alg{sl}(4)$ $\eps$ tensor in $\mathbold{\eps}$ is of the form $\eps_{B_iC_i**}$ for
some $i$, so it contains both indices belonging to the same $x$.
To see this, first note that each
$\eps$ must contain at least one $B_i$ or $C_i$ index ---
if that was not the case, then one of the $\eps$ factors must be
$\eps_{A_1A_2A_3A_4}$, in which
case~\eqref{eq:xTensor} reduces to the $m=0$ case~\eqref{eq:4xtensor}
multiplied with a scalar factor, hence we can exclude this case.
If some $\eps$ does not contain both indices $B_i$ and $C_i$ of some
point, we can use the following five-term Schouten identity
to bring it to this form%
\footnote{Explicitly:
$
  0=\eps_{ABCD}v_{E}
  +\eps_{EABC}v_{D}
  +\eps_{DEAB}v_{C}
  +\eps_{CDEA}v_{B}
  +\eps_{BCDE}v_{A}
$ for any $\alg{sl}(4)$ vector $v$.}
\begin{equation}
\eps_{B_iDEF}\eps_{C_i***}
=\tfrac{1}{2}\brk{\eps_{B_iDEF}\eps_{C_i***}-\eps_{C_iDEF}\eps_{B_i***}}
=\tfrac{3}{2}\,\eps_{B_iC_i[DE}\eps_{F]***}
\,,
\label{eq:xTensorSchouten}
\end{equation}
where we have used the antisymmetry of $x^{B_iC_i}$ in the first equality.
After repeatedly applying~\eqref{eq:xTensorSchouten}, all $m+1$ $\eps$
tensors of $\mathbold{\eps}$ have the form $\eps_{B_iC_i**}$, which
means that they are all simply lowering the indices of $m+1$ of the $2m$
factors $x^{B_iC_i}$ in~\eqref{eq:xTensor}. We thus end up with no
remaining $\eps$ tensors, $m+1$ factors $\tilde{x}_{BC}$ with lower
indices, and $m-1$ factors $x^{BC}$ with upper indices.%
\footnote{See \appref{app:notation} for details on the algebra.}
Four of the lower indices are $A_1,\dots,A_4$, all other indices are
contracted with each other. It is thus clear that the $2m$ factors
form a product of two tensors:
\begin{equation}
\brk{
\mathbold{\eps}.x_{j_1}\dots{x_{j_{2m}}}
}_{A_1A_2A_3A_4}
=
(\tilde{x}_i{x}_j\dots{\tilde{x}_k})_{A_1A_2}
(\tilde{x}_l{x}_m\dots{\tilde{x}_o})_{A_3A_4}
\,,
\end{equation}
where each factor is a
product of an odd number of matrices (such that $\tilde{x}$ and $x$
alternate), and the indices $A_1,\dots,A_4$ may also be distributed
differently. Besides the two tensors, there may be further factors
$\tr(\tilde{x}_ix_j\dots\tilde{x}_kx_l)$, but these are scalars that can
be dropped (we will be multiplying the scalar superinvariants we construct here by purely bosonic scalar factors later).

Next, we can restrict ourselves to fully antisymmetrized
products $\brk{\tilde{x}_{[i}x_j\dots\tilde{x}_{k]}}_{AB}$, since any
symmetric parts reduce to cases with
fewer factors $(x, \tilde{x})$
times scalar
coefficients, due to the Clifford algebra relations%
\footnote{See \eqref{eq:sigmaClifford}.}
\begin{equation}
(\tilde{x}_ix_j)_A{}^B+(\tilde{x}_jx_i)_A{}^B=-2\delta_A^Bx_{ij}^2
\,,\qquad
({x}_i\tilde{x}_j)^A{}_B+({x}_j\tilde{x}_i)^A{}_B=-2\delta^A_Bx_{ij}^2
\,.
\label{eq:xClifford}
\end{equation}
We thus find that, to exhaust the space of scalar polynomial superinvariants, it
is sufficient to consider
products of two factors of the form
\begin{tcolorbox}
\begin{equation}
x_{i,r_1r_2\dots r_p,j}^{\alpha\beta}
\equiv
-x_{i}^{\alpha A}
\brk{\tilde{x}_{[r_1}x_{r_2}\dots\tilde{x}_{r_p]}}_{AB}
x_{j}^{\beta B}
\label{eq:tensorFactorsGeneral}
\end{equation}
\end{tcolorbox}
for the tensors~\eqref{eq:xTensor} that contract the tensorial superinvariants
(for $m\geq1$).

We can make use of the following observations to further reduce the
set of two-tensors~\eqref{eq:tensorFactorsGeneral} we have to
consider:
\begin{itemize}
\item
The antisymmetric product
$\tilde{x}_{[r_1}x_{r_2}\dots\tilde{x}_{r_p]}$ vanishes for $p\geq7$,
which can be seen by transforming the antisymmetric matrices $x$ and
$\tilde{x}$ to six-dimensional vectors:%
\footnote{See~\eqref{eq:xSigmaChiral} and~\eqref{eq:xSigmaAntiChiral}.}
\begin{equation}
\brk{\tilde{x}_{[r_1}x_{r_2}\dots\tilde{x}_{r_p]}}_{AB}
=
x_{r_1}^{I_1}x_{r_2}^{I_2}\dots x_{r_p}^{I_p}
\brk{\tilde{\sigma}_{[I_1}\sigma_{I_2}\dots\tilde{\sigma}_{I_p]}}_{AB}\,.
\end{equation}
Since the $I_j$ can only take six different values, the
antisymmetrized product on the right-hand side is zero for $p\geq7$.
\item
In the tensor factors~\eqref{eq:tensorFactorsGeneral}, when
any of $r_1,r_2,\dots,r_p$ are equal to~$i$ or~$j$, we can use the Clifford
algebra~\eqref{eq:xClifford} as well as $\eps_{ABCD}x_i^{\alpha
A}x_i^{\beta B}x_i^{\gamma C}=0$ to reduce such cases to tensors with
lower $p$.
\item
Both $x_{i,m,i}^{\alpha\beta}$, and
$x_{i,mpqrs,i}^{\alpha\beta}$ are proportional to $\eps^{\alpha\beta}$
and thus we can exclude tensors of this form in the
contraction~\eqref{eq:scalar_invariant}. For $x_{i,m,i}$, the
relation is~\eqref{eq:ximiepsrelation}. For $x_{i,mpqrs,i}$, we can
compute explicitly:%
\footnote{The square brackets denote antisymmetrization of the labels
$2,\dots,6$ with unit weight, see~\eqref{eq:antisymmetrization}.}
\begin{align}
x_{1,23456,1}^{\alpha\beta}
&=-x_1^{\alpha A}x_{[2,AB}x_3^{BC}x_{4,CD}x_5^{DE}x_{6],EF}x_1^{\beta F}
\nn\\
&=\half\eps^{\alpha\beta}x_1^{FA}x_{[2,AB}x_3^{BC}x_{4,CD}x_5^{DE}x_{6],EF}
\nn\\
&=\half\eps^{\alpha\beta}\tr(\sigma_I\tilde\sigma_J\sigma_K\tilde\sigma_L\sigma_M\tilde\sigma_N)x_1^{I}x_{[2}^Jx_3^{K}x_{4}^Lx_5^{M}x_{6]}^N
\nn\\
&=\half\eps^{\alpha\beta}\tr(\sigma_I\tilde\sigma_{[J}\sigma_K\tilde\sigma_L\sigma_M\tilde\sigma_{N]})x_1^{I}x_{2}^Jx_3^{K}x_{4}^Lx_5^{M}x_{6}^N
\,,
\end{align}
where the second equality follows from the antisymmetry of $x_{[23456],AF}$.
Using the algebra identities~\eqref{eq:sigmaCliff}, \eqref{eq:4sigmatrace},
and~\eqref{eq:6sigmatrace}, we can see that
\begin{multline}
\tr(\sigma_I\tilde\sigma_{[J}\sigma_K\tilde\sigma_L\sigma_M\tilde\sigma_{N]})
=\\
\tr(\sigma_{[I}\tilde\sigma_{J}\sigma_K\tilde\sigma_L\sigma_M\tilde\sigma_{N]})
+10\eta_{I[J}
\tr(\sigma_{K}\tilde\sigma_L\sigma_M\tilde\sigma_{N]})
=32\eps_{IJKLMN}
\,,
\end{multline}
and therefore%
\footnote{This reduction shows that we must
include $\det(x_i,x_j,x_k,x_m,x_p,x_q)$ as scalar
prefactors when constructing the full correlator ansatz.
Such scalars will contribute to the parity-odd part of the correlator.}
\begin{equation}\label{eq:5x_to_eps_times_det}
x_{1,23456,1}^{\alpha\beta}
=16\eps^{\alpha\beta}\eps_{IJKLMN}
x_1^{I}x_{2}^Jx_3^{K}x_{4}^Lx_5^{M}x_{6}^N
=16\eps^{\alpha\beta}\det(x_1,x_2,x_3,x_4,x_5,x_6)
\,.
\end{equation}

\item
For $i\neq j$, the tensors with $p=5$ do not reduce in the
same way. In six dimensions, the antisymmetric
product of five factors is a single six-vector:
\begin{equation}
\brk{\tilde{x}_{[r_1}x_{r_2}\tilde{x}_{r_3}x_{r_4}\tilde{x}_{r_5]}}_{AB}
=4\,\tilde{\sigma}_{I,AB}v^I
\,,\qquad
v_I=\eps_{IJKLMN}x_{r_1}^Jx_{r_2}^Kx_{r_3}^Lx_{r_4}^Mx_{r_5}^N
\,.
\label{eq:fiveProductDual}
\end{equation}
Hence $x_{i,r_1\dots r_5,j}^{\alpha\beta}$ is four times the
tensor $x_{i,m,j}^{\alpha\beta}$~\eqref{eq:singlextens} with
$x_m$ replaced by~$v$. But $v$ is not
a linear combination of the five points, since $v$ is orthogonal to
$x_{r_1},\dots,x_{r_5}$ and $v\cdot v\neq0$ for generic points.
Expanding $v$ in these five points and a sixth point~$x_s$ instead
gives
\begin{equation}
x^\epsilon_{r_1\dots r_5s}\,x_{i,r_1\dots r_5,j}^{\alpha\beta}
=-\sum_{\mathclap{k\in\set{r_1,\dots,r_5,s}}}
\adj(M)_{ks}\,x_{i,k,j}^{\alpha\beta}
\,,
\label{eq:fiveProductReduction}
\end{equation}
where $\adj(M)$ is the adjugate of the $6\times6$
matrix $M_{kl}=x_{kl}^2$, $k,l\in\set{r_1,\dots,r_5,s}$, with determinant
$\det M=-(x^\epsilon_{r_1\dots r_5s})^2$. Expressing $x_{i,r_1\dots
r_5,j}^{\alpha\beta}$ in terms of $x_{i,m,j}^{\alpha\beta}$ therefore requires the
denominator~$x^\epsilon_{r_1\dots r_5s}$, which leads out of the space of
polynomial tensors. Hence we keep the tensors with $p=5$ in the
basis. For $i=j$, the duality~\eqref{eq:fiveProductDual} together with
the relation~\eqref{eq:ximiepsrelation}
reproduces~\eqref{eq:5x_to_eps_times_det}.

\end{itemize}
We thus conclude that a complete basis of polynomial four-tensors is given
by
\begin{tcolorbox}[left=0.5em,right=0.5em]
\begin{equation}
\mathbold{x}^{\alpha_1\alpha_2\alpha_3\alpha_4}
\in
\begin{cases}
x_{i_1i_2i_3i_4}^{\alpha_1\alpha_2\alpha_3\alpha_4}
&
\\
\eps^{\alpha_1\alpha_2}
\times
\eps^{\alpha_3\alpha_4}
&
\\
\eps^{\alpha_1\alpha_2}
\times
x_{i_3,l_1\dots l_p,i_4}^{\alpha_3\alpha_4}
&
\\
x_{i_1,k_1\dots k_q,i_2}^{\alpha_1\alpha_2}
\times
x_{i_3,l_1\dots l_p,i_4}^{\alpha_3\alpha_4}
\,,
&
\end{cases}
\label{eq:BasisPolynomialTensors}
\end{equation}
up to permutations of $1,2,3,4$, where
\begin{equation}
p,q\in\set{1,3,5}
\,,\qquad
\set{i_1,i_2}\cap\set{k_1,\dots,k_q}=\emptyset
\,,\qquad
\set{i_3,i_4}\cap\set{l_1,\dots,l_p}=\emptyset
\,,
\end{equation}
and where we exclude tensors of the form
\begin{equation}
x_{i,m,i}^{\alpha\beta}
\qquad \text{or} \qquad
x_{i,mpqrs,i}^{\alpha\beta}
\,.
\end{equation}
\end{tcolorbox}
%

\paragraph{Ansatz Construction.}

We conclude that the space of scalar, polynomial invariants is spanned
by~\eqref{eq:scalar_invariant}, with tensors $\mathbold{x}$ as
in~\eqref{eq:BasisPolynomialTensors}, and tensors $\mathbold{y}$ also
as in~\eqref{eq:BasisPolynomialTensors} (with $x\to y$).
Thus a complete ansatz for the polynomial numerator
in~\eqref{gencorexp}
is given by a general linear
combination of these invariants, with coefficients that are
polynomials in the elementary scalar factors
\begin{equation}
x_{ij}^2
\,,\qquad
y_{ij}^2
\,,\qquad
x^\epsilon_{ijklmn}
\,,\qquad
y^\epsilon_{ijklmn}
\,,
\label{eq:scalarFactors}
\end{equation}
where
\begin{align}
x^\epsilon_{ijklmn}
&\equiv 8
\eps_{IJKLMN}x_i^I x_j^J x_k^K x_l^L x_m^M x_n^N
= 8\det(x_i,x_j,x_k,x_l,x_m,x_n)
\,,\\
y^\epsilon_{ijklmn}
&\equiv 8
\eps_{IJKLMN}y_i^I y_j^J y_k^K y_l^L y_m^M y_n^N
=8 \det(y_i,y_j,y_k,y_l,y_m,y_n)
\,.
\label{eq:xyepsdef}
\end{align}
While the pairwise distances $x_{ij}^2$, $y_{ij}^2 $ are basic
Lorentz and internal $\grp{SO}(6)$ invariants, the determinant-type
factors are parity-odd Lorentz\,/\,$\grp{SO}(6)$ invariants that may
contribute to the parity-odd part of the correlator starting at six points.
As noted in the tensor reduction~\eqref{eq:5x_to_eps_times_det},
their inclusion is necessary to span the full space of possible numerators.

The polynomial combination of invariants is bounded by the
scaling behavior
of the respective
correlator,
\begin{align}\label{eq:correlatorScalingAnyCharge}
	G_{n;\set{k_i}}(\lambda_i^{1/2}x_i,\mu_i^{1/2}y_i,\lambda_i^{1/2}\mu_i^{1/2} \rho_i)
    = \prod_{i=1}^{n}\lambda_i^{-k_i}\mu_i^{k_i}
    \;G_{n;\set{k_i}}(x_i,y_i,\rho_i)\,,
\end{align}
where $x_i=x_{i,\alpha}^A$, such that $x_{ij}^2\to
\lambda_i\lambda_jx_{ij}^2$ under rescalings, whereas $\rho_i^4\to\lambda_i^2\mu_i^2\rho_i^4$. Thus the (super)conformal weight at point $i$ is $k_i$.
It is furthermore constrained by the permutation
symmetry of the correlator~\eqref{eq:permSymm} --- the correlator is invariant under all permutations of operators of the same weights.

Above, we took care not to include any redundant invariants by
contracting only with the restricted set of
tensors~\eqref{eq:BasisPolynomialTensors}. However, a general linear
combination with scalar coefficients may still contain redundant
terms, due to further identities. Most notably, these will be the Ward
identities of the tensorial invariants~\eqref{eq:superinvariantDef}~\cite{Chicherin:2015bza}
\begin{equation}
0=\sum_{i=1}^{5+\ell}x_{i,\alpha}^A\,y_{i,a}^B\,\superI_{\ell,ijkl}^{\alpha\beta\gamma\delta,abcd}
\,.
\label{eq:WardGeneral}
\end{equation}
The identity
holds for all $A,B=1,\dots,4$ and all other labels and indices
($\alpha$ and $a$ are summed over). By
the antisymmetry~\eqref{eq:InvAntisymm}, it also holds for the sum over any other
of the four labels $i,j,k,l$. It holds because
$\sum_{i,\alpha,a}x_{i,\alpha}^Ay_{i,a}^B\,\partial/\partial\hat\rho_{i\alpha a}$
by~\eqref{eq:rhohat} equals the derivative $\partial/\partial\Xi_{AB}$ on functions
of~$\hat\rho$, and the integral of a total
derivative in~\eqref{eq:superinvariantDef} vanishes.
Further redundancies may arise due to Gram identities
\begin{equation}
0=\det_{i\in R,\,j\in C}\brk{x_{ij}^2}
\qquad
\text{(for any two sets $R$, $C$ of seven points)}
\,,
\label{eq:GramMinor}
\end{equation}
and $x^\epsilon$ identities%
\footnote{Both identities hold because the $x_{ij}^2$ are
proportional to scalar products of six-dimensional
vectors~\eqref{eq:6dDistance}. The matrix of all distances is
therefore proportional to a Gram matrix of rank at most six, so that
its $7\times7$ minors~\eqref{eq:GramMinor} vanish.
Likewise, the identity~\eqref{eq:epsCramer} is Cramer's rule for
seven vectors in six dimensions, contracted with~$x_j$.}%
,
\begin{align}
0=\sum_{k=1}^{7}(-1)^k\,x^\epsilon_{s_1\dots\hat{s}_k\dots s_7}\,x_{s_kj}^2
\qquad
\text{(for any seven points $s_1<\dots<s_7$, and any point~$j$)}
\,,
\label{eq:epsCramer}
\end{align}
as well as tensor identities, \eg
\begin{equation}
0=
 x_{1,3,2}^{\alpha\beta} \, x_{3,1,4}^{\gamma\delta}
+x_{1,3,4}^{\alpha\delta} \, x_{2,1,3}^{\beta\gamma}
-4 x_{13}^2 \, x_{1234}^{\alpha\beta\gamma\delta}
\,,
\label{eq:SchoutenExample}
\end{equation}
which follows from a five-term Schouten identity with the
$\alg{sl}(4)$ $\eps$ tensor.
The tensor identity~\eqref{eq:SchoutenExample} is a special case of
\begin{equation}
0=
x_{i,m,j}^{\alpha\beta}\,x_{k,n,l}^{\gamma\delta}
+x_{i,m,k}^{\alpha\gamma}\,x_{l,n,j}^{\delta\beta}
+x_{i,m,l}^{\alpha\delta}\,x_{j,n,k}^{\beta\gamma}
+(m\leftrightarrow n)
-4x_{mn}^2\,x_{ijkl}^{\alpha\beta\gamma\delta}
\,,
\label{eq:SchoutenGeneral}
\end{equation}
which holds for any labels $i,j,k,l,m,n$.
Further
tensor identities involve the longer tensors $x_{i,abc,j}$ and
$x_{i,abcde,j}$.
Among them is a relation that reduces products of~$x^\epsilon$ with
$x_{i,abcde,j}$:
\begin{equation}
x^\epsilon_{t_1\dots t_6}\,x_{i,r_1\dots r_5,j}^{\alpha\beta}
=\sum_{k=1}^{6}(-1)^{k+1}D_k\,x_{i,t_k,j}^{\alpha\beta}
\,,
\label{eq:fiveProductEps}
\end{equation}
where $D_k$ is the determinant of the $5\times5$ matrix with
entries $x_{t_mr_n}^2$, and rows labeled by $m\in\set{1,\dots,6}\setminus\set{k}$
and columns by $n=1,\dots,5$. The relation
follows from the duality~\eqref{eq:fiveProductDual}, expanding~$v$ in
$x_{t_1},\dots,x_{t_6}$ using Cramer's rule in
six dimensions, and the contraction of two $\eps$ tensors. For
$(t_1,\dots,t_6)=(r_1,\dots,r_5,s)$, it reduces to the
expansion~\eqref{eq:fiveProductReduction}. Since the $D_k$ are
polynomials in the $x_{ij}^2$, every term of the ansatz in
which~$x^\epsilon$ multiplies an invariant with a tensor of the form
$x_{i,abcde,j}$ can be written as a
linear combination of terms with tensors of the form $x_{i,m,j}$ and monomials in
the~$x_{ij}^2$. Such terms are therefore redundant.%
\footnote{Our ansatz (Step~1 in \secref{sec:algorithm})
includes these terms, although they could have been excluded from the start.
They do not affect the bootstrap, since the minimal basis of Step~4
contains none of them at $n=6,7,8$, but they do appear in $3\,753$ of the
$108\,266$ terms of the small-coefficient representation in
\appref{app:smallCoefficients}.}

To arrive at a fully reduced ansatz with constant coefficients that
has no more null space, all identities must be resolved. This can be
done analytically in principle. Oftentimes it is more practical to
start with an overcomplete ansatz, and resolve all identities among
the various terms in the ansatz by evaluating the list of
ansatz terms numerically on many random kinematic configurations, and
computing the null space of the resulting matrix. Our procedure to
construct the ansatz and constrain the correlator is described in more
detail in \secref{sec:five-point-bootstrap} below.

\subsection{Invariants for \texorpdfstring{$20'$}{20'} Correlators}
\label{sec:allInvariants}

We now specialize to the construction of superinvariants that are
relevant for five-point correlators of $\twentyprime$ operators. Compared to
the general-charge case, this entails two major simplifications:
\begin{enumerate}
\item The integrand
$\avg{\cO_1^{(2)}\dots\cO_{\tilde n}^{(2)}\lagr_{\tilde n+1}\dots\lagr_{n}}$~\eqref{eq:superintegrand}
derives from the correlator~\eqref{eq:(n+l)-point_superintegrand} of
$n$ identical superoperators $\cO^{(2)}$, which has complete
$\grp{S}_{n}$ permutation symmetry.
\item Due to the low weights, the freedom in the $y$
dependence is greatly reduced, and the space of possible
$\mathbold{y}$-contractions simplifies drastically.
\end{enumerate}
These simplifications will allow us to explicitly construct all
scalar invariants that can contribute to five-point $\twentyprime$ correlators.
It is a finite list of 224 invariants that is
exhaustive to all loop orders.
To construct this list, we will start by considering the
$\mathbold{y}$-contractions.

\paragraph{The \texorpdfstring{$\mathbold{y}$}{y}-Structure.}

Invariants that could contribute to the
supercorrelator~\eqref{eq:(n+l)-point_superintegrand} that contains
the integrand of $\twentyprime$ operators are severely restricted by
the admissible weights. Assigning weight $1/2$ to $y_{i,a}^A$ as well
as to $\rho_{i,\alpha a}$, the supercorrelator has $y$-weight $2$ in all
$n$ points. The tensorial invariant~\eqref{eq:superinvariantDef}
has weights
$2-\half\delta_{ji_1}-\half\delta_{ji_2}-\half\delta_{ji_3}-\half\delta_{ji_4}$
at each point $j=1,\dots,5+\ell$, where $i_1,\dots,i_4$ are the point
labels of the four $\hat{\rho}$ derivatives. These weights must be
saturated to $2$ by contractions with $\mathbold{y}$-tensors as
well as multiplication by scalar factors. Of the five different
cases~\eqref{eq:fiveIcases}, invariants of the form
$\superI_{iiii}$ and $\superI_{iiij}$ are ruled out: the only
$\mathbold{y}$-contractions that saturate the weights to $2$ at each
point are
$\superI_{iiij}^{\alpha\beta\gamma\delta,abcd}y_{ia}^Ay_{ib}^By_{ic}^Cy_{jd}^D\eps_{ABCD}$,
and they vanish for both $i=j$ and $i\neq j$,
since $y_{ia}^A$,
$y_{ib}^B$, and $y_{ic}^C$ lie in a common two-dimensional plane.
For each of the other three cases, there is a unique way to saturate
the weights by $\mathbold{y}$-contractions, namely
\begin{align}
  \superI_{1122}^{\alpha\beta\gamma\delta,abcd}
  \eps_{ab}{\eps_{cd}}\mathinner{y_{12}^2}
  \,,
  \qquad
  \superI_{1123}^{\alpha\beta\gamma\delta,abcd}
  \eps_{ab}y_{213,cd}
  \,,
  \qquad
  \superI_{1234}^{\alpha\beta\gamma\delta,abcd}
  y_{1a}^A
  y_{2b}^B
  y_{3c}^C
  y_{4d}^D
  \eps_{ABCD}
  \,.
  \label{eq:y-contractions}
  \end{align}
Observing the relations
\begin{equation}
  \eps_{ab}\eps_{cd} y_{12}^{2}
  =y_{1a}^A y_{1b}^{B}y_{2c}^{C}y_{2d}^{D}\eps_{ABCD}
  \,,\qquad
  \eps_{ab} y_{213,cd}
  =-2y_{1a}^A y_{1b}^{B}y_{2c}^{C}y_{3d}^{D}\eps_{ABCD}
\label{eq:y-contraction-identities}
\end{equation}
motivates the unified notation
\begin{align}
\superI_{ijkl}^{\alpha\beta\gamma\delta}
:= \superI_{ijkl}^{\alpha\beta\gamma\delta,abcd}
y_{i,a}^A y_{j,b}^B y_{k,c}^C y_{l,d}^D \varepsilon_{ABCD}\,.
\label{eq:contracted_c_indices}
\end{align}
From~\eqref{eq:integrandProjection} and~\eqref{eq:contracted_c_indices}, it
follows that this partly contracted tensor is completely symmetric under simultaneously
exchanging its labels $i,j,k,l$ and corresponding
$\alg{sl}(2)$ indices $\alpha,\beta,\gamma,\delta$,
\begin{align}
	\superI_{ijkl}^{\alpha\beta\gamma\delta}
	=
\superI_{jikl}^{\beta\alpha\gamma\delta}
	\,,\qquad
\text{etc.}
	\,.
	\label{eq:IyPermSymm}
\end{align}

\paragraph{Basis of \texorpdfstring{$\mathbold{x}$}{x}-Tensors.}

Let us now turn to the contraction of the $y$-contracted
invariant~\eqref{eq:contracted_c_indices} with $\mathbold{x}$-tensors.
The permutation symmetry~\eqref{eq:IyPermSymm} implies
that any contraction with an antisymmetric epsilon
symbol (which only makes sense if the contracted indices belong to the
same spacetime point) will vanish:
\begin{align}
\eps_{\alpha\beta}
& \superI_{iijk}^{\alpha\beta\gamma\delta}
=0
\,.
\end{align}
Due to this property, the list of possible
$\mathbold{x}$-tensors~\eqref{eq:BasisPolynomialTensors} that must be
used to produce the complete set of scalar invariants for
$\twentyprime$ correlators reduces to
\begin{tcolorbox}[left=0.5em,right=0.5em]
\begin{equation}
\mathbold{x}^{\alpha_1\alpha_2\alpha_3\alpha_4}
\in
\begin{cases}
x_{i_1i_2i_3i_4}^{\alpha_1\alpha_2\alpha_3\alpha_4}
&
\\
x_{i_1,k_1\dots k_q,i_2}^{\alpha_1\alpha_2}
\times
x_{i_3,l_1\dots l_p,i_4}^{\alpha_3\alpha_4}
\,,
&
\end{cases}
\label{eq:20primeBasisPolynomialTensors}
\end{equation}
up to permutations of $1,2,3,4$, where
\begin{equation}
p,q\in\set{1,3,5}
\,,\qquad
\set{i_1,i_2}\cap\set{k_1,\dots,k_q}=\emptyset
\,,\qquad
\set{i_3,i_4}\cap\set{l_1,\dots,l_p}=\emptyset
\,,
\end{equation}
and where we exclude tensors of the form
\begin{equation}
x_{i,m,i}^{\alpha\beta}
\qquad \text{or} \qquad
x_{i,mpqrs,i}^{\alpha\beta}
\,.
\end{equation}
\end{tcolorbox}
%

\paragraph{List of Scalar Invariants.}

To display the scalar invariants obtained by
contracting~\eqref{eq:contracted_c_indices} with the
tensors~\eqref{eq:20primeBasisPolynomialTensors}, we use the
abbreviated notation
\begin{equation}
\superI_{ia_1\dots a_qj,kb_1\dots b_p l}
\equiv
x_{ia_1\dots a_qj,\alpha\beta}x_{kb_1\dots b_p l,\gamma\delta}
\,\superI_{ijkl}^{\alpha\beta\gamma\delta}
\qquad \text{and} \qquad
\superI_{ijkl}
\equiv
x_{ijkl,\alpha\beta\gamma\delta}
\,\superI_{ijkl}^{\alpha\beta\gamma\delta}
\,.
\label{eq:20primeInvariantNotation}
\end{equation}
Since the supercorrelator~\eqref{eq:(n+l)-point_superintegrand} that
contains the $\twentyprime$ correlator integrand is completely
symmetric under permutations of the $n$ points,
we only need to consider invariants up to $\grp{S}_{n}$ permutations.
It is then a combinatorial exercise to list all
possible contractions
of~\eqref{eq:contracted_c_indices}
with~\eqref{eq:20primeBasisPolynomialTensors} that are independent up to
$\grp{S}_{n}$ permutations.

Let us first consider the one-loop case, \ie the invariants that can
contribute to the six-point supercorrelator $G_6$. In this case,
$x$-weight matching reduces the space of admissible
tensors~\eqref{eq:20primeBasisPolynomialTensors}. At each point, a
scalar invariant has $x$-weight two, plus one for every occurrence of
the point among its inner labels. Since the
numerator $P_a\superI_a$ has weight $n-3=3$ at every point
(see Step~1 in \secref{sec:algorithm}), each point can appear at most
once among the inner labels. Tensors of the form $x_{i,mpqrs,j}$ carry
seven different labels, and can therefore only appear in correlators
with $n\geq7$ points.
We find the following $23$ scalar invariants, up to $\grp{S}_6$
permutations:
\begin{equation}
\begin{aligned}
&\superI_{1234}\,,
\end{aligned}
\qquad
\begin{aligned}[t]
&\superI_{132,123}\,,\\
&\superI_{132,142}\,,\\
&\superI_{132,143}\,,\\
&\superI_{132,314}\,,\\
&\superI_{132,354}\,,\\
&\superI_{142,153}\,,\\
&\superI_{152,364}\,,
\end{aligned}
\qquad
\begin{aligned}[t]
\superI_{132,12453}\,,\\
\superI_{132,14562}\,,\\
\superI_{132,14563}\,,\\
\superI_{132,31254}\,,\\
\superI_{132,31564}\,,
\end{aligned}
\qquad
\begin{aligned}[t]
\superI_{12341,213}\,,\\
\superI_{12341,253}\,,\\
\superI_{12451,213}\,,\\
\superI_{12451,263}\,,\\
\superI_{13452,163}\,,\\
\superI_{13452,364}\,,\\
\superI_{14561,213}\,,
\end{aligned}
\qquad
\begin{aligned}[t]
\superI_{12341,21562}\,,\\
\superI_{12341,21563}\,,\\
\superI_{13452,31264}\,.
\end{aligned}
\label{eq:scalar_invariants_at1loop}
\end{equation}
We can anticipate that $\superI_{i_1i_2i_3i_4}$
cannot contribute to the six-point supercorrelator~$G_6$, because it is
completely antisymmetric in $i_1\dots i_4$, and there is no prefactor
with admissible weights that can cancel the
antisymmetry and make the symmetrization over $\grp{S}_6$ non-zero.%
\footnote{To see this, note that the prefactor must have weight one at
each of the six points. Any product of three $x_{ij}^2$ will be
symmetric in at least two of $i_1,\dots,i_4$. The only other admissible
prefactor, $x^\epsilon_{123456}$, is antisymmetric in the two points
that are not $i_1\dots i_4$.}

Listing all possible scalar invariants that may contribute to the
supercorrelator $G_{5+\ell}$ at any loop order $\ell$, we find $224$
different invariants. We display these in \appref{app:allInvariants}, and also attach
them in a \mathematica file \ancfile{invariants-allloops.m}.

\section{Five-Point Correlator Bootstrap from Super-OPE}
\label{sec:five-point-bootstrap}

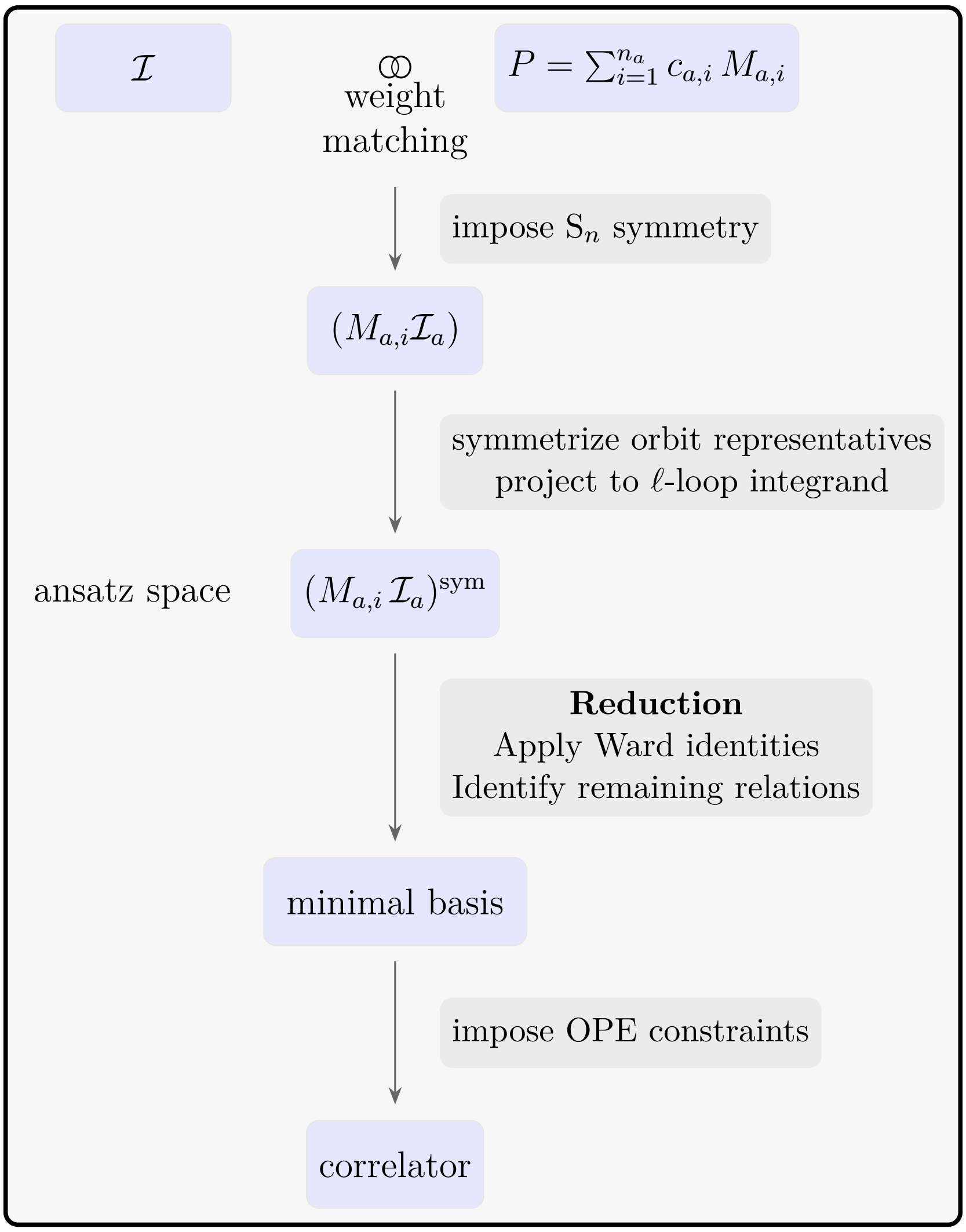
\begin{figure}[ht]
\centering
\begin{tikzpicture}[
  node distance=3cm,
  background rectangle/.style={
    fill=black!3!white,
    draw=black,
    line width=0.5mm,
    rounded corners
  },
  show background rectangle,
  note/.append style={
    fill=black!8!white
  },
  arrow/.append style={
    draw=black!60
  }
]
\node (I) [process] {$\superI$};
\node (P) [process, right=of I] {$P=\sum_{i=1}^{n_a}c_{a,i}\,M_{a,i}$};

\node (marriage) at ($(I)!0.5!(P)$) {\Large{\textmarried}};
\node (weight matching)[align=center] at ($(marriage)+(0,-0.6)$) {weight\\ matching};

\node (PI) [process, below of= marriage] {$(M_{a,i}\superI_a)$};
\draw [arrow] (weight matching) -- node[note, right=0.5cm] {impose $\grp{S}_{n}$ symmetry} (PI);

\node (Tsym) [process, below of= PI] {$(M_{a,i}\,\superI_a)^{\text{sym}}$};
\node at ($(Tsym)+(-3,0)$) {ansatz space};
\draw [arrow] (PI) -- node[note,right=0.5cm] {symmetrize orbit representatives\\
project to $\ell$-loop integrand} (Tsym);
\node (basis) [process, below= 2.5cm of Tsym, minimum width=3cm] {minimal basis};
\draw [arrow] (Tsym) -- node[note, right=0.5cm] {
  \textbf{Reduction}\\
Apply Ward identities\\
Identify remaining relations
} (basis);
\node (correlator) [process, below of= basis] {correlator};
\draw [arrow] (basis) -- node[note,right=0.5cm] {impose OPE constraints} (correlator);
\end{tikzpicture}
\caption{Bootstrap algorithm for the $(5{+}\ell)$-point supercorrelator
$G_{5+\ell}$. Scalar superinvariants $\superI_a$ are multiplied by
monomials $M_{a,i}$ of matching conformal weight (Step~1),
symmetrized over $\grp{S}_{5+\ell}$, and projected to the
integrand component, where vanishing terms are dropped (Step~2). Ward
identities (Step~3) and numerically
detected relations (Step~4) reduce this spanning set to a minimal basis.
The OPE condition (Step~5) then fixes the correlator up to
normalization.}
\label{fig:bootstrapAlgorithm}
\end{figure}

Having derived the scalar superinvariants $\cI$, the next task is to
write a list of all polynomials $P_{\cI}$ that can multiply them in
the ansatz~\eqref{gencorexp}, reduce to a basis using identities, and
impose the OPE constraint~\eqref{eq:OPEconstraint}. For the
stress-tensor correlators we will focus on here, we also impose the
full $\grp{S}_{n}$ permutation
symmetry~\eqref{eq:permSymm}. Remarkably, these
conditions are sufficient to determine the
five-point stress-tensor correlator at one, two, and three loops, up to its overall normalization.
In \secref{sec:projectionInjective}, we show that the
integrand component also determines the full supercorrelator.

\subsection{The Algorithm}
\label{sec:algorithm}

The correlator bootstrap proceeds through the following systematic
algorithm. It is summarized in \figref{fig:bootstrapAlgorithm}.

\begin{description}
\item[Starting point:] The starting point of the bootstrap is the list
of scalar invariants, as exemplified for one loop in
\eqref{eq:scalar_invariants_at1loop}.

\item[Step 1: Generate the full ansatz via weight matching.]
We begin by constructing a general ansatz for the supercorrelator,
\ie the most general polynomials $P_I$ which can multiply the
invariants in~\eqref{eq:20primeSupercorrelatorAnsatz}. The key
constraint on the polynomials comes from the homogeneous scaling
behavior of the correlator~\eqref{eq:correlatorScalingAnyCharge}. For
the stress-tensor correlator, we have $k_i=2$ such that
\begin{align}
	G_{n}(\lambda_i^{1/2}x_i,\mu_i^{1/2}y_i,\lambda_i^{1/2}\mu_i^{1/2} \rho_i)= \prod_{i=1}^{n}\lambda_i^{-2}\mu_i^{2}\;G_{n}(x_i,y_i,\rho_i)\,.
\end{align}
Stress-tensor correlators have scaling weight $2$ in the polarization
variables $y_i$, $i=1,\dots,n$, which is already saturated by the
invariants~\eqref{eq:20primeInvariantNotation}, hence their
coefficients will only depend on the position variables $x_i$.
For our analysis, it is helpful to consider denominator and numerator
of the correlator separately,
see~\eqref{eq:20primeSupercorrelatorAnsatz}. The denominator is a
product of free-theory propagators among all $n$ points and
scales as $\lambda_i^{n-1}$. The numerator therefore must scale as
\begin{equation}
P_a \superI_a \to \prod_{i}\lambda_i^{n-3}\mu_i^2P_a \superI_a\,.
\end{equation}
Knowing the scaling weights of each $\superI_a$, we can determine the
required weight for each polynomial coefficient $P_a$.
Using this weight constraint, we systematically construct all possible
monomials $M_{a,i}$ in $x_{ij}^2$ and $x^\epsilon_{ijklmn}$~\eqref{eq:scalarFactors}
that can multiply each superinvariant~$\superI$, and let~$P_a$ be a
general linear combination of these,
\begin{equation}
P_a=\sum_{i=1}^{n_a}c_{a,i}\,M_{a,i}
\,.
\end{equation}
Our ansatz is then parametrized by the free coefficients $c_{a,i}$.

At this stage, the ansatz $\sum_{a,i}c_{a,i}M_{a,i}\superI_a$ does not necessarily
obey the $\grp{S}_{n}$ permutation symmetry~\eqref{eq:permSymm}
of the correlator $G_n$. To impose this permutation symmetry,
we organize the ansatz into permutation orbits
\begin{align}
G_{n}=
\frac{1}{\prod_{i<j=1}^{n}x_{ij}^2}
\sum_{a,i} \sum_{\sigma\in \grp{S}_{n}}
c_{a,i}M_{a,i}(x_{\sigma(i)}, y_{\sigma(i)})
\superI_a(x_{\sigma(i)}, y_{\sigma(i)}, \rho_{\sigma(i)})
\,.
\end{align}
Algorithmically, we first generate the complete list of seed terms
$(M_{a,i}\,\superI_a)$, demanding the combination to have $x$-weight
$n-3$ in all $n$ points. For each of these seed terms
$(M_{a,i}\superI_a)$, we then generate the $\grp{S}_{n}$ orbit $\mathbf{O}$,
that is the set of all permuted versions
\begin{equation}
\mathbf{O}_{(M_{a,i}\,\superI_a)}=\set{M_{a,i}(x_{\sigma(i)}, y_{\sigma(i)}) \superI_a(x_{\sigma(i)}, y_{\sigma(i)}, \rho_{\sigma(i)})|\sigma \in \grp{S}_{n}}\,.
\end{equation}
Next, we canonicalize the orbit elements to identify and remove
duplicates. After that, we pick a representative for each orbit, and
remove duplicates in the list of orbit representatives.

\item[Step 2: Symmetrize and project to the $\ell$-loop integrand.]
We
symmetrize the orbit representatives, \ie sum over their images under
$\grp{S}_{n}$,
\begin{equation}
(M_{a,i}\,\superI_a)^{\text{sym}}=\sum_{\sigma\in \grp{S}_{n}} M_{a,i}(x_{\sigma(i)}, y_{\sigma(i)}) \superI_a(x_{\sigma(i)}, y_{\sigma(i)}, \rho_{\sigma(i)})\,.
\label{eq:MIsym}
\end{equation}

To evaluate the symmetrized terms numerically, and to impose the
OPE constraint in Step~5, we must extract the
$\twentyprime$ $\tilde n$-point $\ell$-loop integrand
component~\eqref{eq:superintegrand} from the supercorrelator by
performing the projection $\superI \to I$
given in~\eqref{eq:integrandProjection}. The projection in particular
restricts the fermionic derivatives $\partial/\partial\hat{\rho_i}$
to the first five points, $i\leq5$. This means that we can set to
zero all superinvariants $\superI_{i\cdots j,k\cdots l}$ where any of
the indices $i,j,k,l$ is bigger than five, \ie corresponds to an
integration point. For the remaining projections $\superI_{i\cdots
j,k\cdots l}\to I_{i\cdots j,k\cdots l}$, $i,j,k,l\leq5$, we can use the explicit
representations~\eqref{eq:IfromMatrix} for efficient evaluation of the
now purely bosonic expressions $(M_{a,i}\,I_a)^{\text{sym}}$.

Due to antisymmetric structures or non-trivial linear relations
between permuted invariants, the symmetrization can lead to
$(M_{a,i}\,\superI_a)^{\text{sym}}=0$. These vanishing contributions are
identified and removed from the ansatz to avoid redundancy.
We detect the terms that vanish due to linear relations numerically on
the integrand component, \ie on the expressions
$(M_{a,i}\,I_a)^{\text{sym}}$. As we show in
\secref{sec:projectionInjective}, these terms also vanish as
superfunctions.

This approach ensures that all symmetry constraints are built in,
especially the permutation symmetry of the supercorrelator is
automatic, and redundant terms (that differ only by relabeling) are
avoided. The ansatz is now given by
\begin{equation}
G_{n}=
\frac{1}{\prod_{i<j=1}^{n}x_{ij}^2}
\sum_{a,i}
c_{a,i}(M_{a,i}\,\superI_a)^{\text{sym}}
\,.
\end{equation}
%

\item[Step 3: Apply Ward identities.]
By construction, all $(M_{a,i}\superI_a)^{\text{sym}}$ are permutation
symmetric, and not related by relabelings. Still, many of them are
linearly dependent, because they are related by Ward
identities~\eqref{eq:WardGeneral} or other identities between tensor
structures, \eg Schouten identities~\eqref{eq:SchoutenExample}.
In this step, we symbolically remove linear relations due to Ward
identities. To this end, we generate the Ward identity constraints
$M\sum_{i=1}^{n}\superI_{ia_1\dots a_qj,kb_1\dots b_pl}=0$ and
$M\sum_{i=1}^{n}\superI_{ijkl}=0$, together with the analogous
sums over each of the other outer labels. These constraints follow
from~\eqref{eq:WardGeneral}, since the contractions
in~\eqref{eq:20primeInvariantNotation}
and~\eqref{eq:contracted_c_indices} depend on~$i$ only through the
factors $x_{i,\alpha}^A$ and $y_{i,a}^B$. We impose them for all
choices of the other labels and all choices of monomials $M$ with appropriate weight,
and symmetrize over permutations to obtain relations among our ansatz elements.
In these relations, we set to zero the terms that vanish by Step~2.
We solve this linear system, and thereby reduce the ansatz space further.
See \secref{sec:One_loop_bootstrap} for an example of this reduction at one loop.

\item[Step 4: Identify remaining relations.]
To detect additional linear dependencies that do not originate in Ward
identities (\ie Gram and tensor identities), we evaluate the projected terms
$(M_{a,i}\,I_a)^{\text{sym}}$ numerically at different randomly chosen kinematic
configurations. Linear dependencies
manifest as vanishing combinations, and identifying the null space
allows us to eliminate redundancies. The result is a minimal basis of
linearly independent permutation-invariant superconformal invariants at fixed weight.
Although we determine these relations among the projected terms, they also
hold for the full superinvariants, see
\secref{sec:projectionInjective}.

\item[Step 5: Impose OPE constraints.]
Finally, we impose the OPE condition~\eqref{eq:OPEconstraint}.
Due to full permutation symmetry of the ansatz, it suffices to enforce
this limit for a single pair of points. Since the denominator that
contains all $x_{ij}^2\to0$ divergences has been factored
out~\eqref{eq:20primeSupercorrelatorAnsatz}, and the remaining ansatz is
polynomial, the OPE condition is simply%
\footnote{The choice of points $3,4$ for the limit is due to our numerical
conformal frame-fixing, where we set points $1$, $2$, and $3$ to fixed
coordinates.}
\begin{align}\label{ope}
\sum_{a,i}c_{a,i}\,(M_{a,i}\,I_a)\suprm{sym}
\xrightarrow{\;\; x^2_{34},y^2_{34}\to0\;\;}0
\,.
\end{align}
This yields a final set of linear constraints that --- up to an overall
normalization --- fix the integrand uniquely at six, seven, and eight points,
\ie one, two, and three loops.
\end{description}

We will show how these steps play out in detail for the case of the
six-point correlator (that contains the one-loop integrand) in the
next subsection.

Let us comment on a generalization to correlators involving half-BPS
operators of arbitrary weight: The discussion of the scaling in Step~1
must be adapted, as one must also include polynomials with non-zero
scaling weights in the polarization variables $y_i$. Moreover, the
$\grp{S}_{n}$ symmetrization is reduced to permutations among operators
of equal weights. Hence also the OPE constraint must be imposed for all pairs of points
among $1$ through $5$, rather than for a single pair only.

Steps~3 to~5 only impose linear constraints and could therefore be
carried out in any order. Our \mathematica implementation follows the
order above, with one script per step (see \appref{sec:CodeGuide}).

\paragraph{Code and Results Files.} The above algorithm has been implemented in
\mathematica and can be found in the ancillary files of this paper at
\texttt{arXiv.org}.
The ancillary files also contain a more efficient C++ implementation
of the same algorithm that we used to carry out the bootstrap at $n=8$
points (determining the three-loop integrand, see
\secref{sec:threeLoops} below). Moreover, we provide explicit results
for the supercorrelators at $n=6,7,8$ points, which include the
respective five-point integrands at $\ell=1,2,3$ loops as components.

\subsection{One Loop}
\label{sec:One_loop_bootstrap}

In the following, we present some details of the algorithm described
above using the example of the six-point supercorrelator (containing the
one-loop integrand component).

\paragraph{Ansatz.}

We begin with the $23$ scalar
superinvariants~\eqref{eq:scalar_invariants_at1loop} that have weights
compatible with the correlator numerator. Dressing them
with all $x_{ij}^2$ monomials of the required weights yields $31$ seed
terms. After symmetrization over $\grp{S}_6$, $17$ of these terms
vanish. As described in Step~2, we detect them numerically on the
integrand component. Of these, $16$ vanish manifestly, due to
antisymmetry. The remaining one,
\begin{equation}
H_1=x_{24}^2x_{56}^2\superI_{132,314}
\,,
\label{eq:oneLoopH1}
\end{equation}
vanishes although that is not apparent from its definition.
This leaves
$14$ non-zero elements that may enter the one-loop ansatz (here, the symmetrization over $\grp{S}_6$ is implicit):
\begin{equation}
\begin{aligned}[t]
A &= x_{46}^2\superI_{132,31254}
\,,\\
B &= x_{56}^2\superI_{12341,213}
\,,\\
C &= x_{16}^2\superI_{12341,253}
\,,\\
D &= x_{12}^2\superI_{13452,364}
\,,
\end{aligned}
\quad
\begin{aligned}[t]
E &= x_{14}^2x_{56}^2\superI_{132,123}
\,,\\
F_{1,2} &= \set{x_{12}^2x_{56}^2, x_{15}^2x_{26}^2} \superI_{132,142}
\,,\\
G_{1,2} &= \set{x_{12}^2x_{56}^2, x_{15}^2x_{26}^2} \superI_{132,143}
\,,\\
H &= x_{25}^2x_{46}^2 \superI_{132,314}
\,,
\end{aligned}
\quad
\begin{aligned}[t]
J &= x_{16}^2x_{24}^2\superI_{132,354}
\,,\\
K_{1,2} &= \set{x_{16}^2x_{23}^2, x_{12}^2x_{36}^2} \superI_{142,153}
\,,\\
L &= x_{14}^2x_{23}^2\superI_{152,364}
\,.
\end{aligned}
\label{eq:oneLoopNonZeroTerms}
\end{equation}
This completes \textbf{Steps~1 and~2} of the bootstrap algorithm above.

\paragraph{Identities.}

The Ward identities of Step~3 yield linear relations among these
terms. In these relations, we set to zero all terms that vanish after
symmetrization, such as~$H_1$. Whenever the summed label coincides with
one of the inner labels, the corresponding term reduces to products of
$x_{ij}^2$ with invariants built from shorter tensors. The resulting
relations have rank eight, and we solve them for eight of the terms:
\begin{align}
  B &= -2A+2E-2G_1 \,, &
  J &= \tfrac{1}{2}G_1 \,,\nn\\
  D &= -A-C-E+F_1-G_1 \,, &
  K_1 &= \tfrac{1}{2}(E+F_1-2F_2+2G_1) \,,\nn\\
  G_2 &= -\tfrac{1}{2}(E+G_1) \,, &
  K_2 &= -\tfrac{1}{2}(F_1+G_1) \,,\nn\\
  H &= -\tfrac{1}{2}E \,, &
  L &= \tfrac{1}{2}(E+2F_1-2F_2+4G_1)
  \,.
\end{align}
This leaves the six terms $A$, $C$, $E$, $F_1$, $F_2$, $G_1$ and
completes \textbf{Step~3}.
Below, we denote the projections of these terms (computed in Step~2)
by the same letters $A,\dots,L$.

In \textbf{Step~4}, we evaluate the six remaining terms numerically and
find two further linear relations among them:
\begin{equation}
A=2 E-3 G_1
\,,\qquad
C=-F_1+2 F_2-4 G_1-4 E
\,.
\end{equation}
Thus, we can reduce the $14$ non-zero terms~\eqref{eq:oneLoopNonZeroTerms}
to a minimal basis of $14-8-2=4$ elements.
Although these relations were found numerically on the projected invariants $I$,
they also hold for the full superinvariants, as we
verify directly in \secref{sec:projectionInjective}.
We choose the following basis elements
\begin{equation}
\set{E,F_1,F_2,G_1}=\set{
x_{14}^2x_{56}^2\superI_{132,123}
,\,
x_{12}^2x_{56}^2 \superI_{132,142}
,\,
x_{15}^2x_{26}^2 \superI_{132,142}
,\,
x_{12}^2x_{56}^2 \superI_{132,143}
}
\,.
\label{eq:oneLoopBasis}
\end{equation}
We verified that this set cannot be further reduced. Of course the
choice of basis is not unique, this is merely a choice (in which we
avoided the elements $A,B,C,D$, which contain contractions with bigger
tensors $x_{i,jkl,m}$). With the minimal basis at hand,
\textbf{Step~4} is completed.

\paragraph{OPE Condition.}

In the last \textbf{Step~5}, we impose the OPE
condition~\eqref{eq:OPEconstraint} on a general linear combination of the
basis elements~\eqref{eq:oneLoopBasis}. Up to overall normalization,
we find the unique solution $4E + 8G_1 + 3F_1 - 6F_2$ (exported in
\ancfile{correlator6.m}),
\begin{multline}
	G_6\propto \frac{1}{\prod_{i< j=1}^{6} x_{ij}^2}\big(
	4x_{14}^2x_{56}^2\superI_{132,123}
	+8x_{12}^2x_{56}^2 \superI_{132,143}
	\\
	+3\brk{
		x_{12}^2x_{56}^2
		-2x_{15}^2x_{26}^2
	} \superI_{132,142}\big)
	+\brk{\grp{S}_6\;\text{perms}}
    \,.
    \label{eq:BootstrapOutput}
\end{multline}
We fix the overall normalization by comparison with the
one-loop integrand of~\cite{Bargheer:2025uai},%
\footnote{To obtain this normalization, the expression in
\ancfile{correlator6.m} must be multiplied by $-1/1920$.
The loop expansion~(2.3) of~\cite{Bargheer:2025uai} agrees
with~\eqref{eq:integrandNormalization} for
$g^2=g_{\text{YM}}^2\Nc/(16\pi^2)$. Their propagators are
$d_{ij}=-g_{ij}$, hence $C_5=-1/\Nc^3$ in their normalization, and the
parity-even part of~\eqref{eq:oneLoopIntegrand} below equals
$\avg{22222}_1/C_5$ of their equation~(6.18).}
and thus obtain
\begin{multline}
	G_6=-\frac{1}{1920\prod_{i< j=1}^{6} x_{ij}^2}\big(
	4x_{14}^2x_{56}^2\superI_{132,123}
	+8x_{12}^2x_{56}^2 \superI_{132,143}
	\\
	+3\brk{
		x_{12}^2x_{56}^2
		-2x_{15}^2x_{26}^2
	} \superI_{132,142}\big)
	+\brk{\grp{S}_6\;\text{perms}}
    \,.
    \label{eq:oneLoopNormalized}
\end{multline}
This representation is somewhat arbitrary, as we can add any combination of
zero linear combinations of the elements~\eqref{eq:oneLoopNonZeroTerms} to it. We find that one cannot write the numerator of $G_6$ with fewer than three elements
of~\eqref{eq:oneLoopNonZeroTerms}. One combination with particularly
nice coefficients is that given in~\cite{Chicherin:2015bza}
(eq.~(3.17) there), $8K_1+2F_2-F_1$,
\begin{equation}
	G_6= -\frac{1}{1920\prod_{i< j=1}^{6} x_{ij}^2}\big(
	8 x_{16}^2x_{23}^2 \superI_{142,153}
	+\brk{2 x_{15}^2x_{26}^2-x_{12}^2x_{56}^2} \superI_{132,142}\big)
    +\brk{\grp{S}_6\;\text{perms}}
    \,.
\end{equation}
To project~\eqref{eq:oneLoopNormalized} down to the five-point one-loop correlator, we simply need to perform the sum over $\grp{S}_6$ permutations and project all ${\cal I} \rightarrow I$. Recalling that any invariant $I$ with point $6$ on  the outside vanishes, we see that this  becomes:
\begin{align}
	\integrand_5^{(1)}=
	\frac{\partial^4}{\partial\rho_6^4} G_6
	& =
	\frac{1}{5!\cdot16\prod_{i< j=1}^{6} x_{ij}^2}
	\big(
	2 I_{132,142} \left(x_{12}^2 x_{56}^2-2 x_{16}^2 x_{25}^2\right)-8 I_{142,153} x_{16}^2 x_{23}^2
	\nn \\ & \mspace{80mu}+2 I_{162,142} \left(x_{12}^2
	x_{53}^2-2 x_{15}^2 x_{23}^2\right)-16 I_{162,153} x_{14}^2 x_{23}^2
	\big)
	+\brk{\grp{S}_5\;\text{perms}}
	\nn \\[1ex] &=
	\frac{1}{2} g_{12} g_{23} g_{34} g_{45} g_{51}
	\frac{
		x_{16}^2 x_{24}^2 x_{35}^2
		-x_{16}^2 x_{23}^2 x_{45}^2
		-x_{12}^2 x_{35}^2 x_{46}^2
		-\sfrac{1}{5} x^\epsilon_{123456}
	}{
		x_{16}^2x_{26}^2x_{36}^2x_{46}^2x_{56}^2
	}
	\nn\\ & \quad
	+\frac{1}{2} g_{12}^2 g_{34} g_{35} g_{45} \frac{x_{12}^2 x_{34}^2}{x_{16}^2x_{26}^2x_{36}^2x_{46}^2}
	+ (\grp{S}_5\;\text{perms})
	\,.
	\label{eq:oneLoopIntegrand}
\end{align}
In \ancfile{verify-relations.wl} we verify that the expression written
in terms of invariants in the first line and the expanded version in
terms of~$x$ and~$y$ in the second line agree.
We verified that this expression agrees with~\cite{Bargheer:2025uai},
including the parity-odd part ($\sim x^\epsilon_{123456}$).%
\footnote{The parity-even part was previously obtained in integrated
form in~\cite{Drukker:2008pi,Bargheer:2018jvq}. At real Minkowski
points~\eqref{eq:bispinors}, $x^\epsilon_{123456}=8\ii\,X^{\text{anti}}_{123456}$
with $X^{\text{anti}}_{123456}$ defined in equation~(3.34) of~\cite{Bargheer:2025uai}.
Since $X^{\text{anti}}_{123456}$ is real there, the parity-odd part is
imaginary in Lorentzian signature.}

\subsection{Two Loops}
\label{sec:two_loops}

The five-point two-loop integrand is a component of the
seven-point supercorrelator. Compared to the six-point case, the complexity increases dramatically:
Of the scalar invariants listed in \appref{app:allInvariants}, $94$ invariants $\superI_I$ may contribute to this correlator. Multiplying these by all admissible
monomials $M_{I,i}$ yields $1798$ seed terms $(M_{I,i}\,\superI_I)$. After removing $534$
terms that vanish under $\grp{S}_7$ symmetrization ($527$ of these
vanish manifestly, and we find $7$ more by numerical evaluation), we have $1264$ non-zero terms
$(M_{I,i}\,\superI_I)^\text{sym}$. Ward identities reduce the spanning
set further to $478$ elements. Additional linear relations turn this
into a minimal basis of $146$ linearly independent elements. Finding
these linear relations is the computationally most expensive step.

Remarkably, imposing the OPE constraint on a general linear
combination of the $146$ terms again yields a unique solution! We find
that the solution for the final supercorrelator expression requires
$142$ terms when we use a basis that prioritizes invariants with
only ``short'' tensor structures ($\superI_{1234}$ and the
invariants $\superI_{imj,knl}$ built from $x_{i,m,j}$). These terms involve $10$ out of the
initial $94$ invariants $\superI_I$. Listing only the invariants,
and packaging all prefactors into
coefficients $P_i$, we can write the correlator as:
\begin{multline}
G_7=
\prod_{i<j=1}^{7}\frac{1}{ x_{ij}^2}\times
\bigg(
P_1\, \superI_{1234}  + P_2\, \superI_{132,132}  +P_3\, \superI_{132,123}
+ P_4\, \superI_{152,354} +P_5\, \superI_{142,143}\\
+ P_6\, \superI_{132,142} + P_7\, \superI_{132,143} + P_8\,  \superI_{132,314} + P_9\, \superI_{142,153} + P_{10}\, \superI_{132,354}
+(\grp{S}_7\text{ perms})
\bigg)
\,.
\label{eq:G52full}
\end{multline}
The coefficient $P_1$ for example takes the form
\begin{multline}
P_1 = \frac{5}{164\cdot7!} x_{17}^2 x_{56}^2
\Bigl[
    4956 x_{25}^2 x_{34}^2 x_{123467}^{\epsilon}
    + 27796 x_{16}^2 x_{24}^2 x_{27}^2 x_{34}^2 x_{35}^2
    \\ \quad
    + x_{14}^2 x_{23}^2
    \Bigl(
        196564 x_{27}^2 x_{36}^2 x_{45}^2
        + 1561 x_{27}^2 x_{34}^2 x_{56}^2
        - 36252 x_{26}^2 x_{34}^2 x_{57}^2
    \Bigr)
\Bigr].
 \label{eq:P1example}
\end{multline}

where the antisymmetric invariant $x^\epsilon_{ijklmn}$ is defined in~\eqref{eq:xyepsdef}.
The normalization of~\eqref{eq:G52full} is fixed by projecting to the two-loop integrand component
$\tilde{G}_5^{(2)}$, and matching its parity-even part to the result of~\cite{Bargheer:2022sfd}.
That match at the same time provides a strong validation of our result.
We provide the complete expression~\eqref{eq:G52full} in the \mathematica file \ancfile{correlator7.m}.%
\footnote{To obtain~\eqref{eq:G52full}, the expression in
\ancfile{correlator7.m} must be multiplied by $5/(3936\cdot7!)$.
}

The expressions~\eqref{eq:G52full} and~\eqref{eq:P1example} show that
our approach based on superinvariants determines the parity-even and
parity-odd parts of the correlator in one go. This was also
visible in the one-loop result~\eqref{eq:oneLoopIntegrand}.
We can extract the parity-odd part of the two-loop integrand component, which is new.%
\footnote{For special components, the null-pentagon and null-hexagon
limits of the parity-odd part were probed earlier~\cite{Eden:2010ce,Eden:2011ku}.}
It can be written as a sum of two propagator structures:
\begin{equation}
\integrand_5^{(2),\text{odd}}
=
\frac{1}{4}
\left(
\frac{1}{20}\,
g_{12} g_{23} g_{34} g_{45} g_{51}
\,\integrand_{5;5}^{(2),\text{odd}}
+\frac{1}{24}\,
g_{12}^2 g_{34} g_{45} g_{53}
\,\integrand_{5;2,3}^{(2),\text{odd}}\right)
+(\grp{S}_5\times\grp{S}_2\,\text{perms})
\,.
\label{eq:G52odd}
\end{equation}
The two coefficients are
\begin{align}
\integrand_{5;5}^{(2),\text{odd}}&=
\frac{1}{x_{67}^2 \prod_{i=1}^5 (x_{i6}^2x_{i7}^2)}
\bigg(
2 x_{57}^2 \brk!{
x_{16}^2 x_{25}^2 x_{34}^2
+x_{14}^2 x_{25}^2 x_{36}^2
-3 x_{16}^2 x_{23}^2 x_{45}^2
} x_{123467}^{\epsilon}
\nn\\ & \mspace{50mu}
- x_{17}^2 \brk!{
2 x_{27}^2 x_{36}^2 x_{45}^2
+4 x_{27}^2 x_{35}^2 x_{46}^2
-2 x_{25}^2 x_{37}^2 x_{46}^2
+x_{24}^2 x_{35}^2 x_{67}^2
} x_{123456}^{\epsilon}
\bigg)
\nn\\ & \mspace{50mu}
+(\grp{D}_5\times\grp{S}_2\,\text{perms})
\,,\\[2ex]
\integrand_{5;2,3}^{(2),\text{odd}}&=
-2 \,
\frac{
x_{12}^2 x_{13}^2 \,x_{234567}^{\epsilon}
}
{
x_{16}^2 x_{26}^2 x_{36}^2 x_{46}^2
\, x_{67}^2 \,
x_{17}^2 x_{27}^2 x_{37}^2 x_{57}^2
}
+(\grp{S}_2\times\grp{S}_3\times\grp{S}_2\,\text{perms})
\,.
\end{align}
The factors ${1}/{20}$ and ${1}/{24}$ in~\eqref{eq:G52odd} compensate for the
sums over the stabilizers $\grp{D}_5\times\grp{S}_2$ and
$\grp{S}_2\times\grp{S}_3\times\grp{S}_2$ of the two terms within the
sum over $\grp{S}_5\times\grp{S}_2$.
The \mathematica file \ancfile{correlator7odd.m}
contains~\eqref{eq:G52odd}, and \ancfile{correlator6odd.m} contains the
parity-odd part of the one-loop integrand~\eqref{eq:oneLoopIntegrand}.

Regarding the complete but minimal basis of superinvariants of
dimension $146$, we find that no such basis exists that contains only
invariants of the ``simplest'' form $\superI_{imj,knl}$ built from the
simple tensors $x_{i,m,j}$. At least two invariants of the form
$\superI_{imj,knopl}$ (built from contractions with ``longer'' tensors
$x_{k,nop,l}$) must be included. However, we see that the
correlator~\eqref{eq:G52full} can still be expressed using only the ``simplest'' superinvariants
$\superI_{imj,knl}$ and $\superI_{1234}$,
by including antisymmetric determinant scalars $x^\epsilon_{ijklmn}$
in the scalar monomials that multiply the superinvariants.

Certainly the most remarkable feature of this manifestly supersymmetric
approach is that the correlator is uniquely fixed by only imposing
the simplest possible OPE condition. This is a significant advantage
over the non-supersymmetric approach~\cite{Bargheer:2022sfd}, where
$128$ free coefficients had to be fixed by an auxiliary
(numerical) twistor computation to find the parity-even part of the
two-loop integrand. Moreover, our computation not only determines the
integrand component, but rather the full next-to-maximally nilpotent
part (proportional to ${\rho^{4(n-5)}=\rho^{4\ell}}$) of the stress-tensor supercorrelator.

\subsection{Three Loops}
\label{sec:threeLoops}

The five-point three-loop integrand $\integrand_5^{(3)}$ is a component
of the eight-point supercorrelator $G_8$, of Grassmann degree
$\rho^{12}$. We construct it with the same algorithm as at one and two
loops (Steps~1--5 of \secref{sec:five-point-bootstrap}). Since our
\mathematica implementation does not reach eight points, we use a new
implementation of the same algorithm, which we describe at the end of
this section. As we will see, the OPE condition again fixes the
correlator uniquely.

\paragraph{Ansatz and Basis.}

Of the $224$ invariants listed in \appref{app:allInvariants}, $137$
have admissible weights at eight points. Multiplying these by all
admissible monomials yields $435\,171$ seed terms
$(M_{a,i}\,\superI_a)$. Of these, $70\,132$ vanish manifestly under
$\grp{S}_8$ symmetrization, and we find numerically that $96$ more vanish,%
\footnote{More precisely, we find that these vanish numerically after
the projection to the integrand component.
As we show in \secref{sec:projectionInjective}, the corresponding
symmetrized combinations of superinvariants vanish as well.}
which leaves $364\,943$ non-zero terms.
The Ward identities (Step~3) reduce the spanning set to $147\,319$
elements, and further linear relations, which we find numerically
(Step~4), turn this into a minimal basis of $12\,346$ linearly
independent elements. This basis can be chosen such that it only
contains invariants with at most one ``long'' tensor structure
$x_{i,abc,j}$; neither invariants with $x_{i,abcde,j}$ nor invariants
with two long tensors are needed. The sizes of the bootstrap at one,
two and three loops are summarized in \tabref{tab:bootstrapSizes}.%
\footnote{All entries of \tabref{tab:bootstrapSizes} were obtained with
the C++ implementation described below. As in the \mathematica
implementation, the terms that only vanish after the projection are
found numerically and removed before the Ward identities are imposed.
In the Ward identities~\eqref{eq:WardGeneral}, the sum over the
label~$i$ produces invariants in which an outer label also appears as an
inner label of the contracted tensors. We reduce these to products of
$x_{ij}^2$ with shorter invariants by means of the Clifford
algebra~\eqref{eq:xClifford}, see \secref{sec:scalarinv}.
Moreover, the C++
implementation also uses the vanishing terms as seeds for Ward
identities. At two loops, this yields two more independent relations
than in the \mathematica implementation (rank $788$ instead of $786$),
hence $476$ instead of $478$ remaining terms.
The last two rows refer to the representative of the solution
in the basis of the C++ implementation. At two loops, the
representative~\eqref{eq:G52full} of the \mathematica implementation has
$142$ terms, see the paragraph ``Implementation'' below.
}
\begin{table}
\centering
\begin{tabular}{lrrr}
\toprule
& $\ell=1$ & $\ell=2$ & $\ell=3$ \\
\midrule
points $5+\ell$ & $6$ & $7$ & $8$ \\
contributing invariants $\superI_a$ & $23$ & $94$ & $137$ \\
seed terms $(M_{a,i}\,\superI_a)$ & $31$ & $1798$ & $435\,171$ \\
vanishing manifestly & $16$ & $527$ & $70\,132$ \\
vanishing after projection & $1$ & $7$ & $96$ \\
non-zero terms & $14$ & $1264$ & $364\,943$ \\
remaining after Ward identities & $6$ & $476$ & $147\,319$ \\
minimal basis & $4$ & $146$ & $12\,346$ \\
solutions of the OPE condition & $1$ & $1$ & $1$ \\
invariants in the solution & $3$ & $10$ & $14$ \\
terms in the solution & $4$ & $144$ & $12\,251$ \\
\bottomrule
\end{tabular}
\caption{Sizes of the bootstrap at one, two and three loops.}
\label{tab:bootstrapSizes}
\end{table}
%

\paragraph{Unique Solution.}

Remarkably, imposing the OPE condition~\eqref{ope} on a general linear combination
of the $12\,346$ basis elements once more yields a one-dimensional
solution space. As at one and two loops, the correlator is thus fixed
up to its overall normalization. In analogy to~\eqref{eq:G52full}, we
can write the result as
\begin{multline}
G_8=
\prod_{i<j=1}^{8}\frac{1}{x_{ij}^2}\times
\bigg(
P_1\,\superI_{1234} + P_2\,\superI_{132,132} + P_3\,\superI_{132,123}
+ P_4\,\superI_{152,354}
\\
+ P_5\,\superI_{142,143} + P_6\,\superI_{132,142} + P_7\,\superI_{132,143}
+ P_8\,\superI_{132,314}
\\
+ P_9\,\superI_{142,153} + P_{10}\,\superI_{132,354}
+ P_{11}\,\superI_{152,364}
\\
+ P_{12}\,\superI_{132,13452} + P_{13}\,\superI_{132,12453}
+ P_{14}\,\superI_{142,14563}
+(\grp{S}_8\text{ perms})
\bigg)
\,,
\end{multline}
where the first ten invariants are the ones of the two-loop expression~\eqref{eq:G52full}, in
the same order. In addition, there is one new short invariant,
$\superI_{152,364}$, as well as three invariants
$\superI_{132,13452}$, $\superI_{132,12453}$ and $\superI_{142,14563}$
that each involve one long tensor $x_{i,abc,j}$.
As at two loops, the solution determines the parity-even and the
parity-odd part of the correlator in one go. Parity-odd
contributions arise both from the invariants, which have parity-odd
parts themselves, and from the factors $x^\epsilon_{ijklmn}$, which
occur in $2491$ of the $12\,251$ terms.
Moreover, it determines
not only the integrand component, but the full next-to-maximally
nilpotent part (proportional to $\rho^{12}$) of the eight-point
stress-tensor supercorrelator.

At eight points, we perform all numerical evaluations modulo large
primes $p<2^{31}$, \ie over finite fields $\mathbb{F}_p$, where all
operations are exact and the numbers stay small.
A rational solution of the OPE condition
reduces to a solution modulo $p$.
We find a one-dimensional
solution space at each of $91$ different primes, so there is at most
one rational solution. We reconstruct it from its images modulo these
primes (by Chinese remaindering and rational reconstruction), and
verify at further primes that it indeed satisfies the OPE condition.
In the bootstrap basis, the coefficients of the solution are integers
of up to ${\sim}410$ digits.%
\footnote{The product of the $91$ primes is about $10^{849}$,
roughly the square of the largest coefficient (about $10^{413}$). This
is what rational reconstruction requires: since the solution is only
determined up to normalization, both the numerators and the common
denominator of the normalized coefficients have to be recovered.}
These large numbers are an artifact of the basis.
The ansatz terms obey
many linear relations, due to Gram and Schouten identities such
as~\eqref{eq:GramMinor} and~\eqref{eq:SchoutenExample}, and the large numbers apparently build up
when these relations are eliminated in the construction of the basis.

We fix the overall normalization by comparison
with~\cite{Bargheer:2022sfd}, see the paragraph ``Comparison with
Previous Results'' below. In this normalization, the pentagon limit
holds exactly, with unit coefficient
(\secref{sec:amplitude_limits}).
We provide the complete expression, in this normalization, in the
\mathematica file \ancfile{correlator8cpp.m}.
The $14$ coefficients $P_a$ have $12\,251$ terms in total, and
apart from $P_{14}$ each of them has between $138$ terms ($P_4$) and
$3365$ terms ($P_7$). Nine of them ($P_1$, $P_2$, $P_3$ and
$P_5,\dots,P_{10}$) contain terms with $x^\epsilon$, and in each of
these nine the largest numerators and denominators of the coefficients
have about $280$ to $410$ digits.
The shortest one, $P_{14}$, has $18$ terms and contains no $x^\epsilon$:
\begin{multline}
P_{14}=\frac{x_{17}^4x_{18}^2}{19\,292\,496}\Big(
1274402\,x_{25}^2x_{26}^2x_{27}^2x_{34}^2x_{35}^2x_{38}^2x_{68}^2
+2368330\,x_{25}^2x_{26}^2x_{27}^2x_{35}^2x_{38}^{4}x_{46}^2
\\
+3958644\,x_{25}^2x_{26}^2x_{28}^2x_{34}^2x_{35}^2x_{37}^2x_{68}^2
-5584229\,x_{25}^2x_{26}^2x_{28}^2x_{34}^2x_{35}^2x_{38}^2x_{67}^2
\\
-1188662\,x_{25}^2x_{26}^2x_{28}^2x_{35}^2x_{37}^2x_{38}^2x_{46}^2
-2887448\,x_{25}^2x_{27}^2x_{28}^2x_{34}^2x_{35}^2x_{36}^2x_{68}^2
\\
-115273\,x_{25}^2x_{27}^2x_{28}^2x_{34}^2x_{36}^2x_{38}^2x_{56}^2
-713212\,x_{25}^2x_{27}^2x_{28}^2x_{34}^2x_{36}^{4}x_{58}^2
\\
-1108282\,x_{25}^2x_{27}^2x_{28}^2x_{35}^2x_{36}^2x_{38}^2x_{46}^2
+276732\,x_{25}^2x_{27}^2x_{28}^2x_{35}^2x_{36}^{4}x_{48}^2
\\
+833584\,x_{25}^2x_{27}^2x_{28}^2x_{36}^{4}x_{38}^2x_{45}^2
+1070458\,x_{25}^2x_{28}^{4}x_{34}^2x_{35}^2x_{36}^2x_{67}^2
\\
+1394451\,x_{25}^2x_{28}^{4}x_{34}^2x_{36}^2x_{37}^2x_{56}^2
-1454961\,x_{25}^2x_{28}^{4}x_{34}^2x_{36}^{4}x_{57}^2
\\
+600725\,x_{25}^2x_{28}^{4}x_{35}^2x_{36}^2x_{37}^2x_{46}^2
-1813247\,x_{25}^2x_{28}^{4}x_{35}^2x_{36}^{4}x_{47}^2
\\
-126119\,x_{25}^2x_{28}^{4}x_{36}^{4}x_{37}^2x_{45}^2
+35354\,x_{27}^2x_{28}^{4}x_{35}^{4}x_{36}^2x_{46}^2
\Big)
\,.
\label{eq:P14example}
\end{multline}
The large factor $19\,292\,496=48\cdot277\cdot1451$ in the denominator is an artifact of this
representation, like the large coefficients discussed above.

\paragraph{Small Representation.}

By adding combinations of zero relations, we found an alternative
representation of the correlator whose coefficients are integers of absolute
value at most~$4$ over the common denominator~$96$ (see
\appref{app:smallCoefficients}).
Denoting the coefficient of
$\superI_a$ in this representation by $\tilde P_a$ ($a=1,\dots,14$),
the coefficient $\tilde P_{14}$ of
$\superI_{142,14563}$ is much longer than its
counterpart~\eqref{eq:P14example}: it has $3\,025$ terms, and $1\,490$
of them contain an $x^\epsilon$. Its numerical coefficients are
integers between $-3$ and $2$ over the denominator~$96$, and all but
$40$ of them are $\pm1$:
\begin{multline}
\tilde P_{14}=\frac{1}{96}
\brk^1[
-x_{12}^{6}x_{34}^2x_{35}^2x_{37}^2x_{57}^2x_{68}^{4}x_{78}^2
+2\,x^\epsilon_{123457}\,x_{13}^{4}x_{27}^{4}x_{58}^2x_{68}^{4}
\\
{}-3\,x^\epsilon_{123567}\,x_{18}^{4}x_{24}^2x_{28}^2x_{35}^2x_{37}^2x_{67}^2
+\dots
\brk]
\,.
\label{eq:P14small}
\end{multline}
The numbers of terms
of the fourteen coefficients $P_a$ and~$\tilde P_a$ are compared in
\tabref{tab:smallTermCounts}.
\begin{table}
\centering
\begin{tabular}{rlrr}
\toprule
$a$ & $\superI_a$ & $P_a$ & $\tilde P_a$ \\
\midrule
$1$ & $\superI_{1234}$ & $276$ & $460$ \\
$2$ & $\superI_{132,132}$ & $368$ & $269$ \\
$3$ & $\superI_{132,123}$ & $535$ & $276$ \\
$4$ & $\superI_{152,354}$ & $138$ & $629$ \\
$5$ & $\superI_{142,143}$ & $951$ & $726$ \\
$6$ & $\superI_{132,142}$ & $1125$ & $973$ \\
$7$ & $\superI_{132,143}$ & $3365$ & $2362$ \\
\bottomrule
\end{tabular}
\qquad
\begin{tabular}{rlrr}
\toprule
$a$ & $\superI_a$ & $P_a$ & $\tilde P_a$ \\
\midrule
$8$ & $\superI_{132,314}$ & $633$ & $880$ \\
$9$ & $\superI_{142,153}$ & $2543$ & $4851$ \\
$10$ & $\superI_{132,354}$ & $1786$ & $3893$ \\
$11$ & $\superI_{152,364}$ & $164$ & $3420$ \\
$12$ & $\superI_{132,13452}$ & $196$ & $734$ \\
$13$ & $\superI_{132,12453}$ & $153$ & $1337$ \\
$14$ & $\superI_{142,14563}$ & $18$ & $3025$ \\
\bottomrule
\end{tabular}
\caption{Numbers of terms in the coefficients $P_a$ of the bootstrap
solution and the corresponding coefficients $\tilde P_a$ of the
small-coefficient representation, for
the fourteen invariants $\superI_a$ of the bootstrap solution.
Together, the fourteen $\tilde P_a$ carry $23\,835$ of the $108\,266$
terms of the small-coefficient representation. The other terms
multiply the remaining $123$ invariants.}
\label{tab:smallTermCounts}
\end{table}
Five of the
$\tilde P_a$ are shorter than the corresponding $P_a$, and the other
nine are longer. The two shortest coefficients of the small-coefficient
representation consist of a single term each. They multiply long
invariants that do not occur in the bootstrap representation:
\begin{multline}
G_8=\prod_{i<j=1}^{8}\frac{1}{x_{ij}^2}\times\frac{1}{96}
\brk^1[
x_{12}^{6}x_{34}^2x_{35}^2x_{36}^2x_{78}^2\,\superI_{1456782,1456783}
\\
{}+x_{13}^2x_{14}^2x_{15}^2x_{28}^{6}x_{67}^2\,\superI_{1345672,1345672}
+\dots+(\grp{S}_8\text{ perms})
\brk]
\,.
\label{eq:smallShortest}
\end{multline}

\paragraph{Long Invariants.}

In contrast to two loops, the long invariants cannot be avoided in the
three-loop solution. The terms built from short invariants ($\superI_{imj,knl}$
and $\superI_{1234}$) span $11\,884$ of the $12\,346$ dimensions, hence
$462$ basis elements require long invariants (at two loops, only $2$
did). Moreover, the correlator does not lie in the span of the
short-invariant terms: in a basis that prioritizes short invariants,
its coefficients on $367$ of the $462$ long basis elements are
non-zero. In the representation above, three long invariants appear,
each with a single long tensor $x_{i,abc,j}$. In fact, we find
numerically that one long invariant suffices: the correlator lies in
the span of the terms built from the eleven short invariants and
$\superI_{142,14563}$ alone (a space of dimension $12\,339$). The same
is not true for $\superI_{132,13452}$ or $\superI_{132,12453}$ (even
including both, the solution does not lie in the span).

\paragraph{Comparison with Previous Results.}

After projecting to the integrand component~$\integrand_5^{(3)}$, the parity-even part
agrees with the three-loop five-point integrand
of~\cite{Bargheer:2022sfd}, up to a single overall constant that is
common to both propagator structures $g_{12}^2g_{34}g_{35}g_{45}$ and
$g_{12}g_{23}g_{34}g_{45}g_{51}$. This validates our result. We use
this constant (an exact rational number) to fix the normalization of $\integrand_5^{(3)}$ and $G_8$.
We performed the comparison numerically
over finite fields at random kinematic points, where we extracted the
parity-even part by averaging over each point and its parity conjugate.
Note that~\cite{Bargheer:2022sfd} needed an auxiliary numerical
computation with twistor-space Feynman rules
to fix all coefficients (cf.\ \secref{sec:two_loops}), whereas here only the
$\grp{S}_8$ symmetry and a single OPE condition enter.

\paragraph{Parity-Odd Part.}

The parity-odd part of the three-loop integrand is new. It is fixed
together with the parity-even part, including its normalization. In the
notation of the two-loop case (\secref{sec:two_loops}), it decomposes
into the two propagator structures as
\begin{equation}
\integrand_5^{(3),\text{odd}}
= \frac{1}{60}\,
g_{12} g_{23} g_{34} g_{45} g_{51}
\,\integrand_{5;5}^{(3),\text{odd}}
+\frac{1}{72}\,
g_{12}^2 g_{34} g_{45} g_{53}
\,\integrand_{5;2,3}^{(3),\text{odd}}
+(\grp{S}_5\times\grp{S}_3\,\text{perms})
\,,
\label{eq:G53odd}
\end{equation}
with
\begin{equation}
\integrand_{5;5}^{(3),\text{odd}}
=\frac{N_{5;5}}{\prod_{i<j,\,j\geq6}x_{ij}^2}
+(\grp{D}_5\times\grp{S}_3\,\text{perms})
\,,\qquad
\integrand_{5;2,3}^{(3),\text{odd}}
=\frac{N_{5;2,3}}{\prod_{i<j,\,j\geq6}x_{ij}^2}
+(\grp{S}_2\times\grp{S}_3\times\grp{S}_3\,\text{perms})
\,,
\label{eq:G53oddCoefficients}
\end{equation}
where $g_{ij}$ is defined in~\eqref{gij}.
As at two loops, the factors ${1}/{60}$ and ${1}/{72}$ compensate for
the sums over the stabilizers $\grp{D}_5\times\grp{S}_3$ and
$\grp{S}_2\times\grp{S}_3\times\grp{S}_3$.
The numerators $N_{5;5}$ and $N_{5;2,3}$ are
linear combinations of the products of one $x^\epsilon_{ijklmn}$ with
monomials in $x_{ij}^2$ of degree three at every point (there are in
total $332\,136$ such monomials). Symmetrized over the stabilizers of the two structures,
$\grp{D}_5\times\grp{S}_3$ and $\grp{S}_2\times\grp{S}_3\times\grp{S}_3$,
they give $5\,216$ and $3\,879$ functions, respectively, which however
only span $1\,840$ and $1\,351$ dimensions, due to Schouten and Gram
identities. Hence there is no unique representative.

To obtain explicit expressions for the two numerators, we isolate one propagator structure at a
time by special internal kinematics: setting
$y_{13}^2=y_{14}^2=y_{24}^2=y_{25}^2=y_{35}^2=0$ leaves only
$g_{12}g_{23}g_{34}g_{45}g_{51}$, whereas setting $y_{ij}^2=0$ for
$i\in\set{1,2}$, $j\in\set{3,4,5}$ leaves only the $g_{12}^2 g_{34} g_{45} g_{53}$ structure.
We extract the parity-odd part by comparing each kinematic point with
its parity image, fit the numerators over finite fields, and
reconstruct their rational coefficients. The representative we obtain
has $1\,820$ and $1\,227$ terms, respectively, with rational
coefficients whose numerators and denominators have up to
$16$ and $12$ digits. In $N_{5;5}$, the factor $x^\epsilon$ involves five, four and
three external points in $678$, $1\,056$ and $86$ of the terms,
respectively; for $N_{5;2,3}$, the corresponding numbers are $413$, $765$ and $49$.
The expression is too long to display, but we provide it
completely in the \mathematica file \ancfile{correlator8odd.m}.%
\footnote{Like the results file of~\cite{Bargheer:2022sfd},
\ancfile{correlator8odd.m} contains
the two numerators $N_{5;5}$ and $N_{5;2,3}$ modulo the permutation
symmetries, together with a function that returns the symmetrized
result~\eqref{eq:G53odd}.}
We verified that this expression reproduces our parity-odd part at
$200$ further random points (for a new prime) for each of the two $g$-structures, and
that the complete sum~\eqref{eq:G53odd} matches it at generic
kinematics (without special $y$). As a check of the method, the same
procedure at two loops reproduces the two coefficients given in
\secref{sec:two_loops}.

\paragraph{Implementation.}

Since our \mathematica implementation is too inefficient to handle eight points, we
wrote a new implementation of Steps~1--5 in C++.%
\footnote{This code was written by the Anthropic Claude Opus~5.5 LLM under our
guidance.}
It reproduces the
one- and two-loop results, namely the minimal bases of $4$ and $146$
elements, and the same correlators as functions. The main differences
are as follows. In Step~1, we generate one seed term per orbit of the
stabilizer of each invariant, and we identify the manifestly vanishing
terms as those that are mapped to minus themselves by some permutation.
In Step~3, we solve the Ward identities exactly, by sparse elimination.
In Steps~2 and~4, we evaluate the symmetrized and projected terms at
random kinematic points over $\mathbb{F}_p$.%
\footnote{The evaluation is vectorized, employing the
single-instruction-multiple-data (SIMD) operations of modern CPUs.}
Here only those permutations contribute that keep all outer labels of
the invariants among $1,\dots,5$. All linear algebra is exact
modulo~$p$, and we choose the basis greedily, preferring short
invariants. Finally, we impose the OPE condition (Step~5)
separately for different primes, and reconstruct the exact solution from about $90$ primes,
as described above. On a single node with $96$ cores, the Ward
identities take $40\,$s, the basis takes about $8\,$min, and the OPE
condition about $1\,$min per prime. At two loops, the complete
computation takes $3\,$s on a laptop, compared to about $25\,$min with
the \mathematica implementation.

While both implementations find the same correlators, they
write them in terms of different representatives. Both choose the
minimal basis greedily from an ordered list of the ansatz terms, and
both prefer terms further down in this list. The invariants appear in
the same order in both lists, but the monomials that multiply a given
invariant are ordered differently. Therefore the two implementations
select different minimal bases (at two loops, $80$ of the $146$ basis
elements agree), and they express the unique solution in different
bases. The two representatives differ by a combination of ansatz terms
that vanishes after symmetrization. At one and two loops, the C++
implementation thus finds representatives that are different
from~\eqref{eq:BootstrapOutput} and~\eqref{eq:G52full}. At two loops,
the C++ representative
has $144$ instead of $142$ terms, but they are built from the
same $10$ invariants as~\eqref{eq:G52full}. The one- and two-loop
expressions in this paper, as well as the files \ancfile{correlator6.m}
and \ancfile{correlator7.m}, are those of the \mathematica
implementation.
The three-loop file \ancfile{correlator8cpp.m} comes from the C++
implementation.

At four loops (nine points), we estimate about $5\cdot10^8$ seed terms,
and the dimension of the minimal basis is unknown. The size of that problem is beyond the
capabilities of the present method. We comment on possible strategies in the
Conclusions.

\paragraph{Code.}

We provide the C++ bootstrap code together with
the \mathematica implementation, see the last paragraph
in \secref{sec:algorithm}.

\subsection{Amplitude Limits}
\label{sec:amplitude_limits}

A strong consistency check of our results is provided by the
correlator/amplitude
duality~\cite{Alday:2010zy,Eden:2010zz,Eden:2011yp,Eden:2011ku,Adamo:2011dq}:
when consecutive points become lightlike separated, the correlator
reduces to (products of) scattering amplitudes. We consider two types
of such limits. In the first, the five external points form a null
pentagon, and the integrand reduces to the square of the five-point
MHV amplitude. In the second, the null polygon has $k>5$ corners,
namely the five external points and $k-5$  integration points,
and the limit yields products of N$^j$MHV superamplitudes. In the
normalization fixed by the comparison with previous integrand results~\cite{Bargheer:2022sfd,Bargheer:2025uai}, the
pentagon limit holds exactly, with unit coefficient.
The limits of the second type then have no free parameter. We verified
that they all hold, for all $5\leq k\leq5+\ell$ and $\ell\leq3$.

\paragraph{Pentagon Limit.}

In the limit $x_{12}^2,x_{23}^2,x_{34}^2,x_{45}^2,x_{51}^2\to0$, the
integrand reduces to the square of the five-point MHV amplitude,
\begin{equation}
\lim_{x_{i,i+1}^2\to0}
\frac{\integrand_5^{(\ell)}}{g_{12}g_{23}g_{34}g_{45}g_{51}}
=\brk{M_5^2}^{(\ell)}
\equiv\sum_{v\subseteq\set{6,\dots,5+\ell}}
m_5^{(|v|)}(v)\,m_5^{(\ell-|v|)}(\bar v)
\,,
\label{eq:pentagonLimit}
\end{equation}
\begin{equation}
M_5=\frac{A_5^{\text{MHV}}}{A_5^{\text{MHV,tree}}}
=1+\sum_{\ell=1}^{\infty}a^\ell\,\frac{1}{\ell!}
\int\frac{d^4x_6}{-4\pi^2}\cdots\frac{d^4x_{5+\ell}}{-4\pi^2}\;
m_5^{(\ell)}(x_6,\dots,x_{5+\ell})
\,,\qquad
m_5^{(0)}=1
\,,
\label{eq:M5expansion}
\end{equation}
where $m_5^{(\ell)}$ is the $\ell$-loop integrand of the MHV amplitude
divided by the tree amplitude, $v$ runs over the subsets of the
integration points, and $\bar v$ is its complement. Up to three loops:
\begin{align}
\brk{M_5^2}^{(1)}&=2m_5^{(1)}(6)
\,,\nn\\
\brk{M_5^2}^{(2)}&=2m_5^{(2)}(6,7)+2m_5^{(1)}(6)\,m_5^{(1)}(7)
\,,\nn\\
\brk{M_5^2}^{(3)}&=2m_5^{(3)}(6,7,8)
+2\sum_{v=6}^{8}m_5^{(1)}(v)\,m_5^{(2)}(\bar v)
\,.
\label{eq:M5squaredLowOrders}
\end{align}
Here $a=g_{\text{YM}}^2\Nc/(4\pi^2)$, and the integrals are
Euclidean, with the measure normalized as
in~\cite{Eden:2011we,Heslop:2022xgp}. The pentagon
limit~\eqref{eq:pentagonLimit} is the integrand-level form of the
correlator/amplitude duality $\avg{\cO_1\cdots\cO_5}/\avg{\cO_1\cdots\cO_5}^{(0)}\to M_5^2$ if the
correlator is expanded in the same coupling and with the same measure,
\begin{equation}
\avg{\cO_1\cdots\cO_5}=C_5\Bigl[g_{12}g_{23}g_{34}g_{45}g_{51}+\dots
+\sum_{\ell=1}^{\infty}\frac{a^\ell}{\ell!}
\int\frac{d^4x_6}{-4\pi^2}\cdots\frac{d^4x_{5+\ell}}{-4\pi^2}\;
\integrand_5^{(\ell)}\Bigr]
\,,
\label{eq:G5expansion}
\end{equation}
where $C_5$ is the coefficient of each cyclic propagator structure at tree
level, and the dots stand for the other tree-level structures.
The expansion is the $\tilde n=5$ case of the general
normalization~\eqref{eq:integrandNormalization}, which means that
$\integrand_5^{(\ell)}$ is normalized as in~\cite{Bargheer:2022sfd}.%
\footnote{Equation (2.3)
of~\cite{Bargheer:2022sfd} differs from~\eqref{eq:G5expansion} by a factor
$(-1)^\ell/\ell!$ (with the constant $C_{2\dots2}$ from (2.17)
there). Since the integrands $f$ of~\cite{Bargheer:2022sfd} satisfy the
pentagon limit with unit coefficient as above, equation (2.3) there should
include this factor (for its sign, see footnote~\ref{fn:measureSign}).}
At one, two, and three loops, \eqref{eq:pentagonLimit} holds exactly in the
normalization of~\cite{Bargheer:2022sfd,Bargheer:2025uai}, which we
verified by an exact rational computation.
Since a single constant normalizes the whole
correlator, the parity-odd part is normalized together with the
parity-even part. For the comparison of the parity-odd parts, we
identify $\ii\eps_{12345v}$ of~\cite{Ambrosio:2013pba} with
$-x^\epsilon_{12345v}$, which is fixed at one loop.%
\footnote{Up to the sign, this follows from eq.~(12)
of~\cite{Ambrosio:2013pba}: there, $\eps_{123456}\eps_{123457}$ is the
determinant of the matrix $x_{ij}^2$ with $i\in\set{1,\dots,6}$ and
$j\in\set{1,\dots,5,7}$, whereas $x^\epsilon_{123456}x^\epsilon_{123457}$
is minus this determinant. The sign is fixed by the one-loop comparison
in \secref{sec:One_loop_bootstrap}, which implies
$\eps_{123456}=-8X^{\text{anti}}_{123456}$ in terms of the invariant
of~\cite{Bargheer:2025uai}.}
The one-loop case was discussed in \secref{sec:One_loop_bootstrap}
(see also~\cite{Bargheer:2025uai}). The parity-odd part at
two loops is made explicit in the next paragraph. At three loops, our result
agrees with the three-loop integrand of~\cite{Ambrosio:2013pba}, including
the parity-even and the parity-odd parts. We performed this
comparison numerically over finite fields, at random null-pentagon
kinematics parametrized by momentum twistors~\cite{Hodges:2009hk}.

\paragraph{Two Loops: Parity-Odd Part.}

At two loops, the parity-odd part of the limit~\eqref{eq:pentagonLimit}
can be made explicit: $\integrand_5^{(2),\text{odd}}$ must reproduce the
parity-odd part of the two-loop amplitude
integrand~\cite{Bern:2006vw,ArkaniHamed:2010gh,Ambrosio:2013pba}.
In the null-pentagon limit,
\begin{multline}
	\frac{
		\,\integrand_5^{(2),\text{odd}}
	}{
		g_{12} g_{23} g_{34} g_{45} g_{51}
	}
	\;\xrightarrow{\;\;
		x_{12}^2,x_{23}^2,x_{34}^2,x_{45}^2,x_{51}^2\,\to\,0
		\;\;}\;
	\\
	\frac{1}{4}\brk*{
		\frac{
			2 \, x_{14}^2 x_{25}^2 x_{36}^2x_{57}^2 \, x_{123467}^{\epsilon}
			- x_{17}^2\brk!{
				4  x_{27}^2 x_{35}^2 x_{46}^2
				-2 x_{25}^2 x_{37}^2 x_{46}^2
				+x_{24}^2 x_{35}^2 x_{67}^2
			} x_{123456}^{\epsilon}
		}{ x_{67}^2 \prod_{i=1}^5
			(x_{i6}^2x_{i7}^2)
		}
	}
	\\
	+(\grp{D}_5\times\grp{S}_2\,\text{perms})
	\,.
	\label{eq:OddAmpLimitFirst}
\end{multline}
At first sight, it appears that this cannot match the square of the
amplitude integrand, in particular due to the presence of
$x^{\epsilon}_{123467}$, which does not appear in the amplitude
integrand (the latter is expressed exclusively in terms of
$x^{\epsilon}_{12345v}$, with $v$ one of the integration points).
However, we have checked that the following identity holds in null-pentagon
kinematics:
\begin{multline}
x_{14}^2 x_{25}^2 x_{36}^2 x_{57}^2 x_{123467}^{\epsilon}
-x_{17}^2 x_{46}^2
\brk{x_{27}^2 x_{35}^2-x_{25}^2 x_{37}^2}
x_{123456}^{\epsilon}
+(\grp{D}_5\times\grp{S}_2\,\text{perms})
\\
\;\xrightarrow{\;\;
x_{12}^2,x_{23}^2,x_{34}^2,x_{45}^2,x_{51}^2\,\to\,0
\;\;}\;
0\,.
\label{eq:zerorelationnew}
\end{multline}
By this identity, the first and third terms in~\eqref{eq:OddAmpLimitFirst}
combine into $2x_{17}^2x_{27}^2x_{35}^2x_{46}^2\,x^\epsilon_{123456}$, which
cancels half of the second term. The limit thus reduces to
\begin{multline}
\frac{
\,\integrand_5^{(2),\text{odd}}
}{
g_{12} g_{23} g_{34} g_{45} g_{51}
}
\;\xrightarrow{\;\;
x_{12}^2,x_{23}^2,x_{34}^2,x_{45}^2,x_{51}^2\,\to\,0
\;\;}\;
\\
- \frac{1}{4}\,\frac{
\brk*{2 x_{27}^2 x_{35}^2 x_{46}^2 + x_{24}^2 x_{35}^2 x_{67}^2} \, x_{123456}^{\epsilon}
}{
x_{16}^2 x_{26}^2 x_{36}^2 x_{46}^2 x_{56}^2
\, x_{67}^2 \,
x_{27}^2 x_{37}^2 x_{47}^2 x_{57}^2
}
+(\grp{D}_5\times\grp{S}_2\,\text{perms})
\,.
\label{eq:G52OddAmpLimit}
\end{multline}
The first term can be identified as the parity-odd part of the two-loop
amplitude integrand, which is a pentabox (see \eg (47)
in~\cite{Ambrosio:2013pba}), whereas the second term is the parity-odd
part of the one-loop amplitude integrand (a pentagon) multiplied by the
parity-even part of the one-loop amplitude integrand (a box), precisely
as predicted by~\eqref{eq:pentagonLimit} and~\eqref{eq:M5squaredLowOrders}:
\begin{equation}
\brk{M_5^2}^{(2),\text{odd}}=2m_5^{(2),\text{odd}}(6,7)
+2\brk^1{m_5^{(1),\text{odd}}(6)\,m_5^{(1),\text{even}}(7)
+m_5^{(1),\text{even}}(6)\,m_5^{(1),\text{odd}}(7)}
\,.
\end{equation}
%

\paragraph{Higher Polygons.}

The $(5{+}\ell)$-point tree correlator can not only be viewed as a
five-point $\ell$-loop integrand, but also as an integrand for
$k=6,7,\dots,5{+}\ell$ points, at $\ell{-}1,\ell{-}2,\dots,1,0$ loops,
respectively, as discussed in \secref{sec:integrands}.
More precisely, it is the integrand of
the next-to-maximally nilpotent part (of Grassmann degree $4(k-5)$) of
the $k$-point supercorrelator.
We can then take polygonal lightlike limits of these integrands to obtain higher-point squared amplitudes.
Consider then the $k$-point lightlike limit, where $k$ coordinates
$x_i$ with $i=1,\dots,k$ are taken cyclically lightlike separated,
while the remaining points, $k+1,\dots,5+\ell$, stay generic. On the
amplitude side, the latter become loop integration points. The
$\rho$ coordinates can be related to the Grassmann variables $\chi$ of the
superamplitude, via the dictionary of~\cite{Eden:2011ku} in momentum
supertwistors. The limit then reads, with $m=k-5$, and with the labels
of the polygon points taken modulo~$k$, \ie $x^2_{k\,k+1}\equiv
x^2_{k1}$ and $y^2_{k\,k+1}\equiv y^2_{k1}$,
\begin{equation}
	\lim_{x^2_{i\,i+1}\to0}\;
	\prod_{i=1}^{k}x^2_{i\,i+1}\;
    \frac{\partial^4}{\partial\rho_{k+1}^4}\cdots
    \frac{\partial^4}{\partial\rho_{5+\ell}^4}\,G_{5+\ell}
	=\prod_{i=1}^{k}y^2_{i\,i+1}\;
	\eval^1{\brk*{\mathcal{A}_k^2}^{(\ell-m)}}_{\chi^{4m}}
	\,,
	\label{eq:polygonLimit1}
\end{equation}
where
\begin{equation}
\eval^1{\brk*{\mathcal{A}_k^2}^{(L)}}_{\chi^{4m}}
=\sum_{j_1+j_2=m}\;\sum_{v}\;
\mathcal{A}^{(|v|)}_{k;j_1}(v)\,\mathcal{A}^{(L-|v|)}_{k;j_2}(\bar v)
\,.
\label{eq:A2product}
\end{equation}
Here, $\mathcal{A}^{(L)}_{k;j}$ is the $L$-loop integrand of the
$k$-point N$^j$MHV superamplitude divided by the MHV tree amplitude,
in the $1/L!$ convention of~\eqref{eq:M5expansion}, such that
$\mathcal{A}^{(L)}_{k;0}=m_k^{(L)}$,
and $v$ runs over the
subsets of the $L$ loop integration points, with $\bar v$ its
complement.
To relate to our explicit results, which are for the projection onto
the five-point integrand $\tilde
G_5^{(\ell)}$~\eqref{eq:(n+l)-point_superintegrand}, we must further
project both sides onto $\rho_{6}^4\dots \rho_{k}^4$ and obtain
\begin{equation}
\lim_{x^2_{i\,i+1}\to0}\;
\prod_{i=1}^{k}x^2_{i\,i+1}\;\integrand_5^{(\ell)}
=\prod_{i=1}^{k}y^2_{i\,i+1}\;
\Big[\brk!{\mathcal{A}_k^2}^{(\ell-m)}\Big]_{\rho^4_{6}\cdots\rho^4_{k}}
\,,
\label{eq:polygonLimit}
\end{equation}
where $[\cdots]_{\rho^4_{6}\cdots\rho^4_{k}}$ denotes the coefficient of
$\rho^4_{6}\cdots\rho^4_{k}$ after translating $\chi$ into $\rho$ by the
dictionary, \ie the top component in the Grassmann variables of the
polygon integration points.
In~\eqref{eq:polygonLimit}, the Lagrangian points $6,\dots,k$ sit at
adjacent corners of the polygon. Other distributions of the Lagrangian
points around the polygon correspond to other Grassmann components.
If we instead project~\eqref{eq:polygonLimit1} onto
$\rho^4_{a_1}\cdots\rho^4_{a_m}$ for any other $m$ corners
$a_1,\dots,a_m$ of the polygon, we obtain, by the permutation
symmetry~\eqref{eq:permSymm} of $G_{5+\ell}$ and after relabeling
the points, the analog of~\eqref{eq:polygonLimit} with the Lagrangian
points at the corners $a_1,\dots,a_m$. Since we compare only the
integrand $\integrand_5^{(\ell)}$, and not all components
of~\eqref{eq:polygonLimit1}, these other distributions of the Lagrangian
points provide further checks.

For the maximal polygon, $k=5+\ell$, all
integration points lie on the polygon, and only tree amplitudes
appear:
\begin{equation}
k=5+\ell:\qquad
\lim_{x^2_{i\,i+1}\to0}\;
\prod_{i=1}^{5+\ell}x^2_{i\,i+1}\;\integrand_5^{(\ell)}
=\prod_{i=1}^{5+\ell}y^2_{i\,i+1}\;
\Big[\sum_{j=0}^{\ell}\mathcal{A}_{5+\ell;j}\,\mathcal{A}_{5+\ell;\ell-j}\Big]_{\rho_6^4\cdots\rho_{5+\ell}^4}
\,.
\label{eq:polygonLimitTree}
\end{equation}
This provides a direct test of the Born-level supercorrelator,
$G_{5+\ell}$.
For $\ell=1,2,3$, the right-hand side involves
$2\mathcal{A}_{6;1}$, $2\mathcal{A}_{7;2}+\mathcal{A}_{7;1}^2$, and
$2\mathcal{A}_{8;3}+2\mathcal{A}_{8;1}\mathcal{A}_{8;2}$, respectively.
All cases that we verified are listed in \tabref{tab:polygonLimits}.
\begin{table}
\centering
\small
\begin{tabular}{ccccll}
\toprule
$\ell$ & $k$ & $m$ & $L$ & top component of $(\mathcal{A}_k^2)^{(L)}$ & amplitude input \\
\midrule
$1$ & $5$ & $0$ & $1$ & $2m_5^{(1)}$ & \citeleft\citen{Ambrosio:2013pba}\citeright \\
$1$ & $6$ & $1$ & $0$ & $2\mathcal{A}_{6;1}$ & tree \\
\midrule
$2$ & $5$ & $0$ & $2$ & $(M_5^2)^{(2)}$ & \citeleft\citen{Ambrosio:2013pba}\citeright \\
$2$ & $6$ & $1$ & $1$ & $2\mathcal{A}^{(1)}_{6;1}+2m_6^{(1)}\mathcal{A}_{6;1}$ & one loop~\cite{ArkaniHamed:2010gh} \\
$2$ & $7$ & $2$ & $0$ & $2\mathcal{A}_{7;2}+\mathcal{A}_{7;1}^2$ & trees \\
\midrule
$3$ & $5$ & $0$ & $3$ & $(M_5^2)^{(3)}$ & \citeleft\citen{Ambrosio:2013pba}\citeright \\
$3$ & $6$ & $1$ & $2$ & $2\big[\mathcal{A}^{(2)}_{6;1}+\sum_v m_6^{(1)}(v)\,\mathcal{A}^{(1)}_{6;1}(\bar v)+m_6^{(2)}\mathcal{A}_{6;1}\big]$ & two loops~\cite{ArkaniHamed:2010gh} \\
$3$ & $7$ & $2$ & $1$ & $2\mathcal{A}^{(1)}_{7;2}+2\mathcal{A}^{(1)}_{7;1}\mathcal{A}_{7;1}+2m_7^{(1)}\mathcal{A}_{7;2}$ & one loop~\cite{ArkaniHamed:2010gh}, double cuts \\
$3$ & $8$ & $3$ & $0$ & $2\mathcal{A}_{8;3}+2\mathcal{A}_{8;1}\mathcal{A}_{8;2}$ & trees \\
\bottomrule
\end{tabular}
\caption{Null-polygon limits verified at $\ell\leq3$: $k$ corners, $m$
integration points on the polygon, $L$ loop integration points.}
\label{tab:polygonLimits}
\end{table}
For each $(\ell,k)$, we checked all inequivalent distributions of the Lagrangian points among the external points around the polygon (up to
the $\grp{S}_5\times\grp{S}_\ell$ symmetry of $\integrand_5^{(\ell)}$
and the dihedral symmetry of the polygon), which are $1$, $3$ and $5$
classes for $m=1,2,3$.
We find that all limits hold with unit
coefficient.
This provides a strong independent check of our result.
Note that the left-hand
side of~\eqref{eq:polygonLimit} does not depend on the polarizations
$y_6,\dots,y_k$ of the polygon integration points, since only their $\rho^4$
component, the Lagrangian, contributes. On the right-hand side,
each of these $y_{i}$ enters through the factors $y^2_{i-1\,i}$ and
$y^2_{i\,i+1}$,
and through the dictionary between $\rho$ and $\chi$.
We checked with random $y_{i}$ that this dependence indeed cancels.

On the amplitude side, we use tree amplitudes from the BCFW recursion
in momentum twistors~\cite{ArkaniHamed:2010kv}, as well as the local
one- and two-loop MHV and NMHV integrands of~\cite{ArkaniHamed:2010gh},
with the sign convention for the loop measure used there. At $\ell=3$,
$k=7$, the limit also involves the one-loop N$^2$MHV heptagon integrand
$\mathcal{A}^{(1)}_{7;2}$. Since all other ingredients are known, the
limit gives a prediction for $\mathcal{A}^{(1)}_{7;2}$ (in the
Grassmann components selected by the Lagrangian insertions). We
computed $\mathcal{A}^{(1)}_{7;2}$ independently from its double cuts,
and found that it matches.%
\footnote{We write $\mathcal{A}^{(1)}_{7;2}$ as
$N(AB)/\prod_{i}\langle AB\,i{-}1\,i\rangle$, where $N$ is a polynomial
of degree $3$ in the Plücker coordinates of the loop line $(AB)$. On
the double cuts $\langle AB\,a{-}1\,a\rangle=\langle
AB\,b{-}1\,b\rangle=0$, the integrand factorizes into the numerator of
the one-loop MHV integrand times products of tree amplitudes. Imposing
this for all non-adjacent pairs $(a,b)$ yields a consistent linear
system of full rank, which determines $N$ uniquely. For NMHV, the same
construction reproduces the integrand of~\cite{ArkaniHamed:2010gh}.
We also verified that our result agrees, in all Grassmann components,
with the one-loop N$^2$MHV integrand of the chiral box
expansion~\cite{Bourjaily:2013mma} (evaluated with their \mathematica
package). The one-loop integrands of~\cite{Bourjaily:2013mma} carry an
overall factor $-1$ relative to those of~\cite{ArkaniHamed:2010gh},
the same at every MHV degree, which is a convention for the loop
measure.}
All checks are performed with exact arithmetic over finite fields, at
random momentum-twistor kinematics, for two different primes.

Higher polygon limits have previously been studied for the four-point
correlator~\cite{Heslop:2018zut,Heslop:2022xgp}.
For the five-point integrand at one loop, both the pentagon and
the hexagon limit of the six-point correlator were considered
in~\cite{Chicherin:2015bza}, where the pentagon limit was used to fix the
overall normalization (see also~\cite{Eden:2017fow}, Appendix~A there).
The null $n$-gon limit of the NMHV part of the $n$-point Born-level
correlator was derived for any $n$ in~\cite{Eden:2011yp,Chicherin:2014uca}.
At two loops, the pentagon and hexagon limits were verified, including
their parity-odd terms, for special components of the correlator that
were computed directly in the null limit~\cite{Eden:2010ce,Eden:2011ku}.
The limits of the complete correlators, the heptagon limit at $\ell=2$,
and all limits at $\ell=3$ are new.

The parity-odd part of the correlator does not vanish in any of the
polygon limits, and it matches the parity-odd part of the respective
amplitude integrands. We extracted the correlator and amplitude parity-odd parts by evaluating
each limit on parity-conjugated kinematic points. The
comparison thus tests the parity-odd part of the correlator as well.
\begin{table}[t]
\centering
\small
\begin{tabular}{ccrr}
\toprule
$\ell$ & distribution & rank & free \\
\midrule
$2$ & $(0,5)$ & $144$ & $2$ \\
$2$ & $(1,4)$ & $146$ & $0$ \\
$2$ & $(2,3)$ & $146$ & $0$ \\
\midrule
$3$ & $(0,0,5)$ & $12\,163$ & $183$ \\
$3$ & $(0,1,4)$ & $12\,341$ & $5$ \\
$3$ & $(0,2,3)$ & $12\,341$ & $5$ \\
$3$ & $(1,1,3)$ & $12\,316$ & $30$ \\
$3$ & $(1,2,2)$ & $12\,340$ & $6$ \\
\midrule
$3$ & $(0,0,5)$ and $(0,1,4)$ & $12\,341$ & $5$ \\
$3$ & $(0,0,5)$ and $(1,1,3)$ & $12\,346$ & $0$ \\
$3$ & $(0,0,5)$ and $(1,2,2)$ & $12\,341$ & $5$ \\
$3$ & $(0,1,4)$ and $(1,1,3)$ & $12\,346$ & $0$ \\
$3$ & $(0,1,4)$ and $(1,2,2)$ & $12\,341$ & $5$ \\
$3$ & $(1,1,3)$ and $(1,2,2)$ & $12\,346$ & $0$ \\
\bottomrule
\end{tabular}
\caption{Constraints from the maximal null-polygon limit, $k=5+\ell$,
for each distribution of the Lagrangian points on the polygon.
A distribution is labeled by the numbers of external points between
consecutive Lagrangian points around the polygon (up to rotation and
reflection).
The column ``rank'' gives the number of independent
constraints that the limit imposes on a general linear combination of
the minimal basis ($146$ elements at $\ell=2$, $12\,346$ at $\ell=3$).
The column ``free''
counts the parameters that remain free besides the overall
normalization.
The distributions $(0,1,4)$ and $(0,2,3)$ give identical
constraints, which contain the constraints of $(0,0,5)$ and of
$(1,2,2)$. Adding either of the latter two distributions to $(0,1,4)$
therefore does not increase the rank. At $\ell=3$, the limit thus fixes
$\integrand_5^{(3)}$ (up to normalization) precisely when $(1,1,3)$ is
combined with at least one other distribution.}
\label{tab:polygonRanks}
\end{table}

\paragraph{Correlators from Amplitudes.}

It turns out that the amplitude limits are strong enough to fix the correlator by
themselves, after imposing superconformal invariance and complete
permutation symmetry, \ie they can replace the OPE condition.
A rank analysis shows that, imposed on a general linear
combination of the minimal basis, already the maximal (tree-level)
polygon limit, $k=5+\ell$, including all distributions of the Lagrangian
points among the external points, fixes $\integrand_5^{(\ell)}$ completely (up
to normalization) for all $\ell\leq3$ (the constraints from each
distribution separately are listed in \tabref{tab:polygonRanks}).
Perhaps this is not too
surprising, given that this limit was also shown to determine the
$(4+\ell)$-point maximally nilpotent supercorrelator (containing the
four-point $\ell$-loop integrand)~\cite{He:2024cej}.
Indeed, for the planar four-point correlator, the null
$(4{+}\ell)$-gon limit, in which the correlator reduces to squared tree
amplitudes~\cite{Eden:2010zz,Eden:2011yp,Eden:2011ku,Adamo:2011dq},
together with the soft limit of these
amplitudes~\cite{He:2024hbb}
fixes all
coefficients up to eight loops, relating consecutive loop
orders (see the end of Section~3 in~\cite{He:2024cej}).%
\footnote{Originally, the eight-loop
correlator was obtained with the soft-collinear bootstrap, which
uses the null four-gon limit (the four-point loop amplitude)
instead~\cite{Bourjaily:2015bpz}.}
The square and pentagon rules
of~\cite{Bourjaily:2016evz}, which together with the triangle rule fix
the planar four-point correlator to ten loops, likewise rely on the
correlator/amplitude duality.
The polygon limits could thus be used instead of the OPE
condition~\eqref{eq:OPEconstraint} to determine the correlator. In practice, however, they are more
complicated: they are computationally not easier (imposed numerically,
they require as many equations as there are basis elements), and less
straightforward, since they require auxiliary data (the amplitudes),
whereas the OPE condition needs none. Furthermore, it is satisfying
that the OPE condition gives a fully self-contained derivation purely in terms of
correlators, without bringing in other objects.

\section{Uniqueness of the Supercorrelator}
\label{sec:projectionInjective}

In \secref{sec:five-point-bootstrap}, we have determined the
five-point integrands~$\integrand_5^{(\ell)}$ at one, two and three
loops. Our bootstrap imposes all constraints on the integrand
component, \ie on the projection $\mathcal{P}:\superI\mapsto I$
of~\eqref{eq:integrandProjection}.
Its ansatz~\eqref{eq:20primeSupercorrelatorAnsatz} is spanned by
symmetrized terms $(M_{a,i}\,\superI_a)^{\text{sym}}$, in which a
scalar invariant~$\superI_a$ of \secref{sec:allInvariants} is
multiplied by a monomial~$M_{a,i}$ in the $x_{ij}^2$ and
$x^\epsilon_{ijklmn}$ and summed over all permutations of the $n=5+\ell$
points, see~\eqref{eq:MIsym}.
The solution for the integrand component therefore determines the full
supercorrelator~$G_{n}$ only if~$\mathcal{P}$ is injective on
the span of the symmetrized ansatz terms $(M_{a,i}\,\superI_a)^{\text{sym}}$,
\ie if no non-vanishing linear combination~$\Phi$ of
these terms has $\mathcal{P}(\Phi)=0$.

\paragraph{Linear Combinations of Components.}

The reconstruction~\eqref{eq:fromItoSuperI} in
\secref{sec:tensorial-invariants} does not settle the question of
injectivity. It shows that each single component
$\superI_{ijkl}^{\alpha\beta\gamma\delta,abcd}$ with fixed $i,j,k,l\leq5$ is
determined by its projection $I_{ijkl}^{\alpha\beta\gamma\delta,abcd}$. However, the parameters~$\Xi$ of the
reconstruction differ from component to component. The projections of
different components could therefore potentially satisfy linear relations that the
components themselves do not obey, in which case $\mathcal{P}$ would
not be injective on their linear combinations.
Our ansatz forms such
linear combinations in two ways: the indices of each invariant are
contracted with $(x,y)$ tensors to form scalars, and invariants with
different labels $i,j,k,l$ are combined into
$\grp{S}_{n}$-symmetric terms.
To see which of the two matters, \ie which of the two ways the ansatz
combines invariant components can make the projection lose information,
in \tabref{tab:uniquenessFamilies}
we compare, at a generic fixed point~$x$ and for fixed $i,j,k,l\leq5$, the dimension of the span of
the components with the dimension of the span of their
projections, as functions of~$y$,
for the invariants with open indices and for $y$-contracted invariants $\superI_{ijkl}^{\alpha\beta\gamma\delta}$~\eqref{eq:contracted_c_indices}.
In other words we ask whether
\begin{equation}
\lambda_{\alpha\beta\gamma\delta,abcd}(x)\,
I_{ijkl}^{\alpha\beta\gamma\delta,abcd}(x,y)=0
\quad\Longrightarrow\quad
\lambda_{\alpha\beta\gamma\delta,abcd}(x)\,
\superI_{ijkl}^{\alpha\beta\gamma\delta,abcd}(x,y,\rho)=0
\,,
\label{eq:injectivityQuestion}
\end{equation}
for arbitrary coefficients $\lambda$ that are functions of~$x$.%
\footnote{\label{fn:rationalCoefficients}The
implication~\eqref{eq:injectivityQuestion} with $x$-dependent
coefficients~$\lambda$ holds if and only if it holds with constant coefficients at
a generic fixed point~$x$. If $\mathcal{P}$ had a non-zero kernel on the
span of the components at generic~$x$, this kernel would be spanned by
combinations whose coefficients are rational functions of~$x$, giving
a counterexample~$\lambda(x)$. Conversely, if there
is no kernel at generic~$x$, then~\eqref{eq:injectivityQuestion} holds
for any~$\lambda(x)$.}
We ask the same question for the $y$-contracted
components
$I_{ijkl}^{\alpha\beta\gamma\delta}$~\eqref{eq:contracted_c_indices},
contracted with arbitrary $x$-dependent coefficients
$\lambda_{\alpha\beta\gamma\delta}(x)$.
Since the coefficients~$\lambda$
in~\eqref{eq:injectivityQuestion} do not depend on~$y$,
they are constants at fixed~$x$.
Probing them at numerical fixed~$x$, we find that both implications
hold within the space of superinvariants with a single set of fixed
labels $i,j,k,l$ (\tabref{tab:uniquenessFamilies}).
We conclude that
contraction of individual tensor invariants with $(x,y)$ tensors does not spoil the
uniqueness of the uplift. In contrast, $\mathcal{P}$ is not injective
on the span of $y$-contracted components of all invariants with labels
$i,j,k,l\leq5$ taken together, \ie in general
\begin{equation}
\sum_{i,j,k,l\leq5}\lambda^{ijkl}_{\alpha\beta\gamma\delta}(x)\,
I_{ijkl}^{\alpha\beta\gamma\delta}(x,y)=0
\quad\not\Longrightarrow\quad
\sum_{i,j,k,l\leq5}\lambda^{ijkl}_{\alpha\beta\gamma\delta}(x)\,
\superI_{ijkl}^{\alpha\beta\gamma\delta}(x,y,\rho)=0
\,.
\label{eq:injectivityFails}
\end{equation}
At six points, these components span a
space of dimension~$156$, while their projections span only~$21$
dimensions.%
\footnote{The number $21$ does not depend on the loop order,
since the projections only involve the points $1,\dots,5$. At
fixed~$x$, the projections are polynomials in the $y_{ij}^2$ of these
five points, with weight~$2$ at each point. There are in total $22$
such monomials ($12$ of the form
$y_{12}^2y_{23}^2y_{34}^2y_{45}^2y_{51}^2$ and $10$ of the form
$y_{12}^2y_{23}^2y_{31}^2y_{45}^4$), and they are linearly
independent. All projections vanish under the Drukker--Plefka twist
$x_i\to y_i$ (see the paragraph ``Twist Constraints'' in
\secref{sec:tensorial-invariants}), which at fixed~$x$ imposes one
linear condition on the coefficients of these monomials.%
}
The uplift of a linear combination of different invariants
is thus not unique in general, and its uniqueness for our ansatz
requires a separate argument, which we give below.

\begin{table}[t]
\centering
\begin{tabular}{lrrrrrrr}
\toprule
& & \multicolumn{3}{c}{six points} & \multicolumn{3}{c}{seven points} \\
\cmidrule(lr){3-5}\cmidrule(lr){6-8}
components & number & span & rank $\mathcal{P}$ & kernel & span & rank $\mathcal{P}$ & kernel \\
\midrule
$\superI_{1234}^{\alpha_1\alpha_2\alpha_3\alpha_4,c_1c_2c_3c_4}$ & $256$ & $256$ & $256$ & $0$ & $256$ & $256$ & $0$ \\[0.4ex]
$\superI_{1123}^{\alpha_1\alpha_2\alpha_3\alpha_4,c_1c_2c_3c_4}$ & $96$ & $96$ & $96$ & $0$ & $96$ & $96$ & $0$ \\[0.4ex]
$\superI_{1122}^{\alpha_1\alpha_2\alpha_3\alpha_4,c_1c_2c_3c_4}$ & $36$ & $36$ & $36$ & $0$ & $36$ & $36$ & $0$ \\[0.4ex]
$\superI_{1112}^{\alpha_1\alpha_2\alpha_3\alpha_4,c_1c_2c_3c_4}$ & $16$ & $16$ & $16$ & $0$ & $16$ & $16$ & $0$ \\[0.4ex]
$\superI_{1111}^{\alpha_1\alpha_2\alpha_3\alpha_4,c_1c_2c_3c_4}$ & $1$ & $1$ & $1$ & $0$ & $1$ & $1$ & $0$ \\
\midrule
$\superI_{1234}^{\alpha\beta\gamma\delta}$ & $16$ & $16$ & $16$ & $0$ & $16$ & $16$ & $0$ \\[0.4ex]
$\superI_{1123}^{\alpha\beta\gamma\delta}$ & $12$ & $12$ & $12$ & $0$ & $12$ & $12$ & $0$ \\[0.4ex]
$\superI_{1122}^{\alpha\beta\gamma\delta}$ & $9$ & $9$ & $9$ & $0$ & $9$ & $9$ & $0$ \\[0.4ex]
$\superI_{ijkl}^{\alpha\beta\gamma\delta}$, all $i,j,k,l\leq5$ & $715$ & $156$ & $21$ & $135$ & $456$ & $21$ & $435$ \\
\bottomrule
\end{tabular}
\caption{Injectivity of the projection $\mathcal{P}$ on families of
components of superinvariants at six and seven points. For each
family, ``span'' is the dimension of the span of its components as
functions of~$y$ and~$\rho$ at a generic fixed point~$x$,
``rank~$\mathcal{P}$'' and ``kernel'' are the dimensions of the image
and kernel of $\mathcal{P}$. Equal span and rank
thus mean that $\mathcal{P}$ is injective on all linear combinations
of the family with coefficients that do not depend on~$y$. The first
five rows contain the components with open indices, counted modulo the
antisymmetry~(\ref{eq:InvAntisymm}). The contracted components
$\superI^{\alpha\beta\gamma\delta}_{ijkl}$ in the next four rows are
those of~(\ref{eq:contracted_c_indices}), counted modulo the
symmetry~(\ref{eq:IyPermSymm}). The
contracted components of $\superI_{iiii}$ and $\superI_{iiij}$ vanish
identically.%
}
\label{tab:uniquenessFamilies}
\end{table}

Injectivity of the projection (uniqueness of the uplift) must come
from the restricted form of the ansatz, \ie from the specific form of its $x$-dependent
coefficients and its permutation symmetry.
We now show that $\mathcal{P}$ is indeed
injective on the ansatz at all loop orders. At one and two loops, we
test this directly on the full superinvariants
(\secref{sec:superliftDirect}). From three loops on, permutation
symmetry reduces the question to linear algebra at a fixed point~$x$
(\secref{sec:superliftFixedX}), and we settle it for all loop orders
(\secref{sec:superliftAllLoops}).

\subsection{Direct Test at One and Two Loops}
\label{sec:superliftDirect}

\paragraph{Components of Superinvariants.}

To test injectivity of $\mathcal{P}$ on our ansatz, we need all components of the
superinvariants. Like the integrand components, they are minors of the
matrix $Z$~\eqref{eq:Zdef}, now extended to all $n$ points,
\ie $Z$ is the $4n\times16$ matrix
with entries $(Z_{i,\alpha c})^{AB}=x_{i,\alpha}^Ay_{i,c}^{B}$, with rows labeled by
$(i\alpha c)$, $i=1,\dots,n$, and columns labeled by $(AB)$.
A nice way to view  the relevant linear combinations of minors of $Z$ giving a particular component of an invariant is as follows. Define, for any $4n\times4\ell$ matrix $B$,
\begin{equation}
\superI_{i_1i_2i_3i_4}^{\alpha_1\alpha_2\alpha_3\alpha_4,c_1c_2c_3c_4}[B]
=\det\brk!{e_{i_1\alpha_1c_1},\dots,e_{i_4\alpha_4c_4},B,Z}
,
\label{eq:superComponent}
\end{equation}
where $e_{i\alpha c}$ is the unit column vector with a single $1$ in the
row labeled by $(i\alpha c)$. Then if the columns of $B$ are the unit vectors
of the $4\ell$ labels $(m\alpha c)$ with $m\geq6$, the
determinant~\eqref{eq:superComponent} reduces to the $20\times20$
determinant below~\eqref{eq:Zdef} and thus equals the corresponding integrand component projection $I_{i_1i_2i_3i_4}$.
In particular, it vanishes if any of $i_1,\dots,i_4$ exceeds five. If on the other hand
the columns of $B$ are the unit vectors of any other set of $4\ell$
labels, the determinant~\eqref{eq:superComponent} is the
coefficient of the product of the corresponding $\rho_{m,\alpha c}$
(up to a sign), and a
general $B$ gives a linear combination of all components.%
\footnote{Formally, taking every column of $B$ equal to the column vector $(\rho_{i,\alpha c})$, with the Grassmann-odd entries multiplied in column order, gives $(4\ell)!$ times the superinvariant~\eqref{eq:superinvariantDef}, up to a sign.}
 A
superfunction in the next-to-maximally nilpotent sector thus vanishes
if and only if it vanishes for all $B$ when its superinvariants are
evaluated by~\eqref{eq:superComponent}. In practice, we use a few
random matrices $B$ at random kinematic points.%
\footnote{For an efficient evaluation, note that
$\det(v_1,\dots,v_4,C)=c_C\det(v_i\cdot K_j)$ for any
$4n\times(4n-4)$ matrix $C$ of maximal rank, where the columns of the
$4n\times4$ matrix $K$ span the kernel of $C\transpose$ and $c_C$ is a constant.
With $C=(B,Z)$, the
components~\eqref{eq:superComponent} for all labels and indices are
thus $4\times4$ determinants of the rows of $K$.}

\paragraph{Six and Seven Points.}

At six and seven points, we can test injectivity directly.
We evaluate all seed terms $(M_{a,i}\,\superI_a)^{\text{sym}}$ of the
ansatz ($31$ and $1798$ terms, including those that vanish after the
projection, see \tabref{tab:bootstrapSizes}) on~\eqref{eq:superComponent} with random~$B$ and random
kinematics, where the~$y_i$ of the integration points are generic as
well. We assemble the scalar
invariants~\eqref{eq:20primeInvariantNotation} from the components
exactly as in our code, and we work in exact arithmetic modulo two
primes $p\approx2^{31}$. When setting~$B$ such that it selects the
integrand component, the evaluation reproduces the projected values of
our code exactly. We find:
\begin{itemize}
\item The superfunctions $(M_{a,i}\,\superI_a)^{\text{sym}}$ span a
space of dimension $4$ at six points
and $146$ at seven points. Both dimensions agree with those of their
projections, \ie with the sizes of the minimal bases of Steps~1--4 in
our bootstrap (see \tabref{tab:bootstrapSizes}). Hence $\mathcal{P}$ is injective on the ansatz.
\item All terms whose projection vanishes also vanish as
superfunctions. These terms include $H_1$ at one loop
(\secref{sec:One_loop_bootstrap}), and
seven terms at two loops that we found to vanish only numerically
(\secref{sec:two_loops}).
\item The Ward identities of Step~3 hold for the superfunctions.
\end{itemize}
These statements are non-trivial, since the evaluation with
random~$B$ does detect superfunctions whose integrand projection
vanishes, if they exist. Indeed, the test at fixed~$x$ in
\secref{sec:superliftFixedX} finds such
superfunctions at six and seven points (\tabref{tab:fixedX}).

\subsection{Reduction to a Fixed Point}
\label{sec:superliftFixedX}

\paragraph{Permutation Symmetry.}

At eight points, the direct test is too expensive, since each
of the $435\,171$ seed terms (\tabref{tab:bootstrapSizes}) must be summed over $8!$ permutations for
every evaluation. Instead, we use an argument that exploits the
structure of the ansatz.
Let $\Phi$ be a linear combination of the symmetrized ansatz
terms~\eqref{eq:MIsym}. In particular, $\Phi$ is invariant under
$\grp{S}_{n}$. We want to show that
\begin{equation}
\mathcal{P}(\Phi)=0
\quad\Longrightarrow\quad
\Phi=0
\,.
\label{eq:injectivityGoal}
\end{equation}
Suppose therefore that $\mathcal{P}(\Phi)=0$. For any subset $S$ of five points, let
$\mathcal{P}_S$ denote the projection to the component with $\rho^4$ on all points
outside $S$, so that $\mathcal{P}=\mathcal{P}_{\set{1,\dots,5}}$. By
permutation symmetry, $\mathcal{P}_S(\Phi)=0$ for all~$S$, at all~$x$
and~$y$.
The monomial coefficients in the ansatz depend only on~$x$, not on~$y$
or~$\rho$. The same holds for the
$\mathbold{x}$-tensors~\eqref{eq:20primeBasisPolynomialTensors} that are
contracted with the components $\superI_{ijkl}^{\alpha\beta\gamma\delta}$
in~\eqref{eq:20primeInvariantNotation}.
Expanding~$\Phi$ in terms of the scalar
invariants~\eqref{eq:20primeInvariantNotation}, it takes
the form
\begin{equation}
\Phi=\brk*{\sum_{i,j,k,l=1}^{n}
C^{ijkl}_{\alpha\beta\gamma\delta}(x)\,
\superI^{\alpha\beta\gamma\delta}_{ijkl}(x,y,\rho)}^{\text{sym}}
\,,
\label{eq:Texplicit}
\end{equation}
where the coefficients $C^{ijkl}_{\alpha\beta\gamma\delta}$
collect these monomials and $\mathbold{x}$-tensors, and ``sym'' denotes
the sum over all permutations of the $n$ points as
in~\eqref{eq:MIsym}.

We will show that
for $n\geq8$ and arbitrary $x$-dependent coefficients
$\lambda^{ijkl}_{\alpha\beta\gamma\delta}(x)$,
\begin{equation}
\lambda^{ijkl}_{\alpha\beta\gamma\delta}(x)\,
\mathcal{P}_S\brk!{\superI^{\alpha\beta\gamma\delta}_{ijkl}}(x,y)=0
\quad\text{for all } S
\quad\Longrightarrow\quad
\lambda^{ijkl}_{\alpha\beta\gamma\delta}(x)\,
\superI^{\alpha\beta\gamma\delta}_{ijkl}(x,y,\rho)=0
\,,
\label{eq:injectivityAllS}
\end{equation}
with a sum over $i,j,k,l\in\set{1,\dots,n}$ and
over~$\alpha,\beta,\gamma,\delta$.
We see that after collecting the permuted terms in~\eqref{eq:Texplicit},
$\Phi$ is of the form $\lambda\cdot\superI$ as in~\eqref{eq:injectivityAllS}, and since $\mathcal{P}_S(\Phi)=0$ for all~$S$, \eqref{eq:injectivityAllS} then gives $\Phi=0$.

An equivalent statement of~\eqref{eq:injectivityAllS} is as follows:  let $U_x$ be the span of the components
$\superI^{\alpha\beta\gamma\delta}_{ijkl}$, as functions of $y$
and~$\rho$, at a generic fixed point~$x$. Then~\eqref{eq:injectivityAllS}
states that no non-zero element $u\in U_x$ has vanishing
projections $\mathcal{P}_S(u)$ for all~$S$, \ie that the map
$u\mapsto\brk{\mathcal{P}_S(u)}_S$, which collects all projections
of~$u$, is injective on~$U_x$.
We test~\eqref{eq:injectivityAllS} at fixed~$x$ for $8\leq n\leq11$ in
the paragraph ``Test at Fixed $\mathbold{x}$'' below
(\tabref{tab:fixedX}), and prove it for all $n\geq8$
in \secref{sec:superliftAllLoops} and \appref{sec:injectivityProof}.
The statement~\eqref{eq:injectivityAllS} is stronger than necessary in
two respects. First, it does not require
the combination $\lambda\cdot\superI$ to be symmetric
under~$\grp{S}_n$, but only assumes that all projections~$\mathcal{P}_S$
of this combination vanish. Second, it allows
arbitrary $x$-dependent coefficients~$\lambda(x)$, whereas the coefficients
in our ansatz are much more special: they are products of
$\mathbold{x}$-tensors~\eqref{eq:20primeBasisPolynomialTensors} with
monomials of fixed weights in the $x_{ij}^2$ and~$x^\epsilon$, divided
by $\prod_{i<j}x_{ij}^2$ and summed over permutations. The extra
generality explains why~\eqref{eq:injectivityAllS} fails at six and
seven points (\tabref{tab:fixedX}), while $\mathcal{P}$ is still
injective on the ansatz there, as the direct test of
\secref{sec:superliftDirect} shows.

The $y$-independence of the coefficients is essential: with
coefficients depending on~$y$, every value of~$y$ would come with its
own coefficients, and~\eqref{eq:injectivityAllS} would fail trivially.
The coefficients are only $y$-independent for $\twentyprime$ operators, whose $y$-weight~$2$
at every point is saturated by the invariants (Step~1
in \secref{sec:algorithm}). For higher charges, the components
$\superI_{ijkl}^{\alpha\beta\gamma\delta,abcd}$ may be contracted with
various different $y$-tensors, and the scalar coefficients may also
contain powers of~$y_{ij}^2$, thus the argument would require a larger
space~$U_x$.

\paragraph{Test at Fixed \texorpdfstring{$\mathbold{x}$}{x}.}

Since~\eqref{eq:injectivityAllS} allows arbitrary
$x$-dependent coefficients~$\lambda(x)$, it suffices to test it at a generic fixed
point~$x$ (see footnote~\ref{fn:rationalCoefficients}), where it becomes a finite problem of linear algebra in the
dependence on~$y$ and~$\rho$. The components
$\superI_{ijkl}^{\alpha\beta\gamma\delta}$ are symmetric under
simultaneous permutations of the pairs $(i\alpha)$, $(j\beta)$,
$(k\gamma)$, $(l\delta)$, so it suffices to consider
$\binom{2n+3}{4}$ of them. We evaluate them by~\eqref{eq:superComponent}
at many random~$y$. With many random~$B$, the rank of the evaluations
gives $\dim U_x$. With $B$ as for $\mathcal{P}_S$, for all
$\binom{n}{5}$ subsets~$S$, it gives the rank of the map $u\mapsto
\brk{\mathcal{P}_S(u)}_S$ (the left-hand side
of~\eqref{eq:injectivityAllS}). The implication holds if and only if the
two ranks agree. The results are shown in \tabref{tab:fixedX}.
\begin{table}
\centering
\begin{tabular}{lrrrrrr}
\toprule
points $n=5+\ell$ & $6$ & $7$ & $8$ & $9$ & $10$ & $11$ \\
\midrule
components $\binom{2n+3}{4}$ & $1365$ & $2380$ & $3876$ & $5985$ & $8855$ & $12650$ \\
subsets $\binom{n}{5}$ & $6$ & $21$ & $56$ & $126$ & $252$ & $462$ \\
$\dim U_x$ & $156$ & $456$ & $1005$ & $1903$ & $3266$ & $5226$ \\
rank of the $\mathcal{P}_S$ on $U_x$ & $126$ & $427$ & $1005$ & $1903$ & $3266$ & $5226$ \\
\bottomrule
\end{tabular}
\caption{Injectivity test at fixed~$x$: dimension of the span $U_x$ of the
components $\superI^{\alpha\beta\gamma\delta}_{ijkl}$ at a generic
point $x$, and rank of the map
$u\mapsto\brk{\mathcal{P}_S(u)}_S$ on $U_x$ (all
five-point subsets $S$, many random $y$). Equal numbers mean that
the map is injective. The numbers were obtained by exact arithmetic modulo
two primes, at two random points $x$.}
\label{tab:fixedX}
\end{table}
For
eight to eleven points, the two ranks agree, so that the
map is injective.%
\footnote{All numerical statements of \secref{sec:superliftDirect} and of this subsection rely on
evaluations at random points in exact arithmetic modulo two primes
$p\approx2^{31}$, with identical results for both primes. A rank
obtained in this way can only be smaller than or equal to the true rank, never
larger. In \tabref{tab:fixedX}, an
underestimate of $\dim U_x$ could hide a true kernel (whereas
underestimating the rank of the $\mathcal{P}_S$ would appear as a
spurious kernel). The components are polynomials of degree
$\delta=36+4\ell$ in the
random entries of $x$, $y$ and~$B$. By the Schwartz--Zippel
lemma~\cite{DeMillo:1978,Zippel:1979,Schwartz:1980}, a non-zero
polynomial of degree~$\delta$ vanishes at a random point with probability at
most $\delta/p$. The determinant of the evaluations of
$D=\dim U_x$ independent functions at $D$ random points is a polynomial of
degree at most $D\delta$. Hence the lemma bounds
the probability of underestimating $\dim U_x$ by $D\delta/p<2\cdot10^{-4}$ in each
run. The C++ version of our bootstrap code rests on the same
principle: All relations and ranks in Step~4 (\secref{sec:algorithm})
are obtained from evaluations at random points modulo primes.}
Hence, for $\ell=3,\dots,6$, $\mathcal{P}$ is
injective on every permutation-symmetric linear combination of
superinvariants with $y$-independent coefficients, in particular on our
ansatz.
At six and seven points, kernels of dimensions $30$ and $29$ remain,
hence~\eqref{eq:injectivityAllS} does not hold and hence we cannot use
the above argument to infer
the injectivity of~$\mathcal{P}$ on the permutation-symmetric ansatz.
In these cases, the direct test of \secref{sec:superliftDirect} settles the
question. As an additional check at eight points, we verified directly
that the~$96$ terms that vanish only numerically after the projection
(see the paragraph ``Ansatz and Basis'' in \secref{sec:threeLoops})
also vanish as superfunctions.

\subsection{Injectivity at All Loop Orders}
\label{sec:superliftAllLoops}

The above test at fixed $x$ covers $8\le n\le 11$. We now show
that~\eqref{eq:injectivityAllS} holds for all $n\ge 8$, starting from
an exact count of $\dim U_x$.

\paragraph{Counting Components.}

We can derive the dimensions of $U_x$ from identities among the
components $\superI_{ijkl}^{\alpha\beta\gamma\delta}$. At fixed~$x$, the components
satisfy two families of linear relations with
constant coefficients. First, the Ward identities~\eqref{eq:WardGeneral}
imply
\begin{equation}
\sum_{i=1}^{n}x_{i,\alpha}^A\,\superI_{ijkl}^{\alpha\beta\gamma\delta}=0
\qquad(A=1,\dots,4)
\label{eq:WardContracted}
\end{equation}
for all $j,k,l$ and $\beta,\gamma,\delta$. Second,
the $y$-contracted components of $\superI_{iiij}$ and $\superI_{iiii}$
vanish identically (as stated above~\eqref{eq:y-contractions}). We
verified both families of relations directly on
the evaluated components~\eqref{eq:superComponent}.
Due to the permutation symmetry~\eqref{eq:IyPermSymm}, the invariant
components can be labeled by degree-four monomials
\begin{equation}\label{eq:componentMonomials}
\superI_{ijkl}^{\alpha\beta\gamma\delta}
\quad\leftrightarrow \quad
z_i^\alpha z_j^\beta z_k^\gamma z_l^\delta
\end{equation}
in $2n$ commuting variables $z_i^\alpha$.
Linear combinations of components are then represented by
homogeneous degree-four polynomials, and this representation trivializes
the permutation symmetries~\eqref{eq:IyPermSymm}. The number of different monomials
(and therefore components) is $\binom{2n+3}{4}$, which is the first
row in \tabref{tab:fixedX}. To mod out the Ward identities, we define
four linear forms
\begin{equation}
\xi^A = \sum_{i=1}^n x_{i,\alpha}^A z_i^\alpha
\,,\qquad
A=1,\dots,4
\,.
\end{equation}
The Ward identities~\eqref{eq:WardContracted} then map to
$\xi^A m$, where $m$ is any degree-three monomial. Imposing the Ward
identities amounts to setting all $\xi^A m$ in the polynomial
ring to zero. This is most easily achieved by changing variables such
that the $\xi^A$ are four of the new variables (this works since the
$2n\times4$ matrix $x_{i,\alpha}^A$ has rank $4$, so the four $\xi^A$
are linearly independent), and subsequently setting all four
$\xi^A=0$. The number of independent components after imposing Ward
identities thus equals the number
of degree-four monomials in $2n-4$ variables, which is
$\binom{2n-1}{4}$. Next, we must subtract the components of
$\superI_{iiii}$ and $\superI_{iiij}$, which all vanish. At fixed $i$,
the components of $\superI_{iiii}$ map to degree-four monomials in $2$
variables, of which there are $5$. The components of $\superI_{iiij}$
with $j\neq i$ map to degree-three monomials in $2$ variables
$z_i^\alpha$ (of
which there are four) times a linear factor of any one of $2n-6$
variables. Hence the vanishing of $\superI_{iiii}$ and
$\superI_{iiij}$ reduces the space by in total $n(4(2n-6)+5)=n(8n-19)$
dimensions. The space that remains is
\begin{equation}
Q_n=\mathbb{C}[z]_4\,\big/\,\operatorname{span}\set{\xi^Am,\;z_i^\alpha z_i^\beta z_i^\gamma z_k^\delta}
\,,
\label{eq:Qndef}
\end{equation}
where $\mathbb{C}[z]_4$ denotes the homogeneous degree-four
polynomials in the~$z_i^\alpha$, $m$ runs over all degree-three
monomials, and all indices take all values. The elements of~$Q_n$
represent linear combinations of components modulo the two families
of relations. Since these are relations among the components, $U_x$
must be a quotient of~$Q_n$.
Assuming the relations are independent and there are no further ones,
the above counting gives
\begin{equation}
\dim U_x = \binom{2n-1}{4} - n(8n-19)
\,.
\label{eq:dimUx}
\end{equation}
This matches all entries in the third row of
\tabref{tab:fixedX} exactly. We can thus be fairly confident that it
is correct for all~$n$. Two things could break the argument above:
\begin{enumerate}
\renewcommand{\labelenumi}{\textbf{(\Alph{enumi})}}%
\renewcommand{\theenumi}{\textbf{\Alph{enumi}}}%
\item\label{it:relationsDependent}
The relations (Ward identities and the vanishing of all
$\superI_{iiii}$ and $\superI_{iiij}$ components) might not all be
independent. This would increase $\dim U_x$.
\item\label{it:moreRelations}
There could be more relations among the components. This would
decrease $\dim U_x$ and make $U_x$ a proper quotient of $Q_n$.
\end{enumerate}
The explicit results up to
$n=11$ indicate that neither (\ref{it:relationsDependent}) nor
(\ref{it:moreRelations}) happens.

In fact, we can rule out both (\ref{it:relationsDependent}) and
(\ref{it:moreRelations}) for all
$n\geq5$, so that~\eqref{eq:dimUx} holds at all loop orders, and
moreover prove that the map
$u\mapsto\brk{\mathcal{P}_S(u)}_S$ on $U_x$ is injective for all $n\geq8$.

\begin{figure}[t]
    \centering
    $\displaystyle\underbrace{\mathbb{C}[z]_4}_{\textstyle\binom{2n+3}{4}}
    \quad\xrightarrow{\text{\footnotesize$\begin{array}{@{}c@{}}\text{Ward relations}\\ \xi^A m=0\end{array}$}}\quad
    \underbrace{\mathbb{C}[\bar z]_4}_{\textstyle\binom{2n-1}{4}}
    \quad\xrightarrow{\text{\footnotesize$\begin{array}{@{}c@{}}\text{quotient by vanishing}\\
\superI_{iiii}\text{ and }\superI_{iiij}\end{array}$}}\quad
    \underbrace{Q_n}_{\mathclap{\textstyle\binom{2n-1}{4}-n(8n-19)}}
    \quad\xtwoheadrightarrow{\mspace{50mu}}\quad U_x$%
    \caption{Counting the independent components at generic fixed $x$.
    The Ward identities leave degree-four polynomials in $2n-4$ variables,
    denoted by $\bar z$. The following argument establishes that no
    further relations occur, so $Q_n\cong U_x$.}
    \label{fig:countingComponents}
\end{figure}

\paragraph{Outline of the Injectivity Proof.}

Our proof of these statements
is rather technical,
hence we defer the details to \appref{sec:injectivityProof} and only
present an overview here.
The argument proceeds in four steps. First,
we collect all components $\superI_{ijkl}^{\alpha\beta\gamma\delta}$
in a generating polynomial $\Gamma(t)$ in
$2n$ auxiliary variables $t_{i\alpha}$, which evaluates to a single
determinant of the type~\eqref{eq:superComponent}. Linear relations
among the components then correspond to differential operators in~$t$
that annihilate~$\Gamma(t)$. The space~$Q_n$~\eqref{eq:Qndef}
of components modulo the Ward identities
and the vanishing components is the dual of a space
$\mathcal{V}_n^{(4)}$ of polynomials in~$t$, which is characterized by
two simple properties: invariance under shifts that encode the Ward
identities, and degree at most two in the variables of each point.
Second, expanding in the variables of the last point yields an upper
bound on $\dim\mathcal{V}_n^{(4)}$ by induction in~$n$. The bound
coincides with~\eqref{eq:dimUx}, which excludes~(\ref{it:relationsDependent}).
Third, the same expansion, applied to the minors of the matrix that
defines $\Gamma(t)$ (and of its analogs with fewer columns), gives a
lower bound on the dimension of the span of all $\Gamma(t)$,
which also coincides with~\eqref{eq:dimUx} and therefore
excludes~(\ref{it:moreRelations}). Fourth, on the polynomials in
the $z_i^\alpha$ that label linear combinations of components, each projection
$\mathcal{P}_S$ acts by setting
the variables of all points outside~$S$ to zero. Injectivity then
follows by induction in~$n$, starting from a direct computation at
$n=8$, together with the property that $\mathcal{V}_n^{(4)}$
is spanned by polynomials that are each independent of the variables
of at least one point. We verify this property for $9\leq n\leq12$
and prove it for $n\geq13$.

\paragraph{Conclusion.}

We conclude that, within our ansatz, the integrand component
determines the full supercorrelator $G_{n}$ uniquely at all loops.
Terms with vanishing projection vanish identically,
and the relations found numerically among the projected terms hold for
the superfunctions. Each of
the solutions of \secref{sec:five-point-bootstrap}
therefore has a unique uplift
to the full $(5+\ell)$-point supercorrelator. For $\ell>3$,
where we do not know the integrands yet, the above arguments show
that $\mathcal{P}$ is still injective on every permutation-symmetric
linear combination of superinvariants with $y$-independent
coefficients. Once the integrand components are known at these loop
orders, they therefore determine the respective full
supercorrelators uniquely as well.

\section{Conclusions}
\label{sec:conclusions}

In this work we have constructed and analyzed the complete set of
next-to-maximally nilpotent superconformal tensor invariants relevant
for five-point correlators of arbitrary-charge half-BPS operators.
We have given explicit expressions for their projections to the
five-point integrand and determined the admissible tensor
coefficients that can multiply them. Together, these provide a systematic ansatz for the Born-level
supercorrelators whose projections give the five-point integrands, for
arbitrary charges and at arbitrary loop order.

For the lowest-charge operators, corresponding to the stress-tensor
multiplet, we have applied this construction at one, two and three
loops. At each loop order, imposing the full $\grp{S}_{5+\ell}$ permutation
symmetry together with a simple OPE condition leaves a unique solution
within our ansatz, up to overall normalization. The bootstrap
determines both parity sectors simultaneously and yields complete
expressions for the parity-odd parts at two and three loops.
We fix the normalization by comparison with known parity-even
results and verify the resulting expressions against scattering
amplitudes in null-polygon limits.
Although the bootstrap constrains only the projection to the
five-point integrand, and this projection does not have a unique lift
to a next-to-maximally nilpotent invariant, we show that in combination with the $\grp{S}_{5+\ell}$
symmetry, the integrand component does in fact determine the full supercorrelator uniquely at all loop orders
(\secref{sec:projectionInjective}).
Our solutions therefore constitute
the complete six-, seven- and eight-point supercorrelators and not
only their five-point integrand components.

These results demonstrate the strength of the OPE constraint when
combined with manifest superconformal symmetry and crossing symmetry.
Despite the rapid growth of the ansatz, the same condition singles
out a unique solution through three loops. The three-loop result
also reveals a new feature of the invariant structure: whereas the
one- and two-loop correlators can be expressed using only short
invariants, at three loops invariants containing long tensor
structures $x_{i,abc,j}$ are indispensable. Thus the additional
structures appearing in the general construction are required
already for the lowest-charge correlator.

Neither the construction of superinvariants nor any other step in our
bootstrap makes reference to the number of colors~$\Nc$. The
uniqueness of our result to three loops shows that the five-point supercorrelator has no non-planar
part up to this loop order (at most the overall normalization can depend on~$\Nc$).
This was already observed in~\cite{Bargheer:2022sfd} for the parity-even part of the
$\twentyprime$ integrand.
At four points, non-planar corrections first appear at four
loops~\cite{Eden:2012tu,Fleury:2019ydf}, and one may expect the same at
five points. Since the $1/\Nc^2$ part then
satisfies the same constraints as the planar part, the four-loop
solution must have at least two free parameters (including the
normalization). At four points, permutation symmetry and the analysis
of logarithmic divergences left four free constants in the non-planar
part at four loops~\cite{Eden:2012tu}, which were later fixed by an
auxiliary twistor-space computation~\cite{Fleury:2019ydf}.%
\footnote{The non-planar four-point integrand at five loops was
obtained in the same way~\cite{Bargheer:2025hvd}.}
The non-planar part at five points will likely also require such
additional input.

In light of the above, it would be interesting to see
to what extent permutation symmetry and the OPE
condition determine the stress-tensor correlator
beyond three loops, and in particular whether they still fix it up to
the expected non-planar freedom.
At four loops, corresponding to nine points, we estimate about
$5\cdot10^8$ seed terms, and the present algorithm will not be able to
handle that.
Further progress may require
incorporating the OPE condition directly into the construction of the
ansatz,
identifying graphical rules analogous to those for the
four-point integrand~\cite{Bourjaily:2016evz,He:2024cej,Bourjaily:2025iad},
gathering more structural constraints
from the match with amplitudes in null polygon limits, or looking for
small-integer solutions by admitting all ansatz terms instead of a
minimal basis.
On the positive side, should a four-loop integrand be found, the argument of
\secref{sec:projectionInjective} tells us that  this would  determine
the full nine-point supercorrelator uniquely,
including all~$\Nc$ dependence,
and similarly at any higher loop order.

Another natural next step is to apply this framework to five-point
correlators of higher-charge half-BPS operators. Although our
construction accommodates arbitrary charges, one might expect that the reduced permutation
symmetry will make the bootstrap less powerful when the charges are unequal.
It would be interesting to determine to what extent the OPE condition
constrains these correlators and whether their dependence on the
charges can be related to the lowest-charge result, as happens at
four points,
where the OPE determines the planar
higher-charge correlators from the lowest-charge one through five
loops~\cite{Chicherin:2015edu,Chicherin:2018avq}, a fact later traced
to a hidden ten-dimensional symmetry~\cite{Caron-Huot:2021usw}.
In particular, the invariants constructed here provide a framework
for investigating the indications of ten-dimensional structure
already observed at five
points~\cite{Caron-Huot:2023wdh,Bargheer:2025uai}.
Identifying preferred combinations of invariants that organize the
correlator may help make this structure manifest.
The null-polygon limits of \secref{sec:amplitude_limits}
suggest one source of such combinations. In these limits, the
correlator reduces to products of amplitudes. The amplitudes are built
from a distinguished subset of superinvariants, the dual conformal
($\bar{Q}$-invariant) ones, which greatly simplify the
bootstrap~\cite{Chicherin:2015bza}. Combinations of our invariants that
reduce to these dual conformal invariants may thus be natural building
blocks of the correlator. Perhaps something similar happens in the
ten-dimensional null-polygon limit~\cite{Bargheer:2025ybg}.
At strong coupling, the five-point supergravity correlators
of all Kaluza--Klein modes can be written in Mellin space in terms of
superconformal invariants whose only $\mathbold{y}$-contractions are
the four-index contraction~\eqref{eq:contracted_c_indices} or a pair
of the shortest tensors~$y_{i,m,j}$~\eqref{eq:singleytens}, for all
charges at once~\cite{Fernandes:2025eqe}. It would be interesting to
see whether the weak-coupling correlators of higher charges can be
organized in a similar way.
The variables of the correlahedron~\cite{Eden:2017fow}, in
which the Grassmann variables are bosonized and nilpotent
superconformal invariants become bosonic determinants (or, in a dual
language, simple products), could be particularly useful for
simplifying the algebraic relations among our invariants, such as the
Schouten and Gram identities and the numerical relations found in
Step~4. See also the recent work on the correlahedron and positive
geometries for four-point correlators~\cite{He:2024xed,He:2025rza}.

In this work, we have focused on the integrands of five-point
correlators, or equivalently on the
next-to-maximally nilpotent Born-level
supercorrelators. Integrating over the positions of the $\ell$
Lagrangian insertions yields the $\ell$-loop correction to the
five-point correlator. Since the tensorial
invariants~\eqref{eq:integrandProjection} depend only on the five
external points, the integration acts only on their coefficients. The
integrated correlator is therefore again a sum of the same invariants,
now contracted with integrated tensor functions of $x_1,\dots,x_5$. At
four points, the same argument reproduces the known factorization of
the coupling-dependent part into the invariant~$R$ and a conformally
invariant function of~$x$ only~\cite{Eden:2000bk}. It would be very
interesting to study the systematics of the expansion of the
integrated correlator in these invariants and its interplay with the
expansion of the integrands.

Finally, many of the methods developed here extend to superinvariants
of lower nilpotency, which govern the integrands of six-point and
higher-point correlators. Understanding these cases is essential for a
complete picture of the analytic structure of half-BPS correlators,
and the framework of this work provides a solid foundation for such
investigations.

\subsection*{Acknowledgments}

We thank Burkhard Eden and Carlo Meneghelli for interesting
discussions on various related work.
P.\,H. would like to thank the Erwin Schr\"odinger International
Institute for Mathematics and Physics (ESI), University of Vienna
(Austria), for the opportunity to participate in the Thematic Programme
``Amplitudes and Algebraic Geometry'' in 2026 where part of this work
was carried out and for the support given.
The work of T.\,B. and T.\,S. was funded by the Deutsche
Forschungsgemeinschaft (DFG, German Research Foundation) under Grant
No.~460391856, and supported by the Collaborative Research Center SFB~1624
``Higher Structures, Moduli Spaces and Integrability'' -- 506632645.
T.\,B., G.\,D. and T.\,S. acknowledge support from DESY (Hamburg, Germany),
a member of the Helmholtz Association HGF, and from the Deutsche
Forschungsgemeinschaft (DFG, German Research Foundation) under
Germany's Excellence Strategy -- EXC 2121 ``Quantum Universe'' --
390833306. T.\,S. is supported by a doctoral scholarship
(Promotionsstipendium) of the Cusanuswerk.
This research was supported in part through the Maxwell computational
resources operated at Deutsches Elektronen-Synchrotron DESY, Hamburg,
Germany.

We used the Anthropic Claude Opus 5.5 LLM to produce the C++ implementation
of our bootstrap code, for assistance with the analysis and writing of
\secref{sec:threeLoops}, \secref{sec:amplitude_limits},
\secref{sec:projectionInjective}, \appref{app:smallCoefficients}, and \appref{sec:injectivityProof}, and for a
minor review of various smaller points throughout the draft. All other
parts of this work were created without LLM assistance.

\appendix

\section{Conventions and Algebra}
\label{app:notation}

In this paper, the different realizations of a spacetime point are
distinguished by their indices. We denote four-dimensional Minkowski
coordinates by $x^\mu$, their Lorentz bispinor representation by
$x_{\alpha\dot\alpha}$, the corresponding six-dimensional embedding-space
vector by $x^I$, and its antisymmetric $\grp{SU}(4)$ representation by
$x^{AB}$. Thus the same symbol $x$ is used throughout, while the index
structure specifies the respective realization.

\paragraph{Symmetrization.}

Throughout the paper, square brackets around a set of indices or point
labels denote their antisymmetrization with unit weight,
\begin{equation}
x_{[m_1}\dots x_{m_n]}
\equiv
\frac{1}{n!}
\sum_{\sigma\in\grp{S}_n}
\mathinner{\sgn(\sigma)}
x_{m_{\sigma(1)}}
\cdots
x_{m_{\sigma(n)}}
\,.
\label{eq:antisymmetrization}
\end{equation}
We also use the notation $\mathord{}+(\grp{G}\text{ perms})$ for
summation over point permutations, defined as
\begin{equation}
f+(\grp{G}\text{ perms})
\equiv
\sum_{\sigma\in\grp{G}}\sigma(f)
\,,
\label{eq:permsSum}
\end{equation}
where $\grp{G}$ is a permutation group, and $\sigma(f)$ is obtained from~$f$ by replacing every point
label~$i$ by~$\sigma(i)$. If $\grp{H}\subset\grp{G}$ is the
subgroup of all permutations that leave~$f$ invariant, each distinct image of~$f$ thus appears
$|\grp{H}|$ times in the sum. If $\grp{G}$ is a product group, the
factors act on consecutive sets of labels, in the order of the factors.
For example, the three factors of
$\grp{S}_2\times\grp{S}_3\times\grp{S}_2$ act on $\set{1,2}$,
$\set{3,4,5}$ and $\set{6,7}$. We denote by $\grp{D}_5$ the dihedral
group of order~$10$ of the pentagon with corners $1,\dots,5$.

\paragraph{Twistor Variables.}

Here and everywhere in the paper, we work with complexified Minkowski
space, $\Reals^{3,1}\to\Complex^4$. Spacetime and
internal space coordinates are then on the same footing, and can therefore be
treated in parallel:
\begin{equation}
x_{\alpha\dot\alpha}=\ii \tau_{\alpha\dot\alpha}^\mu x_\mu
\,,\qquad
y_{a\dot{a}}=\ii \tau_{a\dot{a}}^\mu y_\mu
\,,
\label{eq:bispinors}
\end{equation}
where $\alpha,\dot\alpha,a,\dot{a}$ are Weyl spinor indices, and
$\tau^\mu_{\alpha\dot\alpha}=\tau^\mu_{a\dot{a}}$ are the Pauli
matrices, with $\tau^0=\mathbf{1}_{2\times2}$.
The complex conjugate matrices $\bar\tau_\mu^{\alpha\dot\alpha} = (\tau^\mu_{\alpha\dot\alpha})^*$ appearing in the inverse transformation are normalized such that
\begin{equation}
\half
\bar\tau_\mu^{\alpha\dot\alpha}
\tau^\nu_{\alpha\dot\alpha}
=
\delta_\mu{}^\nu
\,.
\end{equation}
Hence the inverse relations are
\begin{equation}
\label{eqn:InverseTwistors}
x_\mu
=
-\sfrac{\ii}{2}
\bar\tau_\mu^{\alpha\dot\alpha}
x_{\alpha\dot\alpha}
\,,
\qquad
y_\mu
=
-\sfrac{\ii}{2}
\bar\tau_\mu^{a\dot a}
y_{a\dot a}
\,.
\end{equation}
The bar indicates that the upper indices of
$\bar\tau_\mu^{\alpha\dot\alpha}$ are not raised with~$\eps$. The two differ by a sign,
$\bar\tau_\mu^{\alpha\dot\alpha}=-\eta_{\mu\nu}\eps^{\alpha\beta}\eps^{\dot\alpha\dot\beta}\tau^\nu_{\beta\dot\beta}$.
The bispinors $x_{\alpha\dot\alpha}$ (and equivalently $y_{a\dot a}$)
are identified with points in the Grassmannian $\grp{Gr}(2,4)$ (the
space of two-planes in four dimensions) as follows: Points in
$\grp{Gr}(2,4)$ are specified by two four-vectors $x_\alpha{}^A$, with a
$\grp{GL}(2)$ gauge freedom acting on the Greek index. Writing the two
vectors $x_\alpha{}^A$ as a $2\times4$ matrix, the $\grp{GL}(2)$
acts by matrix multiplication from the left, and thus
$\grp{Gr}(2,4)=\grp{GL}(2)\backslash\grp{M}(2,4)$, where $\grp{M}(2,4)$ is the
space of $2\times4$ matrices. We can fix the $\grp{GL}(2)$ gauge by
setting the left $2\times2$ submatrix of $x_\alpha{}^A$ to the
identity matrix. The one-to-one map between Minkowski space and
$\grp{Gr}(2,4)$ is then defined via the identification
\begin{equation}
\brk[s]{x_\alpha{}^A}=(\delta_\alpha{}^\beta\;x_{\alpha\dot\alpha})
\,,\qquad
\brk[s]{y_a{}^A}=(\delta_a{}^b\;y_{a\dot{a}})
\,.
\label{eq:xPlaneGauge}
\end{equation}
Here, $x_{\alpha\dot\alpha}$ and $y_{a\dot a}$ are the
bispinors~\eqref{eq:bispinors}, and the twistor index splits as
$t^A=(t^\alpha,t_{\dot\alpha})$.
Likewise, $t^A=(t^a,t_{\dot a})$ for the internal twistors.
Dual twistors split as $s_A=(s_\alpha,s^{\dot\alpha})$, such that
$t^As_A=t^\alpha s_\alpha+t_{\dot\alpha}s^{\dot\alpha}$.
We can form the antisymmetric $\alg{sl}(2)$-invariant combinations
\begin{equation}
x^{AB}=x_\alpha{}^A\eps^{\alpha\beta}x_\beta{}^B
\,,\qquad
y^{AB}=y_a{}^A\eps^{ab}y_b{}^B
\,,
\label{eq:twistorpoints}
\end{equation}
where we normalize the $\alg{sl}(2)$ epsilon symbol as
\begin{equation}
\eps_{12}=1
\,,\qquad
\eps^{12}=1
\,,\qquad
\eps_{\alpha\beta}\eps^{\beta\gamma}=-\delta_\alpha^\gamma
\,,\qquad
\eps_{ab}\eps^{bc}=-\delta_a^c
\,.
\end{equation}
The twistors $x_\alpha{}^A$ and $y_a{}^A$ are the ones used in
\secref{sec:invariants}. We raise their $\alg{sl}(2)$ indices with~$\eps$,
$x^{\alpha A}=\eps^{\alpha\beta}x_\beta^A$, with the inverse
$x_\alpha^A=x^{\beta A}\eps_{\beta\alpha}$, and likewise for~$y$.
Then also $x^{AB}=x^{\alpha A}\eps_{\alpha\beta}x^{\beta B}$ and
$y^{AB}=y^{aA}\eps_{ab}y^{bB}$.
The remaining generator of $\alg{gl}(2)/\alg{sl}(2)$ is a rescaling of
$x_\alpha{}^A$, which hence must leave $x_{\alpha\dot\alpha}$
invariant. Moreover, the $x^{AB}$ (and equally $y^{AB}$) satisfy the identity
\begin{align}
0&=x^{AB}x^{CD}\eps_{ABCD}
=x^{\alpha A}x^{\beta B}x^{\gamma C}x^{\delta D}
\eps_{ABCD}\eps_{\alpha\beta}\eps_{\gamma\delta}
\label{eq:xABepsId}
\,,\\
0&=y^{AB}y^{CD}\eps_{ABCD}
=y^{a A}y^{b B}y^{c C}y^{d D}
\eps_{ABCD}\eps_{ab}\eps_{cd}
\,,
\end{align}
with the $\grp{SU}(4)$ epsilon tensor
\begin{align}
\eps_{1234}=\eps^{1234}=1
\,.
\label{eq:eps4norm}
\end{align}
Hence Minkowski
points $x_{\alpha\dot\alpha}$ are identified with antisymmetric
$x^{AB}$ that are only defined up to rescalings $x^{AB}\sim tx^{AB}$,
$t\in\Reals$, and that satisfy~\eqref{eq:xABepsId}.
General antisymmetric coordinates $x^{AB}$ transform in the $\rep{6}$ of
$\alg{sl}(4)$, which is the fundamental representation of $\alg{so}(6)$.

\paragraph{The Six-Dimensional Representation in $\alg{so}(6,\mathbb C)$ and $\alg{sl}(4,\mathbb C)$ Notation.}

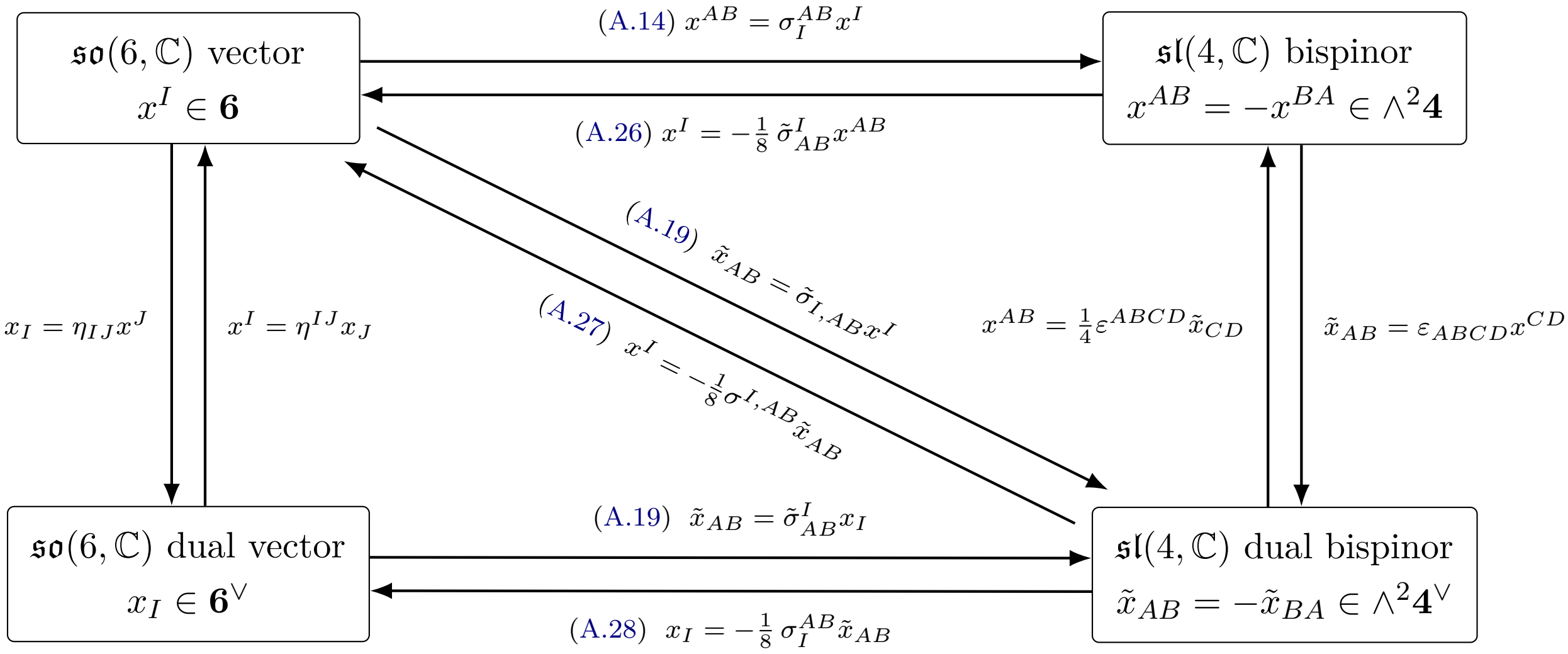
\begin{figure}
    \centering
    \begin{tikzpicture}[
        >=Latex,
        font=\small,
        node distance=38mm and 78mm,
        every node/.style={align=center},
        state/.style={
            draw,
            rounded corners=2pt,
            inner sep=7pt,
            minimum width=36mm,
            minimum height=12mm
        },
        lab/.style={
            fill=white,
            inner sep=2pt,
            font=\scriptsize
        }
    ]

    \node[state] (xI)
        {$
    \alg{so}(6,\mathbb C)$ vector\\[1mm]
         $x^I\in\mathbf 6$};

    \node[state, below=of xI] (xId)
        {$
    \alg{so}(6,\mathbb C)$ dual vector\\[1mm]
         $x_I\in\mathbf 6^\vee$};

    \node[state, right=of xI] (xAB)
        {$\alg{sl}(4,\mathbb C)$ bispinor\\[1mm]
         $x^{AB}=-x^{BA}\in\wedge^2\mathbf 4$};

    \node[state, below=of xAB] (xtAB)
        {$\alg{sl}(4,\mathbb C)$ dual bispinor\\[1mm]
         $\tilde x_{AB}=-\tilde x_{BA}
         \in\wedge^2\mathbf 4^\vee$};

    \draw[->, thick]
        ([yshift=5pt]xI.east) --
        node[lab, above=1.5mm]
        {\eqref{eq:xSigmaChiral}\;$x^{AB}
        =\sigma_I^{AB}x^I$}
        ([yshift=5pt]xAB.west);

    \draw[->, thick]
        ([yshift=-5pt]xAB.west) --
        node[lab, below=1.5mm]
        {\eqref{eq:xISigmaAntiChiralRaised}\;$x^I
        =-\sfrac{1}{8}\,
        \tilde\sigma^{I}_{AB}x^{AB}$}
        ([yshift=-5pt]xI.east);

\draw[->, thick]
    ([xshift=-5pt]xI.south) --
    node[lab, left=1.5mm]
    {$x_I=\eta_{IJ}x^J$}
    ([xshift=-5pt]xId.north);

\draw[->, thick]
    ([xshift=5pt]xId.north) --
    node[lab, right=1.5mm]
    {$x^I=\eta^{IJ}x_J$}
    ([xshift=5pt]xI.south);

\draw[->, thick]
    ([xshift=5pt]xAB.south) --
    node[lab, right=1.5mm]
    {$\tilde x_{AB}
      =\eps_{ABCD}x^{CD}$}
    ([xshift=5pt]xtAB.north);

\draw[->, thick]
    ([xshift=-5pt]xtAB.north) --
    node[lab, left=1.5mm]
    {$x^{AB}
      =\sfrac{1}{4}\eps^{ABCD}\tilde x_{CD}$}
    ([xshift=-5pt]xAB.south);

    \draw[->, thick]
        ([yshift=5pt]xId.east) --
        node[lab, above=1.5mm]
        {\eqref{eq:xSigmaAntiChiral}\;
        $\tilde x_{AB}
        =\tilde\sigma^{I}_{AB}x_I$}
        ([yshift=5pt]xtAB.west);

    \draw[->, thick]
        ([yshift=-5pt]xtAB.west) --
        node[lab, below=1.5mm]
        {\eqref{eq:xISigmaChiral}\;
        $x_I=-\sfrac{1}{8}\,
        \sigma_I^{AB}\tilde x_{AB}$}
        ([yshift=-5pt]xId.east);

    \draw[->, thick]
        ([xshift=5pt,yshift=5pt]xI.south east) --
        node[lab, sloped, above=1.5mm, pos=0.5]
        {\eqref{eq:xSigmaAntiChiral}\;
        $\tilde x_{AB}
        =\tilde\sigma_{I,AB}x^I$}
        ([xshift=5pt,yshift=5pt]xtAB.north west);

    \draw[->, thick]
        ([xshift=-5pt,yshift=-5pt]xtAB.north west) --
        node[lab, sloped, below=1.5mm, pos=0.5]
        {\eqref{eq:xISigmaChiralRaised}\;
        $x^I
        =-\sfrac{1}{8}\sigma^{I,AB}\tilde x_{AB}$}
        ([xshift=-5pt,yshift=-5pt]xI.south east);

    \end{tikzpicture}

    \caption{
        Equivalent realizations of the six-dimensional representation.
        The spinor matrices (intertwiners) $\sigma_I^{AB}$ identify $\alg{so}(6,\mathbb C)$ vectors
        $x^I$ with antisymmetric $\alg{sl}(4,\mathbb C)$ bispinors $x^{AB}$.
        The dual intertwiner $\tilde\sigma_{I,AB}
        =\eps_{ABCD}\sigma_I^{CD}$
        identifies $x_I$ with $\tilde x_{AB}$.
        The vertical arrows are the $\alg{so}(6,\mathbb C)$ metric duality and the
        $\alg{sl}(4,\mathbb C)$ epsilon duality, respectively.
    }
    \label{fig:so6-su4-intertwiners}
\end{figure}

The Lie-algebra isomorphism
\begin{equation}
    \alg{so}(6,\mathbb C)
    \simeq \alg{sl}(4,\mathbb C)
\end{equation}
allows one to describe the six-dimensional vector
representation of $\mathfrak{so}(6,\mathbb C)$
equivalently as the antisymmetric rank-two
representation of $\mathfrak{sl}(4,\mathbb C)$,
\begin{equation}
    \mathbf{6}\simeq\wedge^2\mathbf{4}\,.
\end{equation}
Accordingly, a six-dimensional vector may be represented either by
$x^I$, with $I=1,\ldots,6$, or equivalently by an antisymmetric bispinor
$x^{AB}=-x^{BA}$, with $A,B=1,\ldots,4$.
The two descriptions are related by the six-dimensional spinor matrices (intertwiners)
$\sigma_I^{AB}$ via~
\begin{equation}
x^{AB}=\sigma^{AB}_Ix^I
\,,\qquad
y^{AB}=\sigma^{AB}_Iy^I
\,.
\label{eq:xSigmaChiral}
\end{equation}
There are two different notions of dualization:
On the $\alg{so}(6,\mathbb C)$ side, vector indices are raised and lowered with the
$\alg{so}(6,\mathbb C)$ metric $\eta_{IJ}$
\begin{align}
x_I
=
\eta_{IJ}\,x^J\,,
\qquad
x^I
=
\eta^{IJ}\,x_J\,,
\qquad
\eta_{IK}\, \eta^{KJ}=\delta_I{}^{J}\,.
\end{align}
On the $\alg{sl}(4,\mathbb C)$ side, the invariant epsilon tensor maps the
antisymmetric representation with upper indices to the dual
representation with lower indices.
We use the following convention:%
\footnote{This differs from the standard convention of dressing the dual map and its
inverse with the same factor~$1/2$. It leads to asymmetric
factors in the intertwining maps and their inverses.}
\begin{align}
\tilde{x}_{i,AB}=\eps_{ABCD}x_i^{CD}
\,,\qquad
x_i^{AB}=\sfrac{1}{4}\eps^{ABCD}\tilde{x}_{i,CD}
\,,
\label{eq:xEpsilonDual}
\end{align}
which is consistent due to the identity
\begin{equation}
\eps_{ABCD}\eps^{CDEF}=2(\delta_A^E\delta_B^F-\delta_A^F\delta_B^E)
\,,
\end{equation}
that follows from~\eqref{eq:eps4norm}.
The relations between the various realizations are shown in
\figref{fig:so6-su4-intertwiners}.

The spinor matrices $\sigma_I^{AB}$ appearing in
\eqref{eq:xSigmaChiral} will be referred to as
\emph{chiral spinor matrices (intertwiners)}.
The corresponding intertwiners with lower $\alg{sl}(4,\mathbb C)$ indices are obtained by epsilon dualization,
\begin{align}
\tilde{\sigma}_{I,AB}
&=
\varepsilon_{ABCD}\sigma_I^{CD}
\,,
\label{eq:sigmaAntiChiral}
\end{align}
and are referred to as the
\emph{anti-chiral spinor matrices (intertwiners)}.
From~\eqref{eq:xSigmaChiral}, \eqref{eq:xEpsilonDual},
and~\eqref{eq:sigmaAntiChiral}, we infer
\begin{align}
\label{eq:xSigmaAntiChiral}
\tilde{x}_{i,AB}
&=
\tilde{\sigma}_{I,AB}x_i^I
=
\tilde{\sigma}^{I}{}_{AB}x_{i,I}
\,.
\end{align}
We use the following $4 \times 4$  realization of the chiral intertwiners:
\begin{alignat}{3}
\sigma_1&=\tau_1\otimes\tau_2
\,,&\qquad
\sigma_2&=\tau_2\otimes\tau_3
\,,&\qquad
\sigma_3&=-\tau_2\otimes\tau_0
\,,\nn\\
\sigma_4&=-\tau_2\otimes\tau_1
\,,&\qquad
\sigma_5&=-\tau_3\otimes\tau_2
\,,&\qquad
\sigma_6&=\tau_0\otimes\tau_2
\,,
\label{eq:sigmarealization}
\end{alignat}
where $\tau_i$ are the $2\times2$ Pauli matrices. This choice implies
\begin{equation}
\sigma^{AB}_I \sigma^{CD}_J \eps_{ABCD}
= -8 \eta_{IJ}
\,, \qquad \text{with} \qquad
\eta_{IJ} \equiv \diag \brk{-1,+1,-1,+1,-1,+1}
\,.
\label{eq:6dMetric}
\end{equation}
Raising the six-dimensional vector index with this metric defines the \emph{raised chiral} and \emph{raised anti-chiral intertwiners}
\begin{equation}
\sigma^{I,AB}
= \eta^{IJ}\sigma_J^{AB}
\,, \qquad
\tilde{\sigma}^{I}_{AB}
= \eta^{IJ}\tilde{\sigma}_{J,AB}
\,.
\label{eq:sigmaRaised}
\end{equation}
We can rewrite \eqref{eq:6dMetric} as
\begin{align}
\eta_{IJ}
=
-\frac{1}{8}
\sigma_I^{AB}\tilde{\sigma}_{J,AB}\,,
\end{align}
and compute the following normalizations:
\begin{equation}
\sigma_I^{AB}
\eta^{IJ}
\sigma_J^{CD}=-2\eps^{ABCD}
\,,\qquad
\tilde{\sigma}_{I,AB}
\eta^{IJ}
\tilde{\sigma}_{J,CD}=-8\eps_{ABCD}
 \,,
\end{equation}
and the matrix identity
\begin{align}
  \tilde{\sigma}^{I}{}_{AB}\sigma_J^{AB}=-8\delta_J{}^I\,.
\end{align}
Thus we obtain the inverse maps, \ie the backward arrows in \figref{fig:so6-su4-intertwiners}:
\begin{align}
  \label{eq:xISigmaAntiChiralRaised}
x^I
&=
-\sfrac{1}{8}\,
\tilde{\sigma}^{I}{}_{AB}\,x^{AB},
\\
\label{eq:xISigmaChiralRaised}
x^I
&=
-\sfrac{1}{8}\,
\sigma^{I,AB}\,\tilde{x}_{AB},
\\
\label{eq:xISigmaChiral}
x_I
&=
-\sfrac{1}{8}\,
\sigma_I^{AB}\,\tilde{x}_{AB}.
\end{align}
Because of the isomorphism~\eqref{eq:xSigmaChiral}, not only the $x^{AB}$ but also the $x^I$ are defined up to rescalings, $x^I \sim t x^I$, $t\in\Reals$, and the identity~\eqref{eq:xABepsId} translates to
\begin{equation}
\label{eq:NullRay}
x_Ix^I=0
\,,\qquad
y_Iy^I=0
\,,
\end{equation}
which means that Minkowski points $x^\mu\in\Complex^4$ are identified one-to-one with null rays in embedding space
$x^I\in\Complex^6$ (or equivalently points on the null cone inside
$\mathbb{CP}^5$).
\paragraph{Square Distances.}

We define the coordinate difference in Minkowski vector and bispinor notation by
\begin{align}
x_{ij,\mu}
&\equiv
x_{i,\mu}-x_{j,\mu}
\,,
\qquad
x_{ij,\alpha\dot\alpha}
\equiv
x_{i,\alpha\dot\alpha}
-
x_{j,\alpha\dot\alpha}
=
\ii \tau^\mu_{\alpha\dot\alpha}x_{ij,\mu}
\,.
\label{eq:CoordDifferenceAsBispinor}
\end{align}
The Minkowski square distance
\begin{align}
x_{ij}^2
=
\eta_{\mu\nu}
x_{ij}^\mu
x_{ij}^\nu\,,
\qquad
\eta_{\mu\nu}
=
\operatorname{diag}(-1,+1,+1,+1)\,,
\label{eq:MinkowskiSquareDistance4d}
\end{align}
can be related to the bispinor representation via \eqref{eq:CoordDifferenceAsBispinor}:
\begin{align}
\label{eq:SpinorDetMinkowskiSquareDistance}
\det\!\left(x_{ij,\alpha\dot\alpha}\right)
&=
\half
\eps^{\alpha\beta}
\eps^{\dot\alpha\dot\beta}
x_{ij,\alpha\dot\alpha}
x_{ij,\beta\dot\beta}
\nn\\
&=
-\half
\eps^{\alpha\beta}
\eps^{\dot\alpha\dot\beta}
\tau^\mu_{\alpha\dot\alpha}
\tau^\nu_{\beta\dot\beta}
x_{ij,\mu}x_{ij,\nu}
\nn\\
&=
 \eta^{\mu\nu}
x_{ij,\mu}x_{ij,\nu}
= x_{ij}^2
\,,
\end{align}
where we used
\begin{align}
  - \half\eps^{\alpha \beta} \eps^{\dot \alpha \dot \beta}\tau^\mu_{\alpha \dot \alpha} \tau^\nu_{\beta \dot \beta}=  \eta^{\mu\nu}\,.
\end{align}

With \eqref{eq:6dMetric} consistently
\begin{equation}
x_{ij}^2
= -2 x_i^I \eta_{IJ} x_j^J
= x_{ij}^I \eta_{IJ} x_{ij}^J
\,, \qquad \text{where} \qquad
x_{ij}^I \equiv x_i^I-x_j^I
\,.
\label{eq:6dDistance}
\end{equation}
The scalar product in embedding space can be written in the antisymmetric $\alg{sl}(4,\mathbb C)$ notation using \eqref{eq:xISigmaAntiChiralRaised} and \eqref{eq:sigmaRaised}
\begin{align}
  x_i^I\eta_{IJ}x_j^J
=
\sfrac{1}{64}
\tilde{\sigma}^{I}{}_{AB}
\tilde{\sigma}_{I,CD}
x_i^{AB}x_j^{CD}
=
-\sfrac{1}{8}
\eps_{ABCD}
x_i^{AB}x_j^{CD}
\,.
\end{align}
With \eqref{eq:xEpsilonDual} this allows one to express the Minkowski distance in the antisymmetric $\alg{sl}(4,\mathbb C)$ notation as well:
\begin{align}
x_{ij}^2
\equiv
\eta_{\mu\nu}
x_{ij}^\mu
x_{ij}^\nu\,
=
-2x_i^I\eta_{IJ}x_j^J
=
\sfrac{1}{4}
\eps_{ABCD}
x_i^{AB}x_j^{CD}
=\sfrac{1}{4}x_i^{AB}\tilde{x}_{j,AB}
\,.
\label{eq:xij2}
\end{align}
In \ancfile{invPackage.wl} we implement the Minkowski distance using the antisymmetric $\alg{sl}(4,\mathbb C)$ notation
\begin{align}
  x_{ij}^2
=
\sfrac{1}{4}
x_i^{AB}\tilde{x}_{j,AB}\,,
\end{align}
but it may equivalently be computed in
four-dimensional \eqref{eq:MinkowskiSquareDistance4d}, six-dimensional \eqref{eq:6dDistance}, or bispinor notation \eqref{eq:SpinorDetMinkowskiSquareDistance}.

The coordinate difference and square distance can alternatively be
obtained as follows:
As we saw above, in the Grassmannian formalism a point is represented by a plane
$x_{i,\alpha}{}^A$.
Each such two-plane $x_\alpha{}^A$ in four dimensions defines an orthogonal
two-plane $x^\perp_{B\dot\beta}$ via
\begin{equation}
0=x.x^\perp
=x_\alpha{}^Ax^{\perp}_{A\dot \alpha}
\,,\qquad
0=y.y^\perp
=y_a{}^Ay^{\perp}_{A\dot a}
\,,
\end{equation}
where $\dot\alpha$ (and equally $\dot a$) is another $\alg{sl}(2)$
gauge freedom that is independent of the $\alg{sl}(2)$ acting on
$\alpha$ ($a$), \ie
$\alpha$ and $\dot\alpha$ transform in different $\alg{sl}(2)$'s.
Choosing the (compatible) gauges~\eqref{eq:xPlaneGauge} and
\begin{equation}
\brk[s]{x^\perp_{A\dot \beta}}=
\begin{pmatrix}
-x_{\alpha\dot\beta} \\
\delta^{\dot\alpha}{}_{\dot\beta}
\end{pmatrix}
\,,\qquad
\brk[s]{y^\perp_{A\dot b}}=
\begin{pmatrix}
-y_{a\dot b} \\
\delta^{\dot a}{}_{\dot b}
\end{pmatrix}
\,,
\end{equation}
the $\alg{sl}(4)$-invariant combination of two points $x_i$,
$x_j$ becomes the four-dimensional distance (as $2\times2$ matrices)
\begin{equation}
x_{i,\alpha}{}^Ax^\perp_{j,A\dot \alpha}
=x_{i,\alpha\dot \alpha}
-x_{j,\alpha\dot \alpha}
\equiv
x_{ij,\alpha\dot \alpha}
\,,\qquad
y_{i,a}{}^Ay^\perp_{j,A\dot a}
=y_{i,a\dot a}
-y_{j,a\dot a}
\equiv
y_{ij,a\dot a}
\,.
\end{equation}
Using \eqref{eq:SpinorDetMinkowskiSquareDistance},
the invariant distance can thus be written as
\begin{equation}
\label{eq:DetxijTwistor}
x_{ij}^2
=\det(x_{ij, \alpha \dot \alpha})
=\det (x_{i,\alpha}{}^Ax^\perp_{j,A\dot \alpha})
\,.
\end{equation}
%

\paragraph{Clifford Algebra.}

Together, $\sigma$ and
$\tilde{\sigma}$ satisfy
\begin{equation}
\sigma_{\{I}\tilde{\sigma}_{J\}}
=\tilde\sigma_{\{I}{\sigma}_{J\}}
=2\eta_{IJ}
\,,
\label{eq:sigmaCliff}
\end{equation}
that is
\begin{align}
\half\brk{
\sigma_{I}^{AB}\tilde{\sigma}_{J,BC}
+\sigma_{J}^{AB}\tilde{\sigma}_{I,BC}
}
=
\half\brk{
\tilde{\sigma}_{I,CB}\sigma_{J}^{BA}
+\tilde{\sigma}_{J,CB}\sigma_{I}^{BA}
}
&=2\eta_{IJ}\delta^A_C
\,.
\label{eq:sigmaClifford}
\end{align}
They combine into the Weyl form of a six-dimensional Dirac spinor
representation,
\begin{equation}
\Gamma_I=\frac{1}{\sqrt{2}}
\begin{pmatrix}
0 & \sigma_I \\
\tilde{\sigma}_I & 0
\end{pmatrix}
\,.
\end{equation}
That is, the $8\times8$ matrices $\Gamma_I$ satisfy the Clifford algebra
\begin{equation}
\acomm{\Gamma_I}{\Gamma_J}=2\eta_{IJ}
\,.
\label{eq:GammaClifford}
\end{equation}
%

\paragraph{Trace Relations.}

The Clifford algebra also determines the antisymmetrized traces
of products of the chiral and anti-chiral blocks. These identities
are used to reduce products of sigma matrices.
The simplest trace identity follows directly from the normalization
of the intertwiners. Using the antisymmetry of
$\tilde{\sigma}_{J,AB}$, we obtain
\begin{equation}
  \label{eq:trace2sigma}
\tr(\sigma_{I}\tilde\sigma_{J})
=
\sigma_{I}^{AB}\tilde\sigma_{J,BA}
=
\sigma_I^{AB}\eps_{BACD}\sigma_J^{CD}
=
8\eta_{IJ}
\,.
\end{equation}
Here the sign relative to
$\sigma_I^{AB}\tilde\sigma_{J,AB}=-8\eta_{IJ}$
arises from
$\tilde\sigma_{J,BA}=-\tilde\sigma_{J,AB}$.
Since the result is proportional to the symmetric metric
$\eta_{IJ}$, its antisymmetric part vanishes
\begin{equation}
\tr(\sigma_{[I}\tilde\sigma_{J]})=0
\,.
\end{equation}
By repeated use of the Clifford algebra, the four-sigma trace reduces
to products of metrics. Its complete antisymmetrization therefore also
vanishes:
\begin{equation}
\tr(\sigma_{[I}\tilde\sigma_J\sigma_K\tilde\sigma_{L]})=0
\,.
\label{eq:4sigmatrace}
\end{equation}
At six vector indices, however, the completely antisymmetric invariant
$\eps_{IJKLMN}$ is available. Hence
\begin{equation}
\tr(\sigma_{[I}\tilde\sigma_J\sigma_K\tilde\sigma_{L}\sigma_M\tilde\sigma_{N]})
=\eps_{IJKLMN}
\tr(\sigma_{1}\tilde\sigma_2\sigma_3\tilde\sigma_{4}\sigma_5\tilde\sigma_{6})
=32\,\eps_{IJKLMN}
\,.
\label{eq:6sigmatrace}
\end{equation}
The proportionality coefficient and sign are fixed by the chirality
matrix in the explicit Weyl representation
\begin{equation}
\Gamma\subrm{chir}=\Gamma_1\Gamma_2\Gamma_3\Gamma_4\Gamma_5\Gamma_6
\,.
\end{equation}
Substituting the Weyl-block representation of the Dirac matrices gives
\begin{equation}
\Gamma\subrm{chir}
= \frac{1}{8}
\begin{pmatrix}
\sigma_{1}\tilde\sigma_2\sigma_3\tilde\sigma_{4}\sigma_5\tilde\sigma_{6} & 0 \\
0 & \tilde\sigma_{1}\sigma_2\tilde\sigma_3\sigma_{4}\tilde\sigma_5\sigma_{6}
\end{pmatrix}
=
\begin{pmatrix}
\idmat_{4\times4} & 0 \\
0 & -\idmat_{4\times4}
\end{pmatrix}
\,.
\end{equation}

The consistency between the relations in this appendix and our package
\ancfile{invPackage.wl} is demonstrated in the ancillary \mathematica file
\ancfile{verify-relations.wl}.

\section{Symmetries of Tensors}
\label{app:symmetries}

Here we prove the antisymmetry of $x_{i,m,i}^{\alpha_j\alpha_k}$ in
$\alpha_j$ and $\alpha_k$ based on the antisymmetry in~$A$ and~$B$:
\begin{equation}\label{eq:antisymmetric_ximi}
  \begin{aligned}
  x_{i,m,i}^{\alpha_j\alpha_k}
&= -x_{i}^{\alpha_jA}
\tilde{x}_{m,AB}
x_{i}^{\alpha_kB}\\
&
=
x_{i}^{\alpha_jA}
\tilde{x}_{m,BA}
x_{i}^{\alpha_kB}
\overset{A\leftrightarrow B}{=} x_{i}^{\alpha_jB}
\tilde{x}_{m,AB}
x_{i}^{\alpha_kA}
\overset{\rightleftarrows}{=}x_{i}^{\alpha_kA}
\tilde{x}_{m,AB}
x_{i}^{\alpha_jB}\\
&= - x_{i,m,i}^{\alpha_k\alpha_j}\,.
\end{aligned}
\end{equation}
The antisymmetric product $(x_{[mno]})_{AH}$ is symmetric in $A$ and $H$:
\begin{equation}
  \begin{aligned}
(x_{[mno]})_{AH}
=&\tilde{x}_{[m,AD}
x_{n}^{DE}
\tilde{x}_{o],EH}\\
=
&- \tilde{x}_{[m,DA}
x_{n}^{ED}
\tilde{x}_{o],HE}
\overset{D\leftrightarrow E}{=}- \tilde{x}_{[m,EA}
x_{n}^{DE}
\tilde{x}_{o],HD}
\overset{\rightleftarrows}{=}- \tilde{x}_{[o,HD}
x_{n}^{DE}
\tilde{x}_{m],EA}\\
=&-(x_{[onm]})_{HA}\\
=&(x_{[mno]})_{HA}\,.
\end{aligned}
\end{equation}
Consequently, $x_{i,mno,i}^{\alpha_j\alpha_k}$ is instead symmetric in the
little group indices, analogously to \eqref{eq:antisymmetric_ximi}:
\begin{equation}
  \begin{aligned}
  x_{i,mno,i}^{\alpha_j\alpha_k}
&=-x_{i}^{\alpha_jA}
(x_{[mno]})_{AH}
x_{i}^{\alpha_kH}\\
&
=
-x_{i}^{\alpha_jA}
(x_{[mno]})_{HA}
x_{i}^{\alpha_kH}
\overset{H\leftrightarrow A}{=} -x_{i}^{\alpha_jH}
(x_{[mno]})_{AH}
x_{i}^{\alpha_kA}
\overset{\rightleftarrows}{=}-x_{i}^{\alpha_kA}
(x_{[mno]})_{AH}
x_{i}^{\alpha_jH}\\
&=x_{i,mno,i}^{\alpha_k\alpha_j}\,.
\end{aligned}
\end{equation}
The tensor $x_{i,m_1m_2m_3m_4m_5,j}^{\alpha_i\alpha_j}$ is
antisymmetric:
\begin{equation}
x_{i,m_1m_2m_3m_4m_5,j}^{\alpha_i\alpha_j}
=
-x_{j,m_1m_2m_3m_4m_5,i}^{\alpha_j\alpha_i}
\,.
\label{eq:x5symm}
\end{equation}
This follows from the antisymmetry of $(x_{[mnopq]})_{AF}$ in   $A\leftrightarrow F$:
\begin{equation}
  \begin{aligned}
(x_{[mnopq]})_{AF}
=&\tilde{x}_{[m,AB}
x_{n}^{BC}
\tilde{x}_{o,CD}
x_{p}^{DE}
\tilde{x}_{q],EF}\\
=
&-\tilde{x}_{[m,BA}
x_{n}^{CB}
\tilde{x}_{o,DC}
x_{p}^{ED}
\tilde{x}_{q],FE}\\
\overset{C\leftrightarrow D}{=}&-\tilde{x}_{[m,BA}
x_{n}^{DB}
\tilde{x}_{o,CD}
x_{p}^{EC}
\tilde{x}_{q],FE}\\
\overset{B\leftrightarrow E}{=}&-\tilde{x}_{[m,EA}
x_{n}^{DE}
\tilde{x}_{o,CD}
x_{p}^{BC}
\tilde{x}_{q],FB}\\
\overset{\rightleftarrows }{=}&-\tilde{x}_{[q,FB}
x_{p}^{BC}
\tilde{x}_{o,CD}
x_{n}^{DE}
\tilde{x}_{m],EA}\\
=& - (x_{[qponm]})_{FA}\\
=& - (x_{[mnopq]})_{FA}\,.
\end{aligned}
\end{equation}
More generally, all tensors $x_{i,m_1\dots m_n,j}^{\alpha\beta}$ with odd~$n$ are
antisymmetric under reversal of the indices:
\begin{equation}\label{eq:reversal-antisymmetry}
x_{i,m_1\dots m_n,j}^{\alpha\beta}
=
-x_{j,m_n\dots m_1,i}^{\beta\alpha}
\,,
\end{equation}
which generalizes~\eqref{eq:x13symm} and~\eqref{eq:x5symm}.

\newpage
\section{All \texorpdfstring{$\twentyprime$}{20'} Invariants}
\label{app:allInvariants}

The following is the list of invariants (up to $\grp{S}_{n}$
permutations) that can contribute to the $n$-point
supercorrelator $G_{n}$, in the
notation~\eqref{eq:20primeInvariantNotation}. We use the compact
notation $\dot{m}\equiv10+m$.
We also supply this list in the \mathematica file \ancfile{invariants-allloops.m}.
\begin{equation}
\setlength{\jot}{1pt}
\begin{aligned}[t]
&\superI_{1234},\\
&\superI_{132, 123},\\
&\superI_{132, 132},\\
&\superI_{132, 142},\\
&\superI_{132, 143},\\
&\superI_{132, 314},\\
&\superI_{132, 354},\\
&\superI_{142, 143},\\
&\superI_{142, 153},\\
&\superI_{152, 354},\\
&\superI_{152, 364},\\
&\superI_{132, 12453},\\
&\superI_{132, 13452},\\
&\superI_{132, 14562},\\
&\superI_{132, 14563},\\
&\superI_{132, 31254},\\
&\superI_{132, 31564},\\
&\superI_{132, 35674},\\
&\superI_{142, 14563},\\
&\superI_{142, 15673},\\
&\superI_{152, 35674},\\
&\superI_{152, 36784},\\
&\superI_{12341, 213},\\
&\superI_{12341, 243},\\
&\superI_{12341, 253},\\
&\superI_{12451, 213},\\
&\superI_{12451, 243},\\
&\superI_{12451, 263},\\
&\superI_{13452, 143},\\
&\superI_{13452, 163},\\
&\superI_{13452, 354},\\
&\superI_{13452, 364},\\
&\superI_{13562, 354},\\
&\superI_{13562, 374},\\
&\superI_{14561, 213},\\
&\superI_{14561, 243},\\
&\superI_{14561, 273},
\end{aligned}\quad
\begin{aligned}[t]
&\superI_{132, 1245673},\\
&\superI_{132, 1345672},\\
&\superI_{132, 1456782},\\
&\superI_{132, 1456783},\\
&\superI_{132, 3125674},\\
&\superI_{132, 3156784},\\
&\superI_{132, 3567894},\\
&\superI_{142, 1456783},\\
&\superI_{142, 1567893},\\
&\superI_{152, 3567894},\\
&\superI_{152, 36789\dot{0}4},\\
&\superI_{1345672, 143},\\
&\superI_{1345672, 183},\\
&\superI_{1345672, 354},\\
&\superI_{1345672, 384},\\
&\superI_{1356782, 354},\\
&\superI_{1356782, 394},\\
&\superI_{12341, 21342},\\
&\superI_{12341, 21352},\\
&\superI_{12341, 21453},\\
&\superI_{12341, 21562},\\
&\superI_{12341, 21563},\\
&\superI_{12341, 23452},\\
&\superI_{12341, 23562},\\
&\superI_{12341, 24563},\\
&\superI_{12341, 25672},\\
&\superI_{12341, 25673},\\
&\superI_{12451, 21453},\\
&\superI_{12451, 21463},\\
&\superI_{12451, 21673},\\
&\superI_{12451, 24563},\\
&\superI_{12451, 24673},\\
&\superI_{12451, 26783},\\
&\superI_{13451, 23452},\\
&\superI_{13451, 23462},\\
&\superI_{13451, 23672},\\
&\superI_{13451, 26782},\\
\end{aligned}\quad
\begin{aligned}[t]
&\superI_{13452, 12453},\\
&\superI_{13452, 12463},\\
&\superI_{13452, 12673},\\
&\superI_{13452, 13452},\\
&\superI_{13452, 13462},\\
&\superI_{13452, 13672},\\
&\superI_{13452, 14563},\\
&\superI_{13452, 14673},\\
&\superI_{13452, 16782},\\
&\superI_{13452, 16783},\\
&\superI_{13452, 31254},\\
&\superI_{13452, 31264},\\
&\superI_{13452, 31564},\\
&\superI_{13452, 31674},\\
&\superI_{13452, 35674},\\
&\superI_{13452, 36784},\\
&\superI_{13562, 31564},\\
&\superI_{13562, 31574},\\
&\superI_{13562, 31784},\\
&\superI_{13562, 35674},\\
&\superI_{13562, 35784},\\
&\superI_{13562, 37894},\\
&\superI_{14561, 21453},\\
&\superI_{14561, 21473},\\
&\superI_{14561, 21783},\\
&\superI_{14561, 24563},\\
&\superI_{14561, 24573},\\
&\superI_{14561, 24783},\\
&\superI_{14561, 27893},\\
&\superI_{14562, 14563},\\
&\superI_{14562, 14573},\\
&\superI_{14562, 14783},\\
&\superI_{14562, 17893},\\
&\superI_{15672, 35674},\\
&\superI_{15672, 35684},\\
&\superI_{15672, 35894},\\
&\superI_{15672, 389\dot{0}4},
\end{aligned}\quad
\begin{aligned}[t]
&\superI_{12341, 2145673},\\
&\superI_{12341, 2156783},\\
&\superI_{12341, 2456783},\\
&\superI_{12341, 2567893},\\
&\superI_{12451, 2145673},\\
&\superI_{12451, 2146783},\\
&\superI_{12451, 2167893},\\
&\superI_{12451, 2456783},\\
&\superI_{12451, 2467893},\\
&\superI_{12451, 26789\dot{0}3},\\
&\superI_{13452, 1245673},\\
&\superI_{13452, 1246783},\\
&\superI_{13452, 1267893},\\
&\superI_{13452, 1345672},\\
&\superI_{13452, 1346782},\\
&\superI_{13452, 1367892},\\
&\superI_{13452, 1456783},\\
&\superI_{13452, 1467893},\\
&\superI_{13452, 16789\dot{0}2},\\
&\superI_{13452, 16789\dot{0}3},\\
&\superI_{13452, 3125674},\\
&\superI_{13452, 3126784},\\
&\superI_{13452, 3156784},\\
&\superI_{13452, 3167894},\\
&\superI_{13452, 3567894},\\
&\superI_{13452, 36789\dot{0}4},\\
&\superI_{13562, 3156784},\\
&\superI_{13562, 3157894},\\
&\superI_{13562, 31789\dot{0}4},\\
&\superI_{13562, 3567894},\\
&\superI_{13562, 35789\dot{0}4},\\
&\superI_{13562, 3789\dot{0}\dot{1}4},\\
&\superI_{14561, 2145673},\\
&\superI_{14561, 2145783},\\
&\superI_{14561, 2147893},\\
&\superI_{14561, 21789\dot{0}3},\\
&\superI_{14561, 2456783},\\
\end{aligned}\quad
\begin{aligned}[t]
&\superI_{14561, 2457893},\\
&\superI_{14561, 24789\dot{0}3},\\
&\superI_{14561, 2789\dot{0}\dot{1}3},\\
&\superI_{14562, 1456783},\\
&\superI_{14562, 1457893},\\
&\superI_{14562, 14789\dot{0}3},\\
&\superI_{14562, 1789\dot{0}\dot{1}3},\\
&\superI_{15672, 3567894},\\
&\superI_{15672, 35689\dot{0}4},\\
&\superI_{15672, 3589\dot{0}\dot{1}4},\\
&\superI_{15672, 389\dot{0}\dot{1}\dot{2}4},\\
&\superI_{1345672, 14563},\\
&\superI_{1345672, 14583},\\
&\superI_{1345672, 14893},\\
&\superI_{1345672, 189\dot{0}3},\\
&\superI_{1345672, 31564},\\
&\superI_{1345672, 31584},\\
&\superI_{1345672, 31894},\\
&\superI_{1345672, 35674},\\
&\superI_{1345672, 35684},\\
&\superI_{1345672, 35894},\\
&\superI_{1345672, 389\dot{0}4},\\
&\superI_{1356782, 35674},\\
&\superI_{1356782, 35694},\\
&\superI_{1356782, 359\dot{0}4},\\
&\superI_{1356782, 39\dot{0}\dot{1}4},\\
&\superI_{1345672, 1245673},\\
&\superI_{1345672, 1245683},\\
&\superI_{1345672, 1245893},\\
&\superI_{1345672, 12489\dot{0}3},\\
&\superI_{1345672, 1289\dot{0}\dot{1}3},\\
&\superI_{1345672, 1345672},\\
&\superI_{1345672, 1345682},\\
&\superI_{1345672, 1345892},\\
&\superI_{1345672, 13489\dot{0}2},\\
&\superI_{1345672, 1389\dot{0}\dot{1}2},\\
&\superI_{1345672, 1456783},\\
&\superI_{1345672, 1456893},\\
\end{aligned}\quad
\begin{aligned}[t]
&\superI_{1345672, 14589\dot{0}3},\\
&\superI_{1345672, 1489\dot{0}\dot{1}3},\\
&\superI_{1345672, 189\dot{0}\dot{1}\dot{2}2},\\
&\superI_{1345672, 189\dot{0}\dot{1}\dot{2}3},\\
&\superI_{1345672, 3125674},\\
&\superI_{1345672, 3125684},\\
&\superI_{1345672, 3125894},\\
&\superI_{1345672, 31289\dot{0}4},\\
&\superI_{1345672, 3156784},\\
&\superI_{1345672, 3156894},\\
&\superI_{1345672, 31589\dot{0}4},\\
&\superI_{1345672, 3189\dot{0}\dot{1}4},\\
&\superI_{1345672, 3567894},\\
&\superI_{1345672, 35689\dot{0}4},\\
&\superI_{1345672, 3589\dot{0}\dot{1}4},\\
&\superI_{1345672, 389\dot{0}\dot{1}\dot{2}4},\\
&\superI_{1356782, 3156784},\\
&\superI_{1356782, 3156794},\\
&\superI_{1356782, 31569\dot{0}4},\\
&\superI_{1356782, 3159\dot{0}\dot{1}4},\\
&\superI_{1356782, 319\dot{0}\dot{1}\dot{2}4},\\
&\superI_{1356782, 3567894},\\
&\superI_{1356782, 35679\dot{0}4},\\
&\superI_{1356782, 3569\dot{0}\dot{1}4},\\
&\superI_{1356782, 359\dot{0}\dot{1}\dot{2}4},\\
&\superI_{1356782, 39\dot{0}\dot{1}\dot{2}\dot{3}4},\\
&\superI_{1456782, 1456783},\\
&\superI_{1456782, 1456793},\\
&\superI_{1456782, 14569\dot{0}3},\\
&\superI_{1456782, 1459\dot{0}\dot{1}3},\\
&\superI_{1456782, 149\dot{0}\dot{1}\dot{2}3},\\
&\superI_{1456782, 19\dot{0}\dot{1}\dot{2}\dot{3}3},\\
&\superI_{1567892, 3567894},\\
&\superI_{1567892, 35678\dot{0}4},\\
&\superI_{1567892, 3567\dot{0}\dot{1}4},\\
&\superI_{1567892, 356\dot{0}\dot{1}\dot{2}4},\\
&\superI_{1567892, 35\dot{0}\dot{1}\dot{2}\dot{3}4},\\
&\superI_{1567892, 3\dot{0}\dot{1}\dot{2}\dot{3}\dot{4}4}.
\end{aligned}
\end{equation}
%

\section{A Representation with Small Coefficients}
\label{app:smallCoefficients}

When we compute the correlator via our bootstrap, we first choose
a minimal basis among all the possible ansatz terms (see
\tabref{tab:bootstrapSizes}), on which we then impose the OPE
condition. The solution is unique, but the numerical coefficients
become huge at higher loops. In our three-loop solution,
the coefficients are integers of up to ${\sim}410$ digits (about $1\,370$ bits). After
fixing the normalization by matching against~\cite{Bargheer:2022sfd},
the coefficients become rational numbers of similar size
(\secref{sec:threeLoops}). These large numbers are an artifact of our
choice to express the result in a minimal basis of independent terms
(as the bootstrap requires).%
\footnote{Since we have no physical guiding principle for the choice
of basis, we choose it by preferring apparent simplicity (small
$x$-tensors) combined with a lexicographic choice.}
Due to the many linear relations among the symmetrized initial ansatz
terms~\eqref{eq:MIsym}, the three-loop solution can be written as
\begin{equation}
G_8=\frac{1}{D\prod_{i<j=1}^{8}x_{ij}^2}
\sum_{a,i}X_{a,i}\,(M_{a,i}\,\superI_a)^{\text{sym}}
\label{eq:smallRep}
\end{equation}
with many different integer vectors~$X$, and common numerical
denominator $D$. Among the myriad of choices, we found one with
$\lvert X_{a,i}\rvert\leq4$ and $D=96$ (this representative
of the solution is attached in \ancfile{correlator8small.m}).
A possible benefit is that this avoids cancellations between huge
coefficients in floating-point evaluations. The price is a larger number
of terms ($108\,266$ instead of the $12\,251$ terms of the bootstrap
solution) and a larger file ($15.8$\,MB instead of $6.8$\,MB for
\ancfile{correlator8cpp.m}).

The construction proceeds in the following five steps:
\begin{enumerate}
\item We generate short integer relations among the ansatz terms and
use them to reduce the coefficients of a given representation with
the nearest-plane algorithm (paragraphs ``Relations'' to ``Reduction
in Rounds'').
\item We combine the normalized bootstrap solution, whose denominator
has $1\,299$ bits, with a second exact solution into a representation
$X_0$ over $D_0=2^{12}\cdot3^4\cdot5^2$. The reduction of $X_0$ gives
a representation $X_0'$ that still has coefficient values up to $2\,094$,
because the denominator limits the size of the result (paragraph
``Minimal Denominator'').
\item From the values of the terms at integer kinematic points, we
determine the minimal denominator $D=96$ (same paragraph).
\item We combine two further exact representations with $X_0'$ into a
starting representation $X\subrm{start}$ over $D=96$, whose
coefficients have up to $15\,260$ bits (paragraph ``Starting
Point'').
\item The reduction of $X\subrm{start}$ gives the final
representation $X$ with $\lvert X_{a,i}\rvert\leq4$ (paragraph
``Result'').
\end{enumerate}
%

\paragraph{Relations.}

For fixed denominator~$D$, the vectors~$X$ in~\eqref{eq:smallRep} form a coset
$X\subrm{start}+\mathcal{L}$, where~$\mathcal{L}$ is the lattice of
integer relations among the $364\,943$ non-zero ansatz terms
(\tabref{tab:bootstrapSizes}), of rank $364\,943-12\,346=352\,597$, and a
representation with small integer coefficients is a short vector in this
coset (whereas the result of the bootstrap is gigantic). In order to reduce
the coset representative to a short vector, we need many short
relations, ideally a basis of~$\mathcal{L}$. All relations stem from
Ward~\eqref{eq:WardGeneral}, Gram~\eqref{eq:GramMinor},
$x^\epsilon$~\eqref{eq:epsCramer} and Schouten~\eqref{eq:SchoutenGeneral}
identities.
We generate the Ward, Gram and $x^\epsilon$ identities explicitly
for all terms of the ansatz.
To obtain the Schouten identities, we
employ a numerical search: on up to eight points, we compute all linear
relations among ansatz terms with given outer labels and given weights,
and transfer them to the ansatz by relabeling and multiplication with
monomials. To limit the cost, the search allows at most three factors
$x_{ij}^2$ beyond the weights of an invariant. For invariants that include a
very long tensor $x_{i,abcde,j}$, the search allows no such factors. In the
computation, we keep the $96$ terms that vanish identically, but not
manifestly,
and set their coefficients to
zero at the end. We therefore count
relations among all $364\,943+96=365\,039$ terms. Among these terms, all
relations together have rank $365\,039-12\,346=352\,693$ (the rank
$352\,597$ of~$\mathcal{L}$ plus one for each of the $96$ vanishing
terms), while our relations have rank $352\,639$ (computed modulo a large
prime).
The missing $54$
directions presumably require Schouten identities of higher weight
among invariants with long tensors. As we will see in the
paragraph ``Starting Point'',
they are not required for our reduction.

\paragraph{Nearest-Plane Reduction.}

To reduce the coset representative, we use the nearest-plane
algorithm~\cite{Babai:1986nearest}. The size of the result is bounded in
terms of the lengths of the relations (see~\eqref{eq:BabaiBound} below),
so the relations must be short. Luckily, all relations that we computed (from Ward,
Gram, $x^\epsilon$ and Schouten identities) are short from the outset, hence we use
the identities directly, without any basis reduction, and
only select a linearly independent subset of them, preferring short ones. On
average, a selected relation has about~$11$ non-zero integer
coefficients.%
\footnote{If the relations were not short, one would shorten them
first by a lattice basis reduction such as the ``LLL''
algorithm~\cite{Lenstra:1982lll}, which however would be too expensive for our
$352\,639$ relations.}
We apply the nearest-plane algorithm using these selected relations. The
algorithm works as follows:

Given an ordered set of integer relations $r_1,\dots,r_k$, let $r_j^*$ be their
Gram--Schmidt orthogonalizations, that is
$r_i^*=r_i-\sum_{j<i}\mu_{ij}\,r_j^*$, with
$\mu_{ij}=r_i\cdot r_j^*/\abs{r_j^*}^2$ (these are orthogonal, but do
not have integer coefficients). Starting with the (large)
integer target $X$ that represents the correlator, one
successively removes the nearest integer multiple of $r_i$ along the
direction $r_i^*$, starting with~$r_k$:
\begin{equation}
c_i=\round*{\frac{\big(X-\sum_{j>i}c_j\,r_j\big)\cdot
r_i^*}{|r_i^*|^2}}
\,,\qquad
i=k,\dots,1
\,,\qquad
X' = X-\sum_{i=1}^k c_i\,r_i
\,,
\label{eq:BabaiStep}
\end{equation}
where $\round{\cdot}$ denotes rounding to the nearest integer.
The component of $X'$ along each $r_i^*$ is then at most half of
$r_i^*$ (the rounding error):
\begin{equation}
X'=X_\perp+\sum_i a_i\,r_i^*\,,\quad
|a_i|\le\tfrac12
\quad\Rightarrow\quad
|X'|^2\le |X_\perp|^2+\tfrac14\sum_i|r_i^*|^2
\,.
\label{eq:BabaiBound}
\end{equation}
Here, $X_\perp$ is the part of $X$ orthogonal to all relations $r_i$,
which no relation can change.

In practice, we do this as follows:
Write the relations as rows of the integer matrix $A$. Then the Gram
matrix is $G=AA^T=LL^T$, where $L$ is lower-triangular with positive
diagonal (Cholesky decomposition). Concretely:%
\footnote{Row $j$ of $L$ holds the coordinates of $r_j$ in the
orthonormal basis $e_i=r_i^*/|r_i^*|$, that is
$r_j=\sum_{i\le j}L_{ji}e_i$. Hence
$G_{jk}=r_j\cdot r_k=\sum_i L_{ji}L_{ki}$, and
$\mu_{ji}=L_{ji}/L_{ii}$.}
\begin{equation}
L_{ii}=|r_i^*|
\,,\qquad
L_{ji}=\frac{r_j\cdot r_i^*}{|r_i^*|}\ \ (j>i)
\,,\qquad
L_{ji}=0\ \ (j<i)
\,.
\end{equation}
Now set $h=AX$, \ie $h_i=r_i\cdot X$, and solve $Lw=h$ (this is easy,
because $L$ is triangular).
This gives $w_i=X\cdot r_i^*/|r_i^*|$, and then~\eqref{eq:BabaiStep}
can be written as
\begin{equation}
c_i=\round*{\frac{w_i-\sum_{j>i}L_{ji}\,c_j}{L_{ii}}}
\,,\qquad
i=k,\dots,1
\,,\qquad
X'=X-A^Tc\,.
\end{equation}
The advantage of this computation is that the relations never have to be orthogonalized
explicitly. Only the matrix $L$ must be computed, which we do
by a sparse Cholesky decomposition.%
\footnote{We used CHOLMOD~\cite{Chen:2008cholmod} from SuiteSparse~7.6.1 with its
nested-dissection ordering, which is built on the graph partitioner
METIS~\cite{Karypis:1998metis}.}

At the size of our problem, it is infeasible to do this computation
with exact numbers, hence we have to resort to floating-point
arithmetic. We
use double precision, that is, numbers with $53$ significant bits. The
coefficients of the target $X$ are gigantic, so they do not
fit into doubles, which is why we perform many rounds of the above
computation, where each round works on the leading bits only
(see the paragraph ``Reduction in Rounds'' below).

\paragraph{Conditioning.}

It turns out that our basis of relations is badly conditioned.
Some relations lie almost in the span of the relations
before them, so that their orthogonal parts are tiny,
$\lvert r_i^*\rvert\ll\lvert r_i\rvert$. For these relations, the
$r_i^*$ and $\mu_{ij}$, and hence the matrix~$L$, cannot be computed
reliably in double precision.
Here, the order of the relations is the one that the sparse
Cholesky decomposition chooses to keep~$L$ sparse, and
$\lvert r_i^*\rvert$ measures how far~$r_i$ sticks out of the span of
the relations before it in this order. The decomposition obtains the
squared length $\abs{r_i^*}^2$ by a subtraction,
$\lvert r_i^*\rvert^2=L_{ii}^2=\lvert r_i\rvert^2-\sum_{j<i}L_{ij}^2$.
When $\lvert r_i^*\rvert\ll\lvert r_i\rvert$, the difference is much
smaller than the terms that cancel in it, and the relative rounding
error of about $10^{-16}$ (in double precision) is amplified roughly
by the factor $\lvert r_i\rvert^2/\lvert r_i^*\rvert^2$. Below a ratio
$\lvert r_i^*\rvert/\lvert r_i\rvert$ of about $10^{-8}$, no correct
digit is left,
and the decomposition breaks down.

We therefore isolate the badly conditioned relations as follows.
We first decompose the Gram matrix with $5\cdot10^{-5}$ added to its
diagonal, which prevents the breakdown, and collect
relations with $\lvert r_i^*\rvert^2<5\cdot10^{-3}$ in that
decomposition in a separate set $A\subrm{extra}$. With our choice of
basis, $1\,677$ relations end up in that set. The remaining $350\,962$
relations $A\subrm{good}$ then factorize in
double precision without the added diagonal. Their ratios satisfy
$\lvert r_i^*\rvert/\lvert r_i\rvert\geq1.7\cdot10^{-4}$, which leaves
about eight correct digits. We tried smaller selections
$A\subrm{extra}$, but the decomposition kept breaking down for all of them.

We place the extra relations $A\subrm{extra}$ last in the ordering of
all relations.
Relative to all relations before them, their ratio
$\lvert r_i^*\rvert/\lvert r_i\rvert$ can be as small as $10^{-28}$,
far beyond the resolution of double precision. For these relations, we
therefore use fixed-point arithmetic with $424$ binary digits after
the point. For each of them, we compute once its component orthogonal
to the span of the relations $A\subrm{good}$, to an accuracy of about $10^{-82}$.
Their lengths $\abs{r_j^*}$ and coefficients $\mu_{ij}$
then follow from a Cholesky decomposition of the Gram matrix of these
components
in the same fixed-point
arithmetic. The next paragraph describes how the reduction combines
the two sets of relations.

\paragraph{Reduction in Rounds.}

Each round of the reduction works as follows.
We choose a shift~$s$ such that $\lfloor 2^{-s}X\rfloor$ has
at most $56$ bits. Since the extra relations $A\subrm{extra}$ come last in the
order, the steps~\eqref{eq:BabaiStep} treat them first. Applied to
$\lfloor 2^{-s}X\rfloor$ in fixed-point arithmetic, they give
coefficients~$c_j$, and we update
\begin{equation}
X\ \to\ X-2^s\sum_{\mathclap{r_j\in A\subrm{extra}}}c_j\,r_j
\,.
\end{equation}
Because the $\lvert r_j^*\rvert$ of the relations $A\subrm{extra}$
are tiny, the coefficients~$c_j$ can be very large, and the update enlarges~$X$
along the other relations $A\subrm{good}$. We remove this growth by
double-precision
steps $X\to X-2^{s'}\sum_{r_i\in A\subrm{good}}c_i\,r_i$, with $s'\geq s$, where the~$c_i$ follow
from~\eqref{eq:BabaiStep} applied to $\lfloor 2^{-s'}X\rfloor$. Here,
the shift $s'$ is chosen such that $\lfloor 2^{-s'}X\rfloor$
has at most $40$ bits, and it decreases from step to step,
until it reaches~$s$. In our computation, a round took about~$41$ such
steps on average.
Once $s'=s$, the round concludes, and the next round runs with a
smaller $s$.
Every update in every step is an exact integer combination of relations, so $X$
always represents the same function, by construction. The
floating-point (and approximate fixed-point) numerics are
only used to find the right integer coefficients. Each round removes
the top bits of $X$.
A few final rounds at $s=0$
follow, and then a final polishing step, which adds or subtracts single
relations such that $|X|$ decreases.

\paragraph{Minimal Denominator.}

The denominator limits the size of the result through the
part~$X_\perp$ in~\eqref{eq:BabaiBound}, which is invariant under adding
any combination of relations and is proportional to~$D$. Before the final
reduction, we therefore determine the minimal denominator $D$ over which
the correlator can be written as an integer combination of the ansatz
terms.

To start, we compute a second exact solution in a
different basis, whose elements we choose in random order from the set
$\mathcal{T}_{14}$ of all
ansatz terms that can be formed with the $14$ invariants that appear
in the bootstrap solution (there are in total $\abs{\mathcal{T}_{14}}=70\,678$ such terms).
To lower the denominator, we combine two exact
representations of the correlator, with integer vectors~$X_1$, $X_2$
over the denominators~$D_1$, $D_2$, as follows:
\begin{equation}
\frac{uD_1}{g}\,\frac{X_1}{D_1}+\frac{vD_2}{g}\,\frac{X_2}{D_2}=\frac{uX_1+vX_2}{g}
\,,\qquad
g=\gcd(D_1,D_2)=uD_1+vD_2
\,,
\label{eq:gcdCombination}
\end{equation}
where the integers~$u$, $v$ exist by B\'ezout's identity.
Since the two weights add up to one, the combination represents the
same function, and its denominator divides~$g$.

Applying~\eqref{eq:gcdCombination} to the normalized bootstrap solution and the
second exact solution gives a representation $X_{0}$ with denominator
$D_0=2^{12}\cdot3^4\cdot5^2=8\,294\,400$. The normalized bootstrap solution has a denominator
of $1\,299$ bits ($\approx 10^{391}$), so this is already a vast improvement.
The reduction of this representative via the above algorithm
results in a much smaller representative $X_0'$, which however still contains integers up to $2\,094$.
As explained above, the limit comes from the denominator,
not from the reduction: $97.6\%$ of $\abs{X_0'}^2$ lies in the
part~$X_\perp$, which none of our relations can change.
The only way to further reduce $X_0'$ is to find a smaller denominator.

We find the truly minimal denominator $D$ as follows. The
integers~$m$ for which $m\,G_8$ is an integer combination of the
terms of $\mathcal{T}_{14}$ form an ideal $D\mathbb{Z}$. The smallest positive $m$ is
$D$. To find~$D$ without applying any
relations, we evaluate all terms of $\mathcal{T}_{14}$
at $N=12\,597$ integer kinematic
points, where the values of all terms are also integers and span a lattice
$\Lambda\subset\mathbb{Z}^N$ of rank $d=12\,341$.%
\footnote{These evaluations are exact: we reconstructed them from several
evaluations modulo different large primes.}
This is exactly the dimension of the span of the terms $\mathcal{T}_{14}$
(the span of \emph{all} ansatz terms has dimension $12\,346$),
hence the evaluation is injective, and $m\,G_8$ is an integer
combination of these terms if and only if its values lie in~$\Lambda$.
Write the evaluations as a matrix
$\Psi\in\Integers^{N\times\abs{\mathcal{T}_{14}}}$, with one
column per term. The lattice then is $\Lambda=\Psi\Integers^{\abs{\mathcal{T}_{14}}}$, and the
(integer) values of $D_0 G_8$ are collected in $b=\Psi X_{0}$.
Let $\lambda_1,\dots,\lambda_{d}$ be a basis of $\Lambda$, and decompose
$b$ as $b=\sum_{k=1}^{d}\beta_k\lambda_k$, $\beta_k\in\Integers$. The function
$m\,G_8$ is an integer combination of the terms exactly when its
values $\tfrac{m}{D_0}\,b$ lie in $\Lambda$. Hence
\begin{equation}
\frac{m}{D_0}\,b\in\Lambda\iff D_0\mid m\,\beta_k\ \ \forall k\iff \frac{D_0}{\gcd(D_0,\beta_1,\dots,\beta_d)}\ \Big|\ m\,,
\end{equation}
so the minimal denominator that can be achieved is
\begin{equation}
D=\frac{D_0}{\gcd(D_0,\beta_1,\dots,\beta_d)}\,.
\end{equation}
Since $D_0$ only contains factors $2$, $3$, and $5$, we simply have to
determine, for $p=2,3,5$, the smallest power of~$p$ among
the~$\beta_k$. To do this, we must compute
a basis of $\Lambda$. Over exact integers, this is too expensive. But
since we only care about the factors of $2,3,5$, it is sufficient to
compute over the $p$-adic integers, modulo $p^K$ with $K$ sufficiently
large, for $p=2,3,5$.%
\footnote{Whether $\tfrac{m}{D_0}b$ lies in $\Lambda$ can be decided one
prime at a time: it does if and only if, for every prime $p$, the
coordinates $\tfrac{m}{D_0}\beta_k$ have no factor $p$ in their
denominators. For $p\nmid D_0$, this holds automatically. For
$p\mid D_0$, the condition only involves the smallest power of $p$
among the $\beta_k$. This power does not change under a change of basis
whose matrix and its inverse have no factor $p$ in their denominators
(a change of basis over the $p$-adic integers $\mathbb{Z}_p$). The
echelon form over $\mathbb{Z}_p$ provides such a basis.}
For each $p$, we construct a basis by computing
the echelon form of the columns of $\Psi$ over $\Integers/p^K\Integers$. Doing this, we
find that $\gcd(D_0,\beta_1,\dots,\beta_d)=2^7\cdot3^3\cdot5^2$, and
therefore the minimal denominator is $D=2^5\cdot3=96$.

One might be worried that the denominator could be made yet smaller by
including all ansatz terms, not only the ones in
$\mathcal{T}_{14}$. We checked that this
is not the case: including all ansatz terms, the minimal denominator
remains $D=96$.

\paragraph{Starting Point.}

Knowing the minimal denominator, we now need an
explicit representation over it, to which we can then apply the
reduction algorithm outlined above.
A direct construction would require solving $\Psi Y=\tfrac{96}{D_0}\,b$
over the integers, which is too expensive at this size.
However, if we had
any representation whose denominator contains exactly five factors of
$2$, one factor of $3$, and no factor of~$5$ (but arbitrary other
prime factors), then
using~\eqref{eq:gcdCombination} we could combine it with the reduced
representation $X_0'/D_0$ to obtain the desired representation over
$D=96$.

We construct such a representation as follows:
by the definition of~$D$, $D\cdot G_8$ is an integer
combination of the terms of $\mathcal{T}_{14}$, so its values lie in~$\Lambda$.
Now let $\mathcal{B}$ be any set of~$d$ linearly independent terms. Then
the lattice $\Lambda_{\mathcal{B}}$ spanned by
their values (over $\Integers$) is a sublattice of $\Lambda$ (of the
same rank as $\Lambda$).
Expressed in the basis~$\mathcal{B}$, the representation of $D\cdot G_8$ is
unique, but its coefficients may be rational.
In contrast, in the lattice basis $\lambda_k$ of $\Lambda$ from above,
$D\cdot G_8$ has integer coefficients $D\beta/D_0$. Also
the elements of $\mathcal{B}$ (the generators of $\Lambda_{\mathcal{B}}$) are
integer combinations of the $\lambda_k$. Collecting their coefficients
in the $d\times d$ integer matrix~$T$, the coefficients of $D\cdot
G_8$ when expressed in $\mathcal{B}$ are
\begin{equation}
\gamma = T^{-1} \frac{D\beta}{D_0} = \frac{\adj(T)}{\det(T)} \frac{D\beta}{D_0}
\,,
\end{equation}
where the entries of the adjugate matrix $\adj(T)$ of $T$ are integers.
Hence expressing $D\cdot G_8$ in~$\mathcal{B}$ creates denominators that
divide $\det T$.
Note that $\abs{\det T}$ is equal to the index
$\brk[s]{\Lambda:\Lambda_{\mathcal{B}}}$ of the sublattice $\Lambda_{\mathcal{B}}$, which
equals the order of the finite group $\Lambda/\Lambda_{\mathcal{B}}$.
The coefficients of $G_8$ itself therefore have denominators that divide
$D\cdot \brk[s]{\Lambda:\Lambda_{\mathcal{B}}}$.

We therefore look for $\mathcal{B}$ such that $\brk[s]{\Lambda:\Lambda_{\mathcal{B}}}$ is
free of factors $2$, $3$, and $5$. Expressed in such a set,
$G_8$ then has a representation of the kind required above. In
practice, we construct two sets: $\mathcal{B}_2$, whose
index is free of factors~$2$, and $\mathcal{B}_3$, whose index is free of
factors~$3$.

To find such $\mathcal{B}$,
we
note that, for a prime~$p$, $p\nmid\det T$ exactly when the columns
of~$T$ are linearly independent modulo~$p$. Only the power of~$p$ in
$\det T$ matters here, and it does not change if we replace the lattice
basis $\lambda_k$ by the echelon basis of~$\Lambda$ over $\Integers_p$
from above, since this change of basis multiplies $\det T$ by a unit
of~$\Integers_p$. The columns of~$T$ modulo~$p$ are then the
coordinates of the terms in the echelon basis, reduced modulo~$p$.
These coordinates are not the values of the terms modulo~$p$: a vector
of $\Lambda$ may have values that are all divisible by $p$, yet it need not be $p$
times a vector of $\Lambda$. For $p=2$
and $p=3$ separately, we compute these coordinates and greedily select
$d$ terms whose coordinates are independent modulo~$p$. The resulting
sets are $\mathcal{B}_2$ and~$\mathcal{B}_3$.
 We verified explicitly that their indices are not divisible by the
respective prime. Expressing $G_8$ in these bases gives two
exact representations. The denominator in $\mathcal{B}_2$ contains exactly five
factors of~$2$, the denominator in $\mathcal{B}_3$ contains exactly one
factor of~$3$, and neither contains a factor of~$5$.%
\footnote{We also constructed $\mathcal{B}_5$ and the representation in it, but
it was not needed, since neither of the other two denominators
contains a factor of $5$.}
Since $D_0$ has no prime factors
besides $2$, $3$, and $5$,
applying~\eqref{eq:gcdCombination} twice, to these two representations and
$X_0'/D_0$, gives a representation with
denominator $D=96$. The result is our starting representation $X\subrm{start}/D$, to which we
apply the above reduction algorithm to obtain the short
representation. Since the denominators of the representations in the bases
$\mathcal{B}_2$ and $\mathcal{B}_3$ have large cofactors, the numerators of the combined
starting representation are much larger than in the normalized
bootstrap solution, up to $15\,260$ bits, and therefore it requires
many reduction rounds.

The construction of $X\subrm{start}$ adds no component along the $54$
missing directions (which the reduction could not remove):
$X\subrm{start}/D$ differs from $X_0'/D_0$ only by a combination of our
relations. To see this, first note that the representations in
$\mathcal{B}_2$ and $\mathcal{B}_3$, as well as $X_0$, are supported
on~$\mathcal{T}_{14}$. They therefore differ from each other by relations
among the terms in~$\mathcal{T}_{14}$, and our relations span all of
these. By construction, $X_0'$ also differs from $X_0$ by our relations.
Since $X\subrm{start}/D$ is a combination of the representations in
$\mathcal{B}_2$ and $\mathcal{B}_3$ and of $X_0'/D_0$ with weights that
add up to one~\eqref{eq:gcdCombination}, the claim follows. We also
confirmed this directly modulo a large prime.

\paragraph{Result.}

In the reduction of~$X\subrm{start}$, each round removes about $26$
bits. After $594$ rounds, the coefficients have at most $55$ bits, and
$15$ further rounds with $s=0$ bring them down to $3$ bits. The result
has $X_{a,i}\in\set{-4,\dots,4}$, with $108\,266$ non-zero coefficients,
$106\,718$ of them~$\pm1$, from all $137$ invariants of the ansatz
(the bootstrap solution involves only $14$ invariants).
Its norm is $\abs{X}\approx 336$,
and $\abs{X_\perp}\approx 0.43$, so $X_\perp$ no longer limits the size of
$\abs{X}$ (unlike for $X_0'$).
For our three-loop correlator,
one can use~\eqref{eq:BabaiBound} to find $\abs{X}\leq1688.1$,%
\footnote{To obtain this number, we use $|r_i^*|\le|r_i|$ for the relations
$A\subrm{good}$, and the exact $|r_j^*|$ for the extra relations
$A\subrm{extra}$  (their contribution is negligible,
$\tfrac14\sum_j|r_j^*|^2\approx5\cdot10^{-4}$). The second term
in~\eqref{eq:BabaiBound} is then $\tfrac14\sum_i|r_i^*|^2\le1688.1^2$.%
}
and our result
$|X|\approx336$ is well below that.
We verified that the representation in \ancfile{correlator8small.m}
agrees with the bootstrap solution in \ancfile{correlator8cpp.m} by
evaluating both modulo primes at randomly chosen integer kinematic
points.

At one and two loops, where lattice basis
reduction~\cite{Lenstra:1982lll,Schnorr:1994bkz,Chen:2011bkz,fplll,fpylll}
is feasible, a similar construction
gives five terms with $X_{a,i}=\pm1$ over $D=960$
(\ancfile{correlator6small.m}) and $206$ terms with
$\lvert X_{a,i}\rvert\leq2$ over $D=2016$
(\ancfile{correlator7small.m}).

\begin{table}
\centering
\begin{tabular}{lrrr}
\toprule
step & threads & time & memory \\
\midrule
search for Schouten identities with long tensors & -- & $11$\,min & -- \\
relations of the $8$-point ansatz & -- & $54$\,min & $233$\,GB \\
rank of the relations modulo a prime & -- & $2.1$\,h & $433$\,GB \\
selection of independent relations & -- & $3.5$\,h & -- \\
sparse Cholesky decomposition & $40$ & $4$\,min & $65$\,GB \\
second exact solution (random basis) & -- & $4$\,h & -- \\
first reduction (denominator $D_0$) & $42$ & $16$\,h & -- \\
value lattice, all ansatz terms & $140$ & $6.0$\,h & $26$\,GB \\
value lattice, $\mathcal{T}_{14}$ & $64$ & $2.8$\,h & $26$\,GB \\
selection of $\mathcal{B}_2$, $\mathcal{B}_3$, $\mathcal{B}_5$ & $64$ & $7.6$\,h & -- \\
exact representations in $\mathcal{B}_2$, $\mathcal{B}_3$, $\mathcal{B}_5$ & $64$ & $3\times12$\,h & -- \\
check that the new start differs by our relations & $40$ & $25$\,min & -- \\
final reduction (denominator $96$) & $40$ & $42$\,h & ${\sim}100$\,GB \\
\bottomrule
\end{tabular}
\caption{Computing resources for the main steps in the
construction of the small representation at three loops. Each step
ran on one cluster node, and all times are wall-clock times; a dash
means not recorded. The memory of the final reduction is an estimate
from the size of the Cholesky factor and of the fixed-point vectors.}
\label{tab:smallRepCost}
\end{table}

\paragraph{Statistics and Non-Uniqueness.}

The $108\,266$ non-zero coefficients in our reduced solution are
distributed as follows:
\begin{equation*}
\begin{tabular}{ccccccccc}
\toprule
value & $+1$ & $-1$ & $+2$ & $-2$ & $+3$ & $-3$ & $+4$ & $-4$ \\
\midrule
count & $53\,182$ & $53\,536$ & $742$ & $760$ & $23$ & $22$ & $0$ & $1$ \\
\bottomrule
\end{tabular}
\end{equation*}
The representative~$X$ is by no means unique.
We have not counted how many representatives with
$\lvert X_{a,i}\rvert\leq4$, or with a distribution of coefficients
at least as good as ours, exist.

On the other hand, the coefficients of a representative with linearly
independent terms are fixed by its support, so a better
(perhaps physically motivated) choice of basis than ours might give
small coefficients.
More generally, a
three-loop representative with equally small coefficients but much
smaller support may exist, and our reduction may have missed it. The
reduction minimizes the Euclidean norm of~$X$ only approximately, since
the nearest-plane algorithm does not in general find the shortest
vector of the coset $X\subrm{start}+\mathcal{L}$, and it does not minimize the number of
terms. A representative with at most $12\,346$ coefficients~$\pm1$
would have norm at most $\sqrt{12\,346}\approx111$, a third of our
$\abs{X}\approx336$.

At two loops,
the nearest-plane
reduction gives $258$ terms with norm $16.97$ over $D=2016$,
while lattice basis reduction gives the
$206$-term representative quoted above, with
norm $14.56$. At one loop, exact enumeration shows that the five-term
representative is the shortest.

\paragraph{Size of the Computation.}

All steps of the computation ran on single nodes of the DESY theory
cluster with AMD EPYC
processors, either with $96$ CPU cores and $249$\,GB of memory,
or with $192$ cores and $1.5$\,TB. \tabref{tab:smallRepCost} lists
the time and memory required for the main steps. For comparison, the bootstrap
itself takes of the order of two hours on one node. The most expensive
step is the final reduction, which took $42$ hours. Of these, $10$
hours went into the construction of the orthogonal components of the $1\,677$ extra
relations, $27$ hours into the $609$ rounds, and the rest into the
Cholesky decomposition in fixed-point arithmetic (less than one
hour) and into a control reduction of a random combination of
relations, which must give exactly zero ($3.5$ hours).
More cores did not speed up the final reduction, since
it is limited by the memory bandwidth. The computation of the
relations needs the most memory, up to $433$\,GB for their rank.

\section{Proof of Injectivity}
\label{sec:injectivityProof}

This appendix gives the details of the injectivity argument outlined in
\secref{sec:superliftAllLoops}. We use the notation introduced there,
in particular $Q_n$~\eqref{eq:Qndef} for the space of polynomials, and
(A) and (B) for the statements on page~\pageref{it:relationsDependent}.

\paragraph{Generating Polynomial.}

We collect all components $\superI_{ijkl}^{\alpha\beta\gamma\delta}$
in the generating polynomial
\begin{equation}
\Gamma(t)
=\sum_{i,j,k,l=1}^{n}
\superI_{ijkl}^{\alpha\beta\gamma\delta}\,
t_{i\alpha}t_{j\beta}t_{k\gamma}t_{l\delta}
\,,
\label{eq:genPoly}
\end{equation}
where the $t_{i\alpha}$ are $2n$ commuting variables. By the
$\mathbold{y}$-contraction~\eqref{eq:contracted_c_indices}, and since the
determinant~\eqref{eq:superComponent} is linear in each of its first
four columns, the generating polynomial evaluates to
\begin{equation}
\Gamma(t)[B]
=4!\,\det\brk!{T,B,Z}
,\qquad
T=\brk[s]{T_{(i\alpha c)}{}^D}=\brk[s]{t_{i\alpha}y_{i,c}^{D}}
\,,
\label{eq:genPolyDet}
\end{equation}
where $T$ is the $4n\times4$ matrix with rows labeled by $(i\alpha c)$
and columns labeled by~$D$. The matrix $(Z,T)$ is the
matrix~\eqref{eq:Zdef} for twistors with a fifth component
$t_{i\alpha}$, so that $\Gamma(t)$ is the analog of the maximally
nilpotent invariant~\eqref{eq:MNsuperinvariantDef} for such twistors.
The linear combination of components that is represented by a
degree-four polynomial $q(z)$ (recall~\eqref{eq:componentMonomials}) then equals $q(\partial/\partial t)\,\Gamma(t)/4!$. Hence
$q$ represents a relation among the components if and only if
$q(\partial/\partial t)$ annihilates $\Gamma(t)$ for all $y$
and~$B$.

\paragraph{Independence of the Relations.}

Let us first focus on the issue (\ref{it:relationsDependent}), \ie
consider the number of components that are left independent after
imposing the two sets of relations.
Both families of relations are manifest in the
determinant~\eqref{eq:genPolyDet}. First, the determinant does not change when
multiples of the columns of $Z$ are added to the columns of
$T$. Hence $\Gamma(t)$ is invariant under the shifts
\begin{equation}
T_{(i\alpha c)}{}^D=t_{i\alpha}y_{i,c}^D\mapsto
t_{i\alpha}y_{i,c}^D+\kappa_A x_{i,\alpha}^Ay_{i,c}^D
=\brk!{t_{i\alpha}+x_{i,\alpha}^A\kappa_A}y_{i,c}^D\,,
\quad\text{\ie}\quad
t_{i\alpha}\mapsto t_{i\alpha}+x_{i,\alpha}^A\kappa_A
\label{eq:WardShifts}
\end{equation}
with four arbitrary
parameters~$\kappa_A$, which is the content of the Ward
identities~\eqref{eq:WardContracted}. Second, the four rows $(i\alpha c)$ of
$T$ that belong to one point~$i$ are multiples of the two
vectors~$y_{i,1}^D$ and~$y_{i,2}^D$. In the Laplace expansion of the
determinant~\eqref{eq:genPolyDet} along the columns of~$T$,
every term contains a $4\times4$ minor of~$T$ with four rows
$(i_k\alpha_kc_k)$, $k=1,\dots,4$. This minor factorizes as
\begin{equation*}
\det\brk[s]{t_{i_k\alpha_k}y_{i_k,c_k}^D}_{k,D}
=\Big(\prod_{k=1}^{4}t_{i_k\alpha_k}\Big)
\det\brk[s]{y_{i_k,c_k}^D}_{k,D}
\,.
\end{equation*}
If three of the four rows belong to the same point~$i$, the last
determinant vanishes, since three vectors in the plane spanned by
$y_{i,1}^D$ and $y_{i,2}^D$ are linearly dependent. The generating polynomial $\Gamma(t)$ is
therefore of degree at most two in the two variables $t_{i1},t_{i2}$ of
every point~$i$, which reflects the vanishing of the components
$\superI_{iiij}^{\alpha\beta\gamma\delta}$, $\superI_{iiii}^{\alpha\beta\gamma\delta}$ with
three or four labels at the same point. In turn, any degree-four
polynomial $f(t)$ defines a linear functional on the degree-four
polynomials $q(z)$, which
maps
$q(z)$ to the number
$q(\partial/\partial t)\,f(t)$. This functional vanishes on all
$\xi^Am$ if and only if $f$ is invariant under the shifts~\eqref{eq:WardShifts}. It vanishes
on all monomials with at least three factors $z_i^\alpha$ at the same
point~$i$ if and only if $f$ is of degree at most two in
$t_{i1},t_{i2}$ for every~$i$. Let $\mathcal{V}_n^{(d)}$ denote the
space of all polynomials of degree~$d$ in the $t_{i\alpha}$ that have
these two properties.
The space $\mathcal{V}_n^{(4)}$ is therefore the dual of the space~$Q_n$
in~\eqref{eq:Qndef} of
degree-four polynomials $q(z)$ modulo the two families of relations,%
\footnote{The pairing $(q,f)\mapsto q(\partial/\partial t)\,f$ is
non-degenerate, since $z^a(\partial/\partial t)\,t^b=a!\,\delta_{ab}$
for monomials.}
and its dimension $\dim\mathcal{V}_n^{(4)}$ equals the number of
components that these relations leave independent.
By the counting in \secref{sec:superliftAllLoops}, this number is at least the right-hand side
of~\eqref{eq:dimUx}, and (\ref{it:relationsDependent}) is excluded if
the two numbers are equal.

Since the bound is recursive in the degree, we consider all
$d=0,\dots,4$. To bound $\dim\mathcal{V}_n^{(d)}$ from above, we expand in the two
variables $t_{n1},t_{n2}$ of the last point. By definition, elements
of $\mathcal{V}_n^{(d)}$ are of degree at most $2$ in $t_{n1},t_{n2}$.
For $k=0,1,2$, let $F_k\subseteq\mathcal{V}_n^{(d)}$ be the subspace
of polynomials of degree at most~$k$ in $t_{n1},t_{n2}$.
We write the
part of degree~$k$ of $f\in F_k$ as
$\sum_{a+b=k}t_{n1}^at_{n2}^b\,g_{ab}$, where the $g_{ab}$ depend only
on the variables of the first $n-1$ points. The
shifts~\eqref{eq:WardShifts} do not raise the degree in
$t_{n1},t_{n2}$. Shifting $t_{n1},t_{n2}$ in the monomials
$t_{n1}^at_{n2}^b$ only produces additional terms of lower degree, and therefore the part of
degree~$k$ of the shifted polynomial is
$\sum_{a+b=k}t_{n1}^at_{n2}^b\,g_{ab}$, with shifted $g_{ab}$. The
invariance of $f$ thus implies that every $g_{ab}$ is invariant by
itself. Since $g_{ab}$ is of degree $d-k$ and inherits the degree bound
at the first $n-1$ points from~$f$, we have
$g_{ab}\in\mathcal{V}_{n-1}^{(d-k)}$. The kernel of the linear map
$f\mapsto(g_{ab})_{a+b=k}$ on $F_k$ is $F_{k-1}$ (with
$F_{-1}=0$). Thus
$\dim F_k-\dim F_{k-1}\le(k+1)\dim\mathcal{V}_{n-1}^{(d-k)}$, where
$k+1$ is the number of monomials in $t_{n1},t_{n2}$ of degree~$k$. Summing
over $k$ and using $F_2=\mathcal{V}_n^{(d)}$, we find
\begin{equation}
\dim\mathcal{V}_n^{(d)}
\leq\sum_{k=0}^{2}(k+1)\dim\mathcal{V}_{n-1}^{(d-k)}
\,.
\label{eq:dimVbound}
\end{equation}
We can therefore bound $\dim\mathcal{V}_n^{(d)}$ from above iteratively
in~$n$, starting from $n=5$, for $d=0,\dots,4$.

At five points, the polynomials that are invariant under the
shifts~\eqref{eq:WardShifts} are the polynomials in $2n-4=6$
variables (independent invariant linear combinations of the
$t_{i\alpha}$). For $d=0,1,2$, the degree bound is satisfied
trivially, therefore $\dim\mathcal{V}_5^{(d)}=1,6,21$.
For $d=3$ and $d=4$, we
evaluated the invariance conditions at random points and found
$\dim\mathcal{V}_5^{(3)}\leq36$ and $\dim\mathcal{V}_5^{(4)}\leq21$
from their rank.
Collecting the dimensions in the generating function (Hilbert series)
$H_n(s)=\sum_{d=0}^{4}\dim \mathcal{V}_n^{(d)} s^d$, the
bound~\eqref{eq:dimVbound} translates to the coefficientwise inequality
\begin{equation}
H_n(s) \leq
p(s) H_{n-1}(s)
\qquad \text{with} \qquad
p(s) = \sum_{k=0}^{2}(k+1)s^k = 1 + 2s + 3s^2
\end{equation}
up to order $s^4$.
Since all coefficients in $p(s)$ are non-negative, the inequality is
preserved by each multiplication, and iterating gives
\begin{equation}
H_n(s)\leq p(s)^{n-5} H_5(s)
\,, \qquad
H_5(s) \leq 1 + 6s + 21s^2 + 36s^3 + 21s^4
\,,
\end{equation}
for all $n\geq5$,
where $H_5(s)$ follows from the explicit numbers above.
This bound can be written as
\begin{equation}
H_n(s) \leq
(1+2s+3s^2)^{n-5}\,(1+6s+21s^2+36s^3+21s^4)
=(1-s)^4\,(1+2s+3s^2)^n+\order{s^5}
\,,
\label{eq:genFun}
\end{equation}
and $\dim\mathcal{V}_n^{(d)}$ is therefore at
most the coefficient of $s^d$ in this expression,
for all $n\geq5$ and $d\leq4$.
The rightmost expression has a simple interpretation.
Every factor $1+2s+3s^2$ counts
the monomials of degree at most two in the two variables of one point,
and each factor $(1-s)$ accounts for quotienting out one linear form
(Ward identity).
Indeed, the
coefficient of $s^4$ in~\eqref{eq:genFun} equals the right-hand side
of~\eqref{eq:dimUx}, which is the lower bound from the counting
explained there.
The upper and lower bounds coincide, which finally
excludes~(\ref{it:relationsDependent}) for all~$n\geq5$.%
\footnote{The same counting that leads to~\eqref{eq:dimUx} can be
applied at every degree $d\leq4$ and gives a lower bound
that equals the coefficient of~$s^d$ in~\eqref{eq:genFun}.
Since~\eqref{eq:genFun} is also the upper bound, the
dimensions $\dim \mathcal{V}_n^{(d)}$ are equal to these coefficients
for all $d\leq4$. This
shows that multiplication by each linear form~$\xi^A$,
as a map from degree~$d$ to degree $d+1$ with $d\leq3$, is injective
on the polynomials in the~$z_i^\alpha$ of
degree at most two at each point, taken modulo the previous forms
$\xi^1,\dots,\xi^{A-1}$. The factor~$(1-s)^4$ in the rightmost
expression of~\eqref{eq:genFun} expresses exactly this injectivity.}

\paragraph{No Further Relations.}

Let us now turn to the issue~(\ref{it:moreRelations}), \ie to
potential relations among the components beyond the two families of relations.
To do that, we introduce generalizations of the
generating polynomials
$\Gamma(t)[B]$~\eqref{eq:genPolyDet}.
Namely, for $d=0,\dots,4$, we define
\begin{equation}
\begin{aligned}
\Gamma^{(d)}(t)[B]
&=d!\det\brk!{T_d,B,Z}
\\
&=d!\sum_{i_k,\alpha_k,c_k} t_{i_1\alpha_1}\cdots t_{i_d\alpha_d}\;y_{i_1,c_1}^{1}\cdots y_{i_d,c_d}^{d}\;
\det\brk!{e_{i_1\alpha_1c_1},\dots,e_{i_d\alpha_dc_d},B,Z}
\,,
\end{aligned}
\label{eq:detSuperIFewerDerivs}
\end{equation}
where, compared to~\eqref{eq:genPolyDet}, $T$ is
replaced by the matrix $T_d$ of its first~$d$ columns, and~$B$ is a
$4n\times(4n-16-d)$ matrix.
Hence $\Gamma^{(d)}(t)$ is the generating polynomial that collects all
components of
superinvariants of the form~\eqref{eq:superinvariantDef} with~$d$
instead of~$4$ derivatives, contracted with
$y_{i_1}^1,\dots,y_{i_d}^d$, and in particular $\Gamma(t)\equiv \Gamma^{(4)}(t)$.
Let $\mathcal{U}_n^{(d)}$ be the span of all $\Gamma^{(d)}(t)$ for all~$y$ and all~$B$.

The two properties
of $\Gamma(t)$ derived above (invariance under
shifts~\eqref{eq:WardShifts} and degree at most~$2$ in each pair of
variables $t_{i1},t_{i2}$) hold for all these determinants, hence
$\mathcal{U}_n^{(d)}$ is a subspace of~$\mathcal{V}_n^{(d)}$. A
polynomial $q(z)$ represents a relation among the components if and
only if $q(\partial/\partial t)$ annihilates all of
$\mathcal{U}_n^{(4)}$. By the same duality as above, we thus have
$\dim U_x=\dim\mathcal{U}_n^{(4)}$, and~(\ref{it:moreRelations}) is
excluded if $\mathcal{U}_n^{(4)}=\mathcal{V}_n^{(4)}$. Since
$\mathcal{U}_n^{(d)}\subseteq\mathcal{V}_n^{(d)}$, it suffices to show
that $\dim\mathcal{U}_n^{(d)}$ is at least as large as the upper
bound~\eqref{eq:genFun}. If the columns of $B$ are unit vectors, the
determinants are (up to signs) the minors of size $16+d$ of the
$4n\times(16+d)$ matrix $(Z,T_d)$. Every other~$B$ gives a linear
combination of these minors, so the minors span
$\mathcal{U}_n^{(d)}$.

To bound $\dim\mathcal{U}_n^{(d)}$ from below, we again expand in the
two variables $t_{n1},t_{n2}$ of the last point. Every row of point~$n$
is linear in $t_{n1},t_{n2}$, so a minor with $k$ rows of point~$n$ is
of degree at most~$k$ in $t_{n1},t_{n2}$. Since $\mathcal{U}_n^{(d)}$
is the span for all~$y$, we can choose $y_{n,1}^D=\delta^D_1$ and
$y_{n,2}^D=\delta^D_2$. The row $(n\alpha1)$ of $(Z,T_d)$ then has
entries only in the four columns $(A1)$ of~$Z$ and the single entry
$t_{n\alpha}$ in the first column of~$T_d$. Likewise, the row
$(n\alpha2)$ has entries only in the columns $(A2)$ of~$Z$ and the
single entry $t_{n\alpha}$ in the second column of~$T_d$. First,
consider a minor that contains the row $(n\alpha1)$ and no other row of
point~$n$. Expanding it along the first column of~$T_d$, we find
$\pm t_{n\alpha}$ times a minor of the matrix at the first $n-1$ points
without the first column of~$T_d$, plus terms that do not depend on
$t_{n1},t_{n2}$. Second, a minor that contains the rows $(n\alpha1)$
and $(n\beta2)$ and no other row of point~$n$ equals
$\pm t_{n\alpha}t_{n\beta}$ times a minor at the first $n-1$ points
without the first two columns of~$T_d$, plus terms of lower degree in
$t_{n1},t_{n2}$. This includes the case $\alpha=\beta$, so that all
three monomials of degree two appear. It does not matter which columns
of~$T_d$ remain, since the components~$D$ of the $y_{i,c}^D$ of the
first $n-1$ points can be permuted. Third, the minors without rows of
point~$n$ are the minors at $n-1$ points. Hence every product of a
monomial $t_{n1}^at_{n2}^b$ of degree~$k=a+b$ with an element
$g_{ab}\in\mathcal{U}_{n-1}^{(d-k)}$ is the part of degree~$k$ of an element of
$\mathcal{U}_n^{(d)}\cap F_k$, with the subspaces $F_k$ from above. The
kernel of the map $f\mapsto(g_{ab})_{a+b=k}$ on
$\mathcal{U}_n^{(d)}\cap F_k$ is $\mathcal{U}_n^{(d)}\cap F_{k-1}$, and
its image contains $k+1$ copies of $\mathcal{U}_{n-1}^{(d-k)}$.
Thus
$\dim(\mathcal{U}_n^{(d)}\cap F_k)-\dim(\mathcal{U}_n^{(d)}\cap F_{k-1})\ge(k+1)\dim\mathcal{U}_{n-1}^{(d-k)}$.
Summing over $k$ and using
$\mathcal{U}_n^{(d)}\cap F_2=\mathcal{U}_n^{(d)}$, we find
\begin{equation}
\dim\mathcal{U}_n^{(d)}
\geq\sum_{k=0}^{2}(k+1)\dim\mathcal{U}_{n-1}^{(d-k)}
\,.
\label{eq:dimUbound}
\end{equation}
At five points, we evaluated the minors at random points and found
$\dim\mathcal{U}_5^{(d)}\geq1,6,21,36,21$ for $d=0,\dots,4$ from
their rank. With the generating function
$\tilde H_n(s)=\sum_{d=0}^{4}\dim\mathcal{U}_n^{(d)}s^d$, the
bound~\eqref{eq:dimUbound} translates to
$\tilde H_n(s)\geq p(s)\tilde H_{n-1}(s)$ up to order~$s^4$. Iterating
as above gives
\begin{equation}
\tilde H_n(s)\geq p(s)^{n-5}\tilde H_5(s)
\geq(1+2s+3s^2)^{n-5}\,(1+6s+21s^2+36s^3+21s^4)
\end{equation}
up to order~$s^4$, for all $n\geq5$. The right-hand side is the upper
bound~\eqref{eq:genFun} for $H_n(s)$. On the other hand,
$\tilde H_n(s)\leq H_n(s)$, since
$\mathcal{U}_n^{(d)}\subseteq\mathcal{V}_n^{(d)}$. The upper and lower
bounds coincide, and therefore
$\mathcal{U}_n^{(d)}=\mathcal{V}_n^{(d)}$ for all $n\geq5$ and
$d\leq4$. In particular, $\mathcal{U}_n^{(4)}=\mathcal{V}_n^{(4)}$,
which excludes~(\ref{it:moreRelations}).

Together with the exclusion
of~(\ref{it:relationsDependent}), we conclude that $\dim U_x$ is given
by~\eqref{eq:dimUx} for all $n\geq5$, and $U_x\cong Q_n$. Note that the
induction cannot start at fewer than five points. At four points, the
matrix $(Z,T)$ has only $16$ rows, so that $\mathcal{U}_4^{(4)}=0$,
whereas the coefficient
of~$s^4$ in $(1-s)^4(1+2s+3s^2)^4$ is $-17$. As a check, we computed
$\dim\mathcal{U}_n^{(d)}$ in the same way at $n=6$ and $n=7$, and the
results agree with~\eqref{eq:genFun}.

\paragraph{Rank of the Projections.}

The same polynomial language also yields the rank of the map
$u\mapsto\brk{\mathcal{P}_S(u)}_S$ on~$U_x$, without any evaluation of
superinvariants. First, we determine the action of $\mathcal{P}_S$ on
the components. Selecting the component that $\mathcal{P}_S$ projects to means choosing
the columns of~$B$ as the unit vectors of all $(m\alpha c)$ with
$m\notin S$. These columns remove the rows of all points outside~$S$
from the determinant~\eqref{eq:superComponent}. If one of the four
labels of a component lies outside~$S$, one of its columns
$e_{i\alpha c}$ coincides with a column of~$B$, and the component
vanishes. Otherwise, the determinant reduces to the corresponding
five-point component on the points of~$S$, up to a sign that only
depends on~$S$. In terms of polynomials $q(z)$, $\mathcal{P}_S$ thus sets all
$z_i^\alpha$ with $i\notin S$ to zero. That maps relations to
relations: (1)~it
maps each Ward form $\xi^A=\sum_{i,\alpha}x_{i,\alpha}^Az_i^\alpha$ to
the corresponding Ward form $\sum_{i\in S,\alpha}x_{i,\alpha}^Az_i^\alpha$
of the five points in~$S$, and (2)~a monomial with at least three factors at
one point either vanishes or stays a monomial with at least three
factors at one point of~$S$. Setting these variables to zero therefore defines a
linear map $R_S:Q_n\to Q_5(S)$ between the quotients, where $Q_5(S)$
is the space $Q_5$ for the points of~$S$ (recall that
$Q_n$~\eqref{eq:Qndef} is the dual space of $\mathcal{V}_n^{(4)}$). Since $U_x\cong Q_n$ also holds at five points, $Q_5(S)$ is
isomorphic to the span of the five-point components on the points
of~$S$. The map $u\mapsto\brk{\mathcal{P}_S(u)}_S$ on $U_x$ is
therefore identified with the map
\begin{equation*}
R=\brk{R_S}_S:\;Q_n\to\bigoplus_SQ_5(S)
\,,
\end{equation*}
which only involves polynomials. We computed the rank of~$R$ in exact
arithmetic modulo two primes
at a random point~$x$, and it reproduces all entries in the last row of
\tabref{tab:fixedX}.

\paragraph{Injectivity of \texorpdfstring{$\mathbold{R}$}{R}.}

It remains to show that $R$ is injective, which implies that the map
$u\mapsto\brk{\mathcal{P}_S(u)}_S$ is injective on~$U_x$. At $n=8$,
we find by direct computation that $R$ is injective. For larger $n$,
we proceed by induction in~$n$, and assume that $R$ is injective at
$n-1$ points. Let $u\in Q_n$ with $R(u)=0$. For any point~$i$, the
five-point subsets $S$ that avoid~$i$ are the five-point subsets of
the remaining $n-1$ points. Let $\pi_i:Q_n\to Q_{n-1}$ set
$z_i^1,z_i^2$ to zero, where $Q_{n-1}$ refers to these $n-1$ points.
For every $S$ that avoids~$i$, the map $R_S:Q_n\to Q_5(S)$ can be viewed as first applying $\pi_i:Q_n\to Q_{n-1}$ and then applying the
corresponding map $R_S^{(n-1)}:Q_{n-1}\to Q_5(S)$. Since $R(u)=0$,
we have
\begin{equation}
R^{(n-1)}\brk!{\pi_i(u)}=\brk!{R_S(u)}_{S\not\ni i}=0
\,,
\end{equation}
where $R^{(n-1)}=\brk{R_S^{(n-1)}}_{S\not\ni i}:Q_{n-1}\to\bigoplus_{S\not\ni i}Q_5(S)$
is the map~$R$ for the $n-1$ points other than~$i$. By the induction
assumption, $R^{(n-1)}$ is injective, hence $\pi_i(u)=0$.
Therefore, $u$ lies in the ideal
generated by $z_i^1,z_i^2$ in~$Q_n$, and the same holds for every point~$i$.
By the duality between $Q_n$ and $\mathcal{V}_n^{(4)}$, an element
of~$Q_n$ lies in the ideal generated by $z_i^1,z_i^2$ if and only if it
annihilates all polynomials in $\mathcal{V}_n^{(4)}$ that do not depend
on $t_{i1},t_{i2}$.
Since this is true for all~$i$, $u$ annihilates every
polynomial in $\mathcal{V}_n^{(4)}$ that does not depend on the
variables of at least one point. Hence, if we can show that
$\mathcal{V}_n^{(4)}$ is spanned by such polynomials, then $u$ would
annihilate all of~$\mathcal{V}_n^{(4)}$, so $u=0$ since $Q_n$ is the
dual of~$\mathcal{V}_n^{(4)}$. We would then have proved that $R(u)=0$
implies $u=0$, \ie that $R$ is injective at $n$ points.
The remaining task is therefore to show that $\mathcal{V}_n^{(4)}$ is indeed
spanned by polynomials that each do not depend on the variables of at
least one point.
We verified this property explicitly for $9\leq n\leq12$ in its dual form: we
computed the intersection of the ideals generated by $z_i^1,z_i^2$
in~$Q_n$, for five points~$i$, and found that it already vanishes
(hence so does the intersection over all $n$ points).
For $n\geq13$, we prove it in the next paragraph, which
completes the induction.

For $n\geq13$, the property that $\mathcal{V}_n^{(4)}$ is
spanned by polynomials that each do not depend on the variables of at
least one point follows from the form of the minors at
special values of~$y$. Let all $y_{i,c}^D$ be unit vectors, with
$y_{i,1}\neq y_{i,2}$ at every point. The columns $(AD)$ of~$Z$ and the
column~$D$ of~$T_d$ then only have entries in the rows $(i\alpha c)$
with $y_{i,c}^D=1$. Every non-vanishing minor of $(Z,T_d)$ is
therefore (up to a sign) a product of four determinants, one for each
value of~$D$. For $D\leq d$, the determinant is of size $5\times5$,
with the columns $x_{i,\alpha}^A$ and $t_{i\alpha}$, and it is a linear
form in the $t_{i\alpha}$ that is invariant under the
shifts~\eqref{eq:WardShifts}. For $D>d$, it is a constant $4\times4$
determinant of the $x_{i,\alpha}^A$. Every point contributes at most
two rows to each of these determinants, so a $5\times5$ determinant
contains rows of at least three points, and a $4\times4$ determinant
rows of at least two points. We restrict to the minors in which every
$5\times5$ determinant contains rows of exactly three points, and every
$4\times4$ determinant rows of exactly two points. The lower-bound
induction~\eqref{eq:dimUbound} remains valid for the span of these
restricted minors, because each of its steps produces restricted
minors from restricted minors. With the choice $y_{n,1}^D=\delta^D_1$,
$y_{n,2}^D=\delta^D_2$, the step from $n-1$ to $n$
points adds one row of point~$n$ to one or two of the $4\times4$
determinants, which thereby become $5\times5$ determinants with rows
of three points, and the minors without rows of point~$n$ are
restricted minors at $n-1$ points. The restricted induction starts at $n=6$,
where we verified that the restricted minors span
$\mathcal{V}_6^{(d)}$ for all $d\leq4$. By the same counting as above,
they therefore span $\mathcal{V}_n^{(d)}$ for all $n\geq6$. A restricted minor of $(Z,T)$
contains rows of at most $4\cdot3=12$ points (which is why we
treat $n\leq12$ separately). For $n\geq13$, every
restricted minor thus does not depend on the variables of at least one
point, which is the property required above. Hence $R$ is injective
for all $n\geq8$, and the rank of the $\mathcal{P}_S$ equals
$\dim U_x$, given by~\eqref{eq:dimUx}.

\paragraph{Summary.}

Together with the argument of \secref{sec:superliftFixedX}, the integrand
projection~$\mathcal{P}$ is therefore injective on every
permutation-symmetric linear combination of superinvariants with
$y$-independent coefficients at all loop orders $\ell\geq3$. All
explicit computations that entered this argument are ranks of matrices in exact
arithmetic modulo two primes at random points.
One might worry that the result of such a rank computation could be smaller than the true rank of the
respective matrix (by a numerical accident). Even if that happened, it
would not affect any of our conclusions, since the explicit
computations were only used to bound ranks from below.

\section{\texorpdfstring{Guide to the \textmd{\mathematica} Files}{Guide to the Mathematica Files}}
\label{sec:CodeGuide}

\begin{figure}
\centering
\definecolor{fcAccent}{HTML}{3E6FA8}
\definecolor{fcStepBorder}{HTML}{8AA6CC}
\definecolor{fcText}{HTML}{1B2F4E}
\definecolor{fcDesc}{HTML}{4B5563}
\definecolor{fcWrite}{HTML}{1A7F6A}
\definecolor{fcFileBorder}{HTML}{9FD3C0}
\definecolor{fcFileFill}{HTML}{EBF6F1}
\definecolor{fcLoad}{HTML}{7C4A9E}
\definecolor{fcInFill}{HTML}{F6EFFA}
\definecolor{fcInBorder}{HTML}{C9A6D9}
\definecolor{fcMainFill}{HTML}{E8F1FB}
\definecolor{fcPkgFill}{HTML}{F3F4F6}
\definecolor{fcPkgBorder}{HTML}{B8BEC8}
\definecolor{fcCorrFill}{HTML}{DCEFE7}
\definecolor{fcCorrBorder}{HTML}{5AA98C}
\begin{tikzpicture}[
  x=1cm, y=1cm,
  font=\footnotesize,
  background rectangle/.style={fill=black!3!white, draw=black,
    line width=0.5mm, rounded corners},
  show background rectangle,
  inner frame xsep=0.5cm, inner frame ysep=0.5cm,
  stepbox/.style={rectangle, rounded corners=2pt, draw=fcStepBorder,
    line width=0.6pt, fill=white, text width=12.3cm, minimum height=1.25cm,
    align=left, inner xsep=7pt, inner ysep=5pt, text=fcDesc,
    path picture={\fill[fcAccent] (path picture bounding box.north west)
      rectangle ([xshift=3pt]path picture bounding box.south west);}},
  file/.style={rectangle, rounded corners=2pt, draw=fcFileBorder,
    fill=fcFileFill, minimum width=4.1cm, minimum height=0.6cm,
    inner sep=2pt, font=\footnotesize\ttfamily, text=fcText},
  unused/.style={file, dashed, fill=white, text=fcDesc},
  box/.style={rectangle, rounded corners=2pt, line width=0.6pt,
    align=left, inner xsep=5pt, inner ysep=5pt, text=fcDesc},
  writes/.style={semithick, draw=fcWrite, -{Stealth[length=4pt]}},
  loads/.style={semithick, draw=fcLoad, -{Stealth[length=4pt]}},
  runs/.style={semithick, draw=fcAccent, dashed},
]
\newcommand{\fcstep}[3]{{\color{fcAccent}\scriptsize\bfseries STEP~#1}\quad
  {\small\ttfamily\color{fcText}#2}\\[1pt] #3}

\node[box, draw=fcStepBorder, fill=fcMainFill, anchor=north west,
  text width=4.3cm] (main) at (0,0)
  {{\small\ttfamily\color{fcText}0\_n-point-pipeline.wl}\\[1pt]
   sets $n$ and the paths,\\ runs all steps};
\node[box, draw=fcPkgBorder, fill=fcPkgFill, anchor=north west,
  text width=4.0cm] (pkg) at (5.6,0)
  {{\color{fcText}\bfseries packages/}\\[1pt]
   {\ttfamily\color{fcText}invPackage.wl}\\
   {\ttfamily\color{fcText}report\_function.wl}\\[1pt]
   \textit{used by every step}};
\node[box, draw=fcInBorder, fill=fcInFill, anchor=north west,
  text width=4.0cm] (inputs) at (10.25,0)
  {{\color{fcLoad}\bfseries packages/}\\[1pt]
   {\ttfamily\color{fcLoad}polynomials.m}\\
   {\ttfamily\color{fcLoad}invariants-allloops.m}\\[1pt]
   \textit{inputs of step 1}};
\draw[semithick, draw=black!50, -{Stealth[length=4pt]}]
  (main.east |- pkg.west) -- node[above] {loads} (pkg.west);

\node[stepbox, anchor=north west] (s1) at (0.9,-2.9)
  {\fcstep{1}{1\_generate-ansatz-raw.wl}{polynomials $\times$ invariants
   with the right weight at every point}};
\node[stepbox, below=1.7cm of s1] (s2)
  {\fcstep{2}{2\_generate-ansatz-no-zero.wl}{symmetrize over
   $\grp{S}_n$, project to the integrand, drop terms that vanish}};
\node[stepbox, below=1.7cm of s2] (s3)
  {\fcstep{3}{3\_solve-ward.wl}{impose the Ward identities, drop
   redundant terms}};
\node[stepbox, below=1.7cm of s3] (s4)
  {\fcstep{4}{4\_solve-relations.wl}{drop the remaining linear
   relations (exact numerical null space)}};
\node[stepbox, below=1.7cm of s4] (s5)
  {\fcstep{5}{5\_bootstrap.wl}{impose $x_{34}^2=y_{34}^2=0$, solve
   for the coefficients}};

\coordinate (cL) at ($(s1.west)+(2.05,0)$);
\coordinate (cM) at (s1.center);
\coordinate (cR) at ($(s1.east)+(-2.05,0)$);
\foreach \a/\b in {s1/s2, s2/s3, s3/s4, s4/s5}
  \coordinate (row\a) at ($(\a.south)!0.5!(\b.north)$);

\node[file] (f1) at (cM |- rows1) {ansatzRaw.m};
\draw[writes] (s1.south -| f1) -- (f1.north);
\draw[loads] (f1.south) -- (f1.south |- s2.north);
\draw[loads] (inputs.south -| cR) -- (cR |- s1.north);

\node[file] (f2L) at (cL |- rows2) {ansatzRawZeros.m};
\node[file] (f2M) at (cM |- rows2) {ansatzRawNoZeros.m};
\node[file] (f2R) at (cR |- rows2) {ansatzRawSymNoZeros.m};
\node[unused] (f3L) at (cL |- rows3) {wardRelations.m};
\node[file] (f3M) at (cM |- rows3) {basisWard.m};
\node[file] (f3R) at (cR |- rows3) {basisWardSym.m};
\node[unused] (f4L) at (cL |- rows4) {relWardSym.m};
\node[file] (f4M) at (cM |- rows4) {basisSym.m};
\node[file] (f4R) at (cR |- rows4) {basis.m};

\foreach \s/\f in {s2/f2, s3/f3, s4/f4} {
  \draw[writes] (\s.south -| cM) -- ++(0,-0.3) coordinate (b)
    -| (\f L.north);
  \draw[writes] (b) -- (\f M.north);
  \draw[writes] (b) -| (\f R.north);
}
\foreach \f in {f2L, f2M, f2R} \draw[loads] (\f.south) -- (\f.south |- s3.north);
\foreach \f in {f3M, f3R} \draw[loads] (\f.south) -- (\f.south |- s4.north);
\draw[loads] (f4M.south) -- (f4M.south |- s5.north);

\node[file, below=0.7cm of s5, xshift=1cm] (sol) {solution.m};
\draw[writes] (sol.north |- s5.south) -- (sol.north);
\node[rectangle, rounded corners=2pt, draw=fcCorrBorder, line width=0.8pt,
  fill=fcCorrFill, align=center, inner sep=4pt, below=0.7cm of sol]
  (corr) {{\small\ttfamily\color{fcText}correlator<n>.m}\\[1pt]
          {\ttfamily = solution[[1]] . basis}};
\draw[loads] (sol.south) -- (corr.north);
\draw[loads] (f4R.east) -- ++(0.75,0) coordinate (r)
  -- node[sloped, above] {main file loads} (r |- corr.east) -- (corr.east);
\node[below=1pt of corr, text=fcDesc, font=\footnotesize\itshape]
  {built and exported by the main file, only if exactly one solution
   is found};

\node[rectangle, rounded corners=2pt, draw=fcStepBorder, fill=fcMainFill,
  font=\footnotesize\ttfamily, text=fcText, minimum height=0.6cm,
  inner sep=3pt, anchor=west] (rep) at (s1.west |- corr.west)
  {pipeline\_report\_<n>.txt};

\coordinate (run) at ($(main.south west)+(0.35,0)$);
\draw[runs] (run) -- (run |- rep.west);
\foreach \s in {s1, s2, s3, s4, s5}
  \draw[runs, -{Stealth[length=4pt]}] (run |- \s.west) -- (\s.west);
\draw[runs, -{Stealth[length=4pt]}] (run |- rep.west) -- (rep.west);
\end{tikzpicture}
\caption{Flowchart of the \mathematica bootstrap code.}
\label{fig:flowchart}
\end{figure}
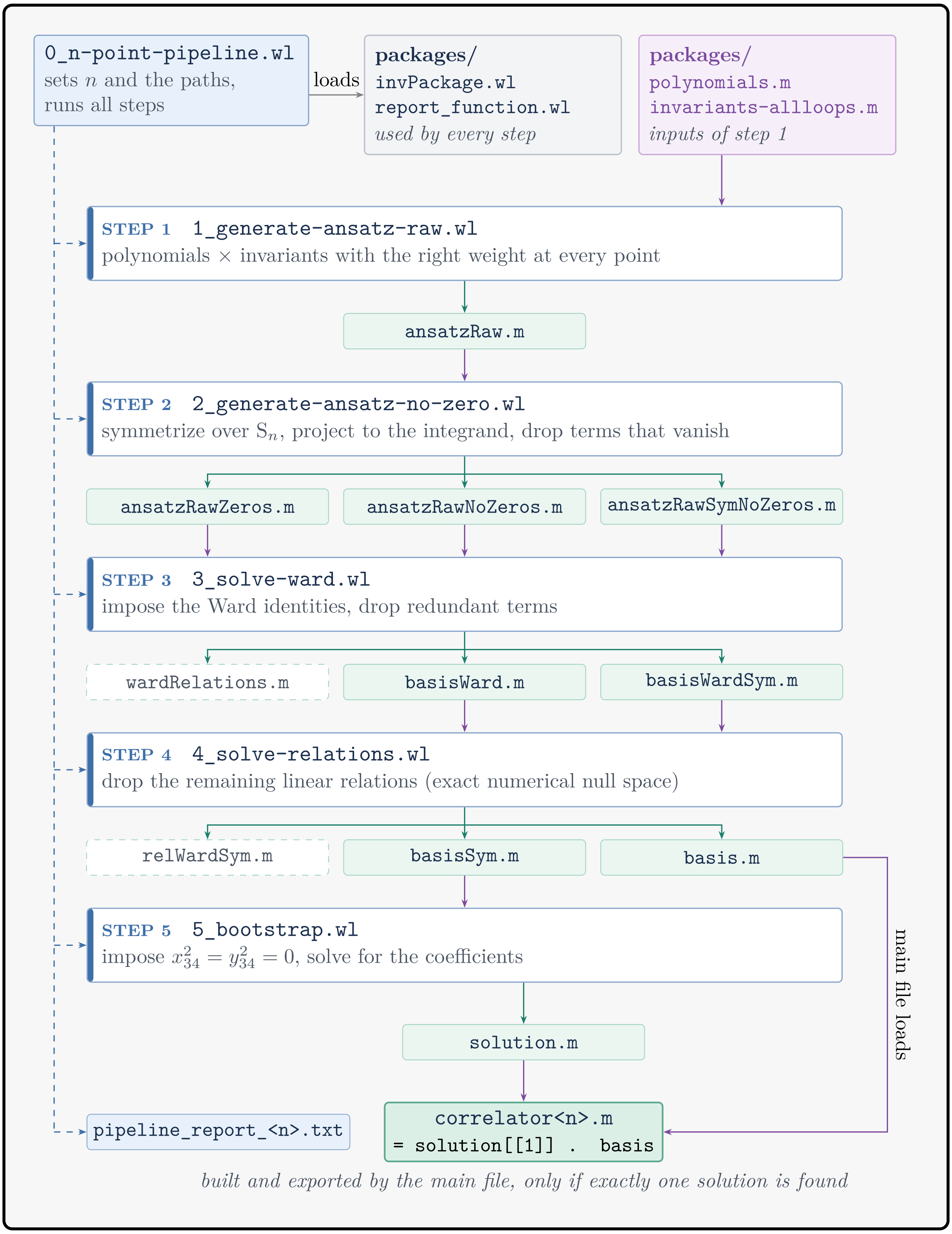

The algorithm described in \secref{sec:algorithm} has been implemented in
\mathematica and can be found in the ancillary files of this paper at
\texttt{arXiv.org}.
The ancillary files also contain a more efficient C++ implementation
of the same algorithm that we used to carry out the bootstrap at $n=8$
points (determining the three-loop integrand, see
\secref{sec:threeLoops}).
All ancillary files are shared under the GNU General Public
License, version~3 (GPLv3), see the \filename{LICENSE} file.

The flowchart in \figref{fig:flowchart} shows how the attached \mathematica files fit together. The main file \texttt{0\_n-point-pipeline.wl}
sets $n$ and the paths, loads the packages, and runs the scripts
\texttt{1\_\dots} to \texttt{5\_\dots} in order (dashed arrows).
The script \texttt{$k$\_\dots} carries out Step~$k$ of
\secref{sec:algorithm}. It reads the results of the
previous step (purple arrows) and saves its own results in
\texttt{Results\_<n>/} (green arrows). Files in dashed boxes are saved but not
used by later steps. At the end, the main file combines \texttt{solution.m}
and \texttt{basis.m} into the correlator \texttt{correlator<n>.m}.
See the file \filename{README.txt} in the folder \filename{Bootstrap} for more details.

\bibliographystyle{nb}
\bibliography{references}

\end{document}